\documentclass[floats,floatfix,showpacs,amssymb,prx,twocolumn,superscriptaddress,nofootinbib
]{revtex4-1}

\usepackage{graphicx,epsf, epsfig, amssymb}
\usepackage{bm}
\usepackage{longtable,tabularx}
\usepackage{color}
\usepackage[breaklinks,bookmarksopen=true]{hyperref}
\usepackage{amsfonts,amsmath,amssymb,mathrsfs,gensymb}
\usepackage{natbib}
\usepackage{prd_macros}
\usepackage{array}
\usepackage{multirow}
\usepackage{rotating,array}
\usepackage{graphicx}
\usepackage[normalem]{ulem}
\usepackage[caption=false]{subfig} 
\usepackage{ulem}
\usepackage{dcolumn}
\usepackage{braket}
\usepackage{appendix}
\usepackage{comment}
\usepackage{siunitx}
\usepackage{hyperref}
\usepackage{enumitem}
\usepackage{seqsplit} 

\usepackage{amsthm}
 
\usepackage{mathrsfs}   
\usepackage{mathtools}  
\usepackage{enumitem}   
 
\theoremstyle{plain}
\newtheorem{theorem}{Theorem}[section]
\newtheorem{lemma}[theorem]{Lemma}
\newtheorem{proposition}[theorem]{Proposition}
\newtheorem{corollary}[theorem]{Corollary}
 
\theoremstyle{definition}
\newtheorem{definition}[theorem]{Definition}
\theoremstyle{remark}
\newtheorem{remark}[theorem]{Remark}
 
\DeclareMathOperator{\spn}{span}

\DeclareMathOperator{\Pa}{Pa}   
 
\newcommand{\Hil}{\mathcal{H}}       
\newcommand{\Ac}{\mathcal{A}}         
\newcommand{\Lc}{\mathcal{L}}         
\newcommand{\Tc}{\mathcal{T}}         
\newcommand{\R}{\mathbb{R}}
\newcommand{\norm}[1]{\left\|#1\right\|}
\newcommand{\abs}[1]{\left|#1\right|}
\newcommand{\inner}[2]{\langle #1,\,#2\rangle}
\newcommand{\bone}{\mathbf{1}}        

\newcommand{\Meas}{\mathcal{M}}       
\newcommand{\Ex}{\mathbb{E}}           

\usepackage [english]{babel}
\usepackage [autostyle, english = american]{csquotes}
\MakeOuterQuote{"}
\usepackage{tabularx}
\usepackage{orcidlink}

\newcommand{\umaniphysics}{\affiliation{Department of Physics and Astronomy \& Winnipeg Institute for Theoretical Physics, University of Manitoba, Winnipeg, R3T 2N2, Canada}}
\newcommand{\umanimath}{\affiliation{Department of Mathematics, University of Manitoba, Winnipeg, R3T 2N2, Canada}}

\begin{document}


\title{Operator-Graph Theory of Bayesian Networks: Applications to Binary Black Hole Population Inference and Model Classification}

\author{Nathan Steinle$\,$\orcidlink{0000-0003-0658-402X}}
\email{nathan.steinle@umanitoba.ca}
\umaniphysics

\author{Aaron Rossi}
\umanimath

\author{Pablo Misael Contreras Barron}
\umanimath

\author{Margherita Maria Ferrari$\,$\orcidlink{0000-0002-9780-363X}}
\umanimath

\author{Samar Safi-Harb$\,$\orcidlink{0000-0001-6189-7665}}
\umaniphysics

\begin{abstract}
Bayesian networks are probabilistic graphical models built from conditional probability distributions (CPDs) and are widely used in science. We present a formalism that combines operator theory and graph theory by representing each CPD of a Bayesian network as the transition kernel of a bounded Markov operator. This formalism is motivated by gravitational-wave astronomy, where growing catalogs of binary black hole (BBH) mergers are analyzed with hierarchical Bayesian inference whose structure and computational cost remain open problems for future detectors, and by the observation that a BBH population model defines a Bayesian network on a directed acyclic graph (DAG). We prove that, under regularity conditions, hierarchical Bayesian inference of a BBH population with selection effects admits an exact spectral representation: the posterior factors through a spectral embedding, an explicit bijection maps it to a spectral posterior, hyperparameter values are indistinguishable by the data exactly when their spectral coordinates coincide, and the singular values measure the information carried by the data. This opens a new direction in the mathematics of Bayesian networks and provides a new way to do BBH population inference. Population models differ either by their CPDs on a fixed DAG (Level A) or by the DAG itself (Level B), and eliminating the per-event microphysics of population-synthesis models yields a subalgebra of their operator algebra. We present, to our knowledge, the first comprehensive classification of BBH population models, from parametric to population-synthesis models, and we show that formation-channel fractions are spectral coordinates whose identifiability and information content are set by the singular values of the forward operator, including when such fractions cannot be distinguished by the data. Numerical applications to BBH catalogs are deferred to a companion paper.
\end{abstract}
\maketitle

\section{Introduction}
\label{Sec:Intro}

The direct detection of gravitational waves (GWs) \cite{2016PhRvL.116f1102A} opened a transformative window into the Universe.  The number of compact binary coalescences detected by the Laser Interferometer Gravitational-Wave Observatory (LIGO), Virgo, and KAGRA Collaborations has grown steadily, now comprising a few hundred candidate BBH signals over the five GW transient catalogs (GWTC) \cite{2019PhRvX...9c1040A,2021PhRvX..11b1053A,2024PhRvD.109b2001A,2023PhRvX..13d1039A,2025arXiv250818082T,2026arXiv260527225T}.
These events offer precious insight into the astrophysics of black hole formation, stellar evolution, and the cosmological distribution of stellar-mass compact objects.
The accumulation of GW detections enables characterization of the statistical properties of the BBH merger population \cite{2021ApJ...913L...7A,2023PhRvX..13a1048A,2026ApJ..1005L..51A,2026arXiv260527226T}.
Examining the joint distribution of intrinsic parameters, such as masses and spins, and how they evolve with redshift, provides clues about the formation channels and evolutionary pathways of BBHs.

Central to this effort is hierarchical Bayesian inference, a statistical framework that infers population hyperparameters $\Lambda$ by marginalizing over the latent source parameters $\Theta$ of each detected event \cite{2019MNRAS.486.1086M,2022hgwa.bookE..45V,2018ApJ...863L..41F,2018ApJ...856..173T,2022MNRAS.517.2738M,2026PhRvD.114b1302M,2024CQGra..41l5002G}. Writing $d_i$ for the GW strain data of the $i$th detected event, the likelihood of an observed event is obtained by marginalizing the event-level likelihood over the population model,
$p(d_i \mid \Lambda,{\rm det}) = \int p(d_i \mid \Theta)\, p(\Theta \mid \Lambda)\, d\Theta \,/\, \beta(\Lambda)$ for a deterministic detection threshold, where the selection function $\beta(\Lambda) = \int p_{\rm det}(\Theta)\, p(\Theta \mid \Lambda)\, d\Theta$ normalizes the likelihood by the fraction of mergers that are detectable under the population model. In practice, the integral in the numerator is typically evaluated by importance reweighting of posterior samples obtained from individual-event parameter estimation, and the selection function by Monte Carlo integration over simulated signals injected into the detector data \cite{2019MNRAS.486.1086M,2019RNAAS...3...66F,2022arXiv220400461E}, allowing heterogeneous observations to be combined into a coherent population-level inference while consistently propagating measurement uncertainty and observational selection effects.
Many open problems remain in anticipation of the enormous datasets from future detectors, such as Cosmic Explorer \cite{2021arXiv210909882E} and the Einstein Telescope \cite{2026JCAP...03..081A}. Machine learning methods \cite{2020PhRvD.101l3005W,2022PhRvD.106j3013M,2025PhRvD.111l3049M,2026arXiv260511274L,2024PhRvD.109f4056L,2026arXiv260200195L} have found great use in helping to avoid the computational costs and the Monte Carlo uncertainty of these estimators of the hierarchical likelihood \cite{2019RNAAS...3...66F,2022arXiv220400461E,2023MNRAS.526.3495T,2025arXiv250907221H} and to interface efficiently with population synthesis models \cite{2018PhRvD..98h3017T,2019PhRvD.100h3015W,2021PhRvD.103h3021W,2025ApJ...988..189C,2025arXiv250605657R}.

The computational difficulty of hierarchical inference is only one aspect of a more structural problem.  A population model is more than a numerical prescription for evaluating a likelihood, as it specifies which physical quantities are related, which are conditionally independent, and how latent source properties and observations are generated from population-level assumptions.  Once these relationships are made explicit, hierarchical inference becomes a problem of composition and marginalization on a structured probabilistic system.  The question addressed in this paper is whether that structure can be promoted from an implicit feature of the hierarchical likelihood to an explicit mathematical object with which one can reason about inference, model structure, and equivalence at the level of the underlying operators.

Independently of the discovery of BBHs through detections of GWs, over the past four decades, a sprawling body of work has formalized the deep connection between statistical inference and graph theory through \emph{probabilistic graphical models} (PGMs) \cite{2009PGM_Koller,2006PGM_Bishop}. A PGM represents a joint probability distribution using a graph whose nodes are random variables and whose edges encode conditional dependence; graph theory then supplies a mathematical language for the structure and inference properties of the resulting model. Among PGMs, the \emph{Bayesian network} (BN), a directed acyclic graph (DAG) in which each node carries a conditional probability distribution (CPD) on its parents \cite{1985cogsc...7..329P}, is especially well suited to hierarchical population inference: a BN can be evaluated forward as a generative model, sampling $\Theta\sim p(\Theta\mid\Lambda)$ and $d\sim p(d\mid\Theta)$, or inverted to infer $\Lambda$ from observations by marginalizing over latent variables. The edge set of a BN therefore provides an explicit representation of the physical assumptions encoded by the model, i.e., which parameters are conditionally independent, which are coupled, and how information propagates from latent populations to observable data.

The mathematical structures underlying PGMs have themselves been studied from several complementary perspectives. Bayesian-network theory provides the graph, conditional-independence structure, and factorization of the joint distribution \cite{2009PGM_Koller,2006PGM_Bishop,1985cogsc...7..329P,Lauritzen1990,Lauritzen1996}; categorical probability theory has established conditional distributions as composable Markov kernels and probabilistic morphisms \cite{10.1007/BFb0092872,2013arXiv1312.1445C,2019arXiv190807021F,ChoJacobs2019}, and has given Bayesian networks and d-separation a categorical formulation \cite{Fong2013,FritzKlingler2023}; and functional-analytic approaches have developed representations of stochastic kernels as operators acting on function spaces, including operator-theoretic formulations of Bayesian inversion \cite{dahlqvist_et_al:LIPIcs.CONCUR.2016.1,DAHLQVIST201891,10.1145/3371125} and kernel-embedding formulations of Bayes' rule in reproducing-kernel Hilbert spaces \cite{Fukumizu2013}.  Spectral and operator methods, in turn, provide mathematical tools for identifying invariant, amplified, suppressed, or poorly conditioned directions of an operator and for characterizing the structure of the transformations acting on the underlying function spaces, and spectral bounds have been related to global structural properties of linear Bayesian networks, such as the maximum in-degree of the DAG \cite{2022arXiv221007962D}; in statistics, the canonical (singular value) expansion of a bivariate distribution goes back to Lancaster \cite{Lancaster1958,Buja1990}, and its leading non-trivial singular value is the maximal correlation of Hirschfeld, Gebelein, and R\'enyi \cite{Hirschfeld1935,Gebelein1941,Renyi1959}.  These are complementary mathematical structures: the graph specifies the architecture of conditional dependence, the kernels specify the local probabilistic transformations, the associated operators act on functions or densities, and their composition encodes the global propagation of information through the model.

However, these existing theories do not supply a single operator-theoretic object canonically attached to the Bayesian network itself.  Existing Bayesian-network theory provides the DAG and its CPDs; categorical probability provides composable kernels; functional analysis provides operator representations of those kernels; and spectral theory provides tools for analyzing operators and graph-based structures.  The present work brings these ingredients together by representing each CPD as a bounded Markov operator on an appropriate infinite-dimensional space of measures, treating marginalization on a DAG as the composition of these operators and of the associated extension operators, and organizing the resulting family of operators into a DAG-indexed algebra $\Ac(\Tc_G)$ (Definition~\ref{def:algebra}).  The central mathematical consequence is that the singular value decomposition of the forward operator of the selection-conditioned likelihood, taken in the Hilbert spaces defined by the prior and the prior predictive distribution, provides a representation of the same inferential content carried by the conventional hierarchical likelihood.  We prove that this spectral formulation is an \emph{exact spectral representation} of hierarchical Bayesian inference on the corresponding DAG.  Specifically, the posterior factors through an explicit spectral embedding of the hyperparameters, and the map between the Bayesian posterior and its spectral counterpart is written down explicitly and shown to be a bijection (Theorem~\ref{thm:main}).  The significance of the infinite-dimensional formulation is that the CPDs remain operators on the continuous physical parameter spaces rather than finite conditional-probability tables, while the operator algebra retains the graph structure needed to reason formally about model composition, refinement, latent-variable elimination, and classification.

The problem of BBH population inference provides a natural and scientifically important realization of this connection. The population hyperparameters, latent physical parameters, noisy observations, and detection process form the vertices of a DAG $G_{\rm phys}$, while their associated CPDs define the kernels of that graph. Once the population model is specified, the graph structure is fixed and becomes a mathematical object whose structure encodes astrophysical assumptions and whose kernels determine the forward generative process. We contend that this graph-theoretic structure can be elevated beyond a representation of conditional dependence: by recognizing every CPD as the transition kernel of a bounded Markov operator (Definition~\ref{def:kernel}), the hierarchical Bayesian inference problem acquires an exact spectral representation in terms of the forward operator of the selection-conditioned likelihood (Theorem~\ref{thm:marg}, Definition~\ref{def:K}, Theorem~\ref{thm:main}). This correspondence provides a unified mathematical framework in which existing BBH population models become operator-graph objects, enabling both classification of model assumptions through graph refinement and elimination operations and direct inference through the spectral properties of the associated operators. Thus, the BBH population problem is a concrete realization of the mathematical construction, in which the general operator-graph formalism exposes structure that is already implicit in hierarchical Bayesian inference and makes that structure available to new mathematical analysis.  Directed acyclic graphs appear elsewhere in the GW literature, but in a role distinct from the one we develop (Section~\ref{Sec:Conclusions}).  The closest precedent is the work of Essick \& Fishbach \cite{essick2024}, who use DAGs in the Bayesian-network sense of this paper to identify the `unphysical DAG' of the detection process; to our knowledge, our work is the first to develop this correspondence for the full population model into an operator-theoretic framework for inference.

The resulting framework is intended to be broader than the BBH application.  The operator-graph construction is formulated for an arbitrary DAG $G$, so that BBH population inference is a physically important instance of a more general mathematical formulation of Bayesian inference on structured probabilistic systems.  The binary black hole population is therefore the first major realization developed here, while the operator algebra, spectral formulation, and graph operations are defined independently of the particular astrophysical parameterization.  This distinction is central to the scope of the paper.  We emphasize that our goal is to expose the operator structure of hierarchical Bayesian inference, without replacing or generalizing it, to prove that it admits an exact spectral representation, and to use the additional mathematical structure to classify and analyze the population models that arise in BBH astrophysics.  Ultimately, this study presents a new way to do BBH population inference and a new direction in the mathematics of Bayesian networks.

This paper is organized as follows.
Section~\ref{Sec:GraphPhilosophy} discusses the developmental background and mathematical interpretation of the framework and aims to define its scope.
Section~\ref{Sec:MathMeth1} contains a detailed mathematical presentation of the new operator-graph formalism and demonstrates the canonical DAG example, including the treatment of selection effects.
Section~\ref{Sec:MathMeth2} continues the mathematical development by exploring how BBH astrophysics, DAG structure, and operator algebras are related, and proves the exact spectral representation of hierarchical inference (Theorem~\ref{thm:main}).
Section~\ref{Sec:ConditionalIndependence} examines the conditional independence of the latent variables, which is an astrophysical modeling choice that the framework does not require, and shows which results are robust to its relaxation.
Section~\ref{Sec:Applications} then develops the classification of population models with the operator-graph framework, taking into account the diverse range of population-model structures.
Section~\ref{Sec:Conclusions} summarizes our results and discusses prior uses of DAGs in GW astrophysics, and Appendix~\ref{App:notation} collects the notation used throughout.
Numerical applications of the operator-graph mathematics to synthetic and observed catalogs are deferred to a companion paper.

\section{Graph Theory, Gravitational Waves, and Black Holes}
\label{Sec:GraphPhilosophy}

What is gained by utilizing a graph-theoretic description of hierarchical Bayesian inference and black hole populations?  We first address this from a structural point of view.  The object at the heart of BBH parameter estimation, whether for a single event or a population, is a conditional probability distribution (CPD): e.g., the probability of a mass, spin, or redshift given a set of parents, or the probability of observed strain data given the true source parameters.  A directed graph is a natural structure for a collection of CPDs, because a graph's edges can be endowed with a meaning of what a given variable depends on and, just as importantly, what it does not.  This holds whether the vertices are population hyperparameters and per-event source parameters, as in the hierarchical case, or waveform parameters and their degeneracy structure, as in the single-event case.  The operator-graph framework developed in this paper takes this observation at face value: both single-event and hierarchical Bayesian inference of a BBH source can be formulated within the same operator-algebraic construction on a DAG $G$, differing in which vertices are designated as roots and where the model's prior information is attached; in this paper we develop the hierarchical case in full.  Once this structural point is established, we regard the ability to inherit inference algorithms from the PGM literature (e.g., variable elimination, message passing, belief propagation, and related compositional procedures) as a consequence of it and as a secondary motivation.  These algorithms provide alternative views of marginalization whose cost and convergence properties can, in general, be analyzed independently of the Monte Carlo estimators used in conventional implementations.  Further, this graph-theoretic vantage point lets us ask which physical effects are most responsible for the CPD structure of a detected GW signal, e.g., is the observed morphology of a signal governed primarily by its mass ratio, by precessing spins, by orbital eccentricity, or by higher-order waveform harmonics?  We can pose such questions as well-defined graph-structural questions, rather than solely as qualitative comparisons between competing waveform families.  In principle, a single graph can represent all of these effects simultaneously as candidate edges, though a full treatment of that strategy is beyond the scope of the present work.  Instead, we focus here on the application of the operator-graph framework that is most directly tractable currently, namely LIGO population analysis.

It is useful to state briefly how this problem led to the present mathematical formulation, because the computational failures of the earlier approaches clarify the structure of the final framework.  Our first attempts at graph-based inference targeted the single-binary problem: could the parameter estimation of an individual BBH event be cast directly as inference on a Bayesian network?  We found that the parameters of a single binary are not linked by an obvious directed flow of conditional dependence analogous to the hyperparameter-to-latent-parameter structure of a population model; what links them is instead the functional form of the general-relativistic waveform and the parameter degeneracies it imposes.  The single-event problem, therefore, does not naturally provide the same DAG factorization as hierarchical population inference, and we leave a full single-binary operator-graph treatment to future work.

Independently, by examining the PGM literature, we recognized that BBH population models can be cast as factorized joint probability distributions over a DAG, with population hyperparameters, latent per-event parameters, and observations linked by CPDs, which are exactly the vertex set, edge set, and factorization that define a Bayesian network.  Compared to the single-binary case, the structure of the population-level analysis and the relative simplicity of standard parameterized population models allow expert input to define the edge set of the DAG without first performing structure learning from observed data.  We first attempted a direct numerical implementation on what became our canonical DAG: discretize the population hyperparameters, latent parameters, and observations into finite state spaces, populate the resulting conditional probability tables, and run standard BN inference algorithms, including junction-tree message passing with PGMPy \cite{2023arXiv230408639A} and independent implementations, as well as belief propagation, to obtain the population hyperparameter posterior.  Every such attempt encountered the same failure mode: the hyperposterior could collapse pathologically at the boundaries of the hyperparameter space, driven by numerical instabilities in the finite conditional probability tables and particularly severe near the detection/selection boundary, where a continuous selection function is poorly represented by a coarse finite partition.

In parallel, we developed primitive methods for exploring the graph spectra of Bayesian networks.  These calculations helped diagnose the structure of the instability but did not themselves cure the finite-state numerical problem.  The failure of the tabular approaches therefore suggested that the appropriate mathematical object should retain the continuous parameter spaces of the physical model rather than replacing them by rigid finite partitions.  This led directly to the operator formulation developed here: CPDs are represented by Markov kernels and their associated bounded push-forward operators on infinite-dimensional spaces of measures and densities, while the DAG retains the combinatorial structure required to organize those operators.  The resulting operator graph replaces the finite conditional-probability tables of the earlier attempts by continuous operators and provides a setting in which the full mathematical structure of the inference problem can be studied without first discretizing the underlying physical parameter spaces.

We emphasize that the operator representation is more than a convenient numerical approximation.  Once each CPD is identified with its associated Markov operator, the operators can be composed along the DAG, collected into the operator algebra $\Ac(\Tc_G)$, and analyzed through the spectral structure of the forward operator of the selection-conditioned likelihood.  The central theorem of this paper establishes that this spectral description is an exact representation of the standard hierarchical Bayesian inference problem (Theorem~\ref{thm:main}).  Therefore, the operator formulation changes the mathematical object through which that inference is represented, while the underlying probability model and the information available in the data remain the same.  This distinction allows graph structure, operator composition, spectral structure, and algebraic relations between models to become explicit mathematical components of population inference.

The operator-graph framework developed in this paper is intentionally built at the level of an arbitrary DAG $G$, which allows single-event parameter estimation and hierarchical population inference to be formulated as two instances of the same construction, rather than as two separately justified formalisms.  For a single binary, the relevant operators are those associated with the observational layer of the canonical BBH model.  Single-event, non-hierarchical parameter estimation then corresponds to inference on the subgraph obtained from $G_{\rm phys}$ by deleting the hyperparameter layer, so that the latent layer, equipped with a given prior, becomes the root layer.  Thus, the operator-graph framework places both of these problems within Bayesian inference on a DAG-indexed operator algebra (Definition~\ref{def:algebra}), and they differ only in the choice of root vertices and in whether the roots carry a given prior or are themselves generated by a further, upstream operator.  We defer a full treatment of single-binary operator-graph inference and the interface between single-binary inference and population-synthesis models to future work.

Every Bayesian network we build shares one structural feature: the \emph{true} or \emph{latent} variables occupy one set of vertices, and the \emph{observed} data occupy another, connected by directed edges from the former to the latter.  This mirrors a familiar situation in other data-rich sciences, such as biology, in which the quantities driving a process are not the quantities an instrument actually records.  For the BBH problem, this distinction is essential: we do not observe a source's true physical parameters directly, but infer them through a measurement process, so population-level inference necessarily propagates information from observations through latent parameters to the population hyperparameters.  The three-layer structure $H\to\Theta\to X$ of the canonical DAG (i.e., population hyperparameters $H$, latent per-event source parameters $\Theta$, and observations $X$ consisting of the strain data $d$ and its detection indicator $I_{\rm det}$; see Section~\ref{Subsubsec:CanonicalDAG}) therefore has both a probabilistic and an epistemic interpretation, with the detection indicator, generated from the data, encoding the selection process that determines which events enter the observed catalog.

The CPDs that populate a Bayesian network depend on the physical context in which the network is built.  For a single binary, the relevant CPDs encode the parameter degeneracies intrinsic to general-relativistic waveform modeling together with the astrophysical imprint that a given formation channel is expected to leave on the source parameters.  For a population, the relevant CPDs encode the conditional relationships among the population-level parameters that appear in models of black hole formation and evolution.  In both cases, however, the graph separates the latent physical quantities from their observations and represents the conditional relationships through explicit edges.  This makes the graph more than a visualization: once the kernels are specified, the graph defines the factorization and hence the mathematical structure through which the inference proceeds.

An important theoretical recognition of this paper is that what a GW astrophysicist means by a BBH ``population model'' can be represented as the vertex and edge structure of a directed acyclic graph together with a choice of CPD for each vertex given its parents.  Every population model currently used in hierarchical Bayesian inference already supplies the essential ingredients of a Bayesian network, whether its CPDs are given by closed-form parametric functions, non-parametric splines, population-synthesis calculations, or learned machine-learning surrogates.  The present work makes that structure explicit and equips it with the operator-algebraic apparatus of Sections~\ref{Sec:preliminaries}--\ref{Sec:equiv} needed to reason about it formally.  This observation also makes clear why the operator-graph framework is useful for astrophysical model comparison: the structure of the graph records structural assumptions, while the operators attached to its vertices record the quantitative conditional relationships imposed by a particular model.

As the graph structure is a direct encoding of the physical assumptions underlying a given population model, it follows that population models themselves can be classified by their graph structure: two models built on isomorphic DAGs differ only in which kernels populate a fixed set of vertex families (a Level~A distinction, Definition~\ref{def:levels}), while two models built on non-isomorphic DAGs encode different conditional-independence structures or different latent variables (a Level~B distinction) and are related, if at all, through the refinement and elimination operations of Definition~\ref{def:refine} (Theorem~\ref{thm:coarsegrain}).  Section~\ref{Sec:GWModels} makes this classification explicit for the existing library of \texttt{gwpopulation} submodels \cite{2019PhRvD.100d3030T,2025JOSS...10.7753T} (Theorem~\ref{thm:classify}): moving between component-spin and effective-spin descriptions, or between a joint primary--secondary mass distribution and one in which the component masses are drawn independently (without the ordering constraint $m_1\geq m_2$), constitutes a Level~B change, whereas a change of coordinates on the same mass vertex, such as $(m_1,q)\leftrightarrow(m_1,m_2)$, is a Level~A reparameterization.

This correspondence between the physical content of a BBH population model and the combinatorial and operator-algebraic structure of the graph built to represent it motivates the operator-graph framework for population inference developed in this paper.  A hyperparameter posterior and the corresponding spectral posterior are two descriptions of exactly the same inference, related by the explicit map $\Phi$ of Theorem~\ref{thm:main}.  Making this representation precise allows operator-algebraic and graph-theoretic tools, including operator spectra, the operator Laplacian and its path-sum inverse (Theorem~\ref{thm:kernel}), and the refinement and elimination hierarchy of Section~\ref{Sec:refine}, to be brought to bear on hierarchical population inference with the same mathematical objectivity as the orthodox formulation.  BBH population analysis provides the first major astrophysical realization of the operator-graph framework, while the underlying construction is formulated for arbitrary DAGs and is intended to be applicable wherever structured probabilistic inference can be represented through conditional probability kernels and their compositions.

Ultimately, the mathematical content of the framework lies in the fact that the graph, the CPDs, the induced operators, and their algebraic and spectral properties become different representations of one underlying inferential structure, which goes beyond a visual aid for hierarchical Bayesian inference or a continuous replacement for a finite table.  The remainder of the paper develops that structure formally and proves the associated representation and classification results; numerical applications to synthetic and observed LIGO BBH catalogs are deferred to a companion paper.

\begin{figure*}[th!]
\includegraphics[width=\textwidth]{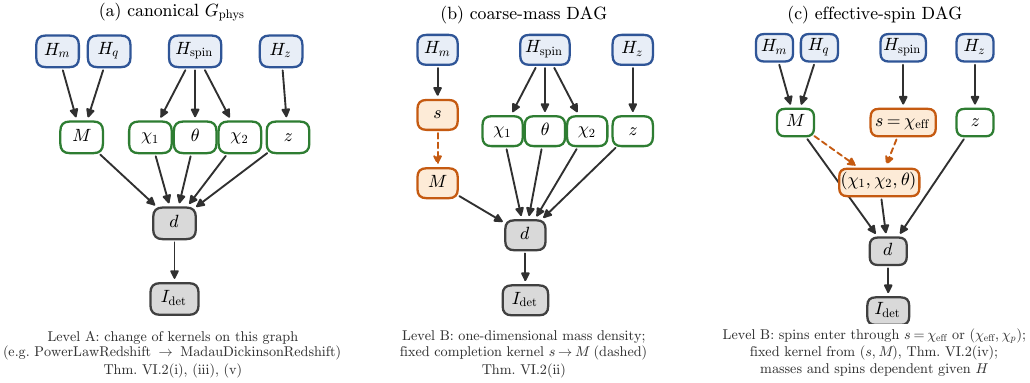}
\caption{Level~A and Level~B changes of the canonical DAG (Theorem~\ref{thm:classify}).  (a) The canonical DAG $G_{\rm phys}$ of Definition~\ref{def:canonical}, on which Level~A changes replace only the kernels, e.g.\ \texttt{PowerLawRedshift} by \texttt{MadauDickinsonRedshift} in $T_{H_z\to z}$ [Theorem~\ref{thm:classify}(i), (iii), and (v)].  (b) The coarse-mass DAG of Theorem~\ref{thm:classify}(ii) for a one-dimensional mass density used on its own: a coarse mass vertex $s$ with parent $H_m$ is followed by a fixed completion kernel $s\to M$ (dashed edge), and $H_q$ is absent.  (c) The effective-spin DAG of Theorem~\ref{thm:classify}(iv): a coarse effective-spin vertex $s=\chi_{\rm eff}$ [or $s=(\chi_{\rm eff},\chi_p)$] with parent $H_{\rm spin}$, followed by a fixed completion kernel from $(s,M)$ (dashed edges) to the single physical-spin vertex $(\chi_1,\chi_2,\theta)$, so that the masses and spins are dependent given $H$.  Vertices that differ from $G_{\rm phys}$ are shown in orange; the graphs in panels (b) and (c) are not isomorphic to $G_{\rm phys}$.}
\label{fig:level_ab}
\end{figure*}

\section{Population Inference in Operator-Graph Theory}
\label{Sec:MathMeth1}

In this section, we formalize the correspondence between BBH population models and Bayesian networks and build the framework from first principles.  Section~\ref{Subsec:preliminaries} fixes the measure-theoretic setting and promotes every CPD to a bounded Markov operator.  Section~\ref{Sec:opgraphs} defines operator graphs, proves the Bayesian-network factorization in operator form, and shows that marginalization over latent variables is a composition of Markov operators (Theorem~\ref{thm:marg}).  Section~\ref{Subsubsec:CanonicalDAG} specifies the canonical DAG $G_{\rm phys}$ of the \texttt{gwpopulation} total model explicitly, including the data and detection layer through which selection effects enter.  Section~\ref{Sec:edge_cpd_consistency} states the requirement that the graph and the CPDs encode the same factorization, and Section~\ref{Sec:opinfer} shows what population inference can and cannot identify for a fixed graph.  The operator algebra, the operator Laplacian, latent-variable elimination, and the exact spectral representation (Theorem~\ref{thm:main}) follow in Section~\ref{Sec:MathMeth2}.

Throughout, differences between population models are organized into two levels, made precise in Definition~\ref{def:levels} and illustrated in Fig.~\ref{fig:level_ab}:
\begin{itemize}
    \item \textbf{Level A.}~For a \emph{fixed} DAG, varying the conditional probability distributions (CPDs) changes the operators attached to the vertices but not the conditional-independence structure.  Population inference then identifies the operators up to observational equivalence (Proposition~\ref{prop:opinfer}).

    \item \textbf{Level B.}~Different \emph{classes} of population models (e.g., parametric phenomenological models versus detailed population-synthesis models, or component-spin versus effective-spin descriptions) correspond to non-isomorphic DAGs, i.e.\ to different conditional-independence structures or different latent variables.  Transitions between model classes are graph-structural changes, realized by refinement and latent-variable elimination (Definition~\ref{def:refine}).
\end{itemize}

All probability densities and operators are given explicitly for the canonical \texttt{gwpopulation} total model, \texttt{\seqsplit{two\_component\_primary\_mass\_ratio}} combined with \texttt{\seqsplit{iid\_spin\_magnitude\_beta}}, \texttt{\seqsplit{iid\_spin\_orientation\_gaussian\_isotropic}}, and \texttt{\seqsplit{PowerLawRedshift}}.  Standard references for the graphical-model notions used below are Refs.~\cite{Lauritzen1996,2009PGM_Koller}; for measure and integration theory see, e.g., Ref.~\cite{Folland1999}.

\subsection{Preliminaries}
\label{Subsec:preliminaries}

\subsubsection{Probability Spaces and Function Spaces}
\label{Sec:preliminaries}

To every vertex $v$ of a DAG we attach a random variable with values $x_v$ in a \emph{state space} $\Omega_v$.  We use distinct symbols for a vertex $v$ and a point $x_v\in\Omega_v$; in physics formulas we also use the standard shorthand $p(v\mid \Pa(v))$ for the conditional density of $x_v$ given the values of the parents of $v$.  Following common usage, a symbol such as $\Theta$ denotes both a set of vertices and the corresponding random vector; values are written $x_\Theta\in\Omega_\Theta$ when the distinction matters.  For a set of vertices $A$ we write $x_A=(x_v)_{v\in A}$, $\Omega_A:=\prod_{v\in A}\Omega_v$ with the product $\sigma$-algebra $\mathcal{F}_A$, and $\mu_A:=\bigotimes_{v\in A}\mu_v$.

\begin{definition}[Standing assumptions]
  \label{def:standing}
  Throughout the paper:
  \begin{enumerate}[label=(S\arabic*)]
    \item Each $\Omega_v$ is a standard Borel space with its Borel $\sigma$-algebra $\mathcal{F}_v$ and a $\sigma$-finite \emph{reference measure} $\mu_v$.
    \item A continuous physical parameter takes values in a \emph{fixed} compact box $\Omega_v\subset\R^{n_v}$ with Lebesgue measure $\mu_v$; the box does not depend on hyperparameter values.  For instance the primary mass $m_1$ ranges over $[m_{\rm lo},m_{\rm hi}]$ with $0<m_{\rm lo}<m_{\rm hi}$, with bounds enclosing the prior support of $m_{\min}$, $m_{\max}$, and $m_{\rm pp,max}$ (Definition~\ref{def:canonical}(a)--(b)).  The strict positivity $m_{\rm lo}>0$ is used in \eqref{eq:Cq_def} and in the change of coordinates $(m_1,q)\mapsto(m_1,qm_1)$ of Theorem~\ref{thm:classify}(i).  Densities vanish outside their (hyperparameter-dependent) support.
    \item A discrete variable, such as the detection indicator $I_{\rm det}\in\{0,1\}$, carries counting measure.
    \item The strain data $d$ of an event are represented in a finite-dimensional space $\Omega_d\subseteq\R^{n_d}$ (e.g.\ whitened frequency-domain samples over a fixed band) with Lebesgue measure.
    \item The hyperparameter space $\Omega_H$ is a compact metric space, taken to be the support of the hyperparameter prior.
  \end{enumerate}
\end{definition}

For each $v$ we use two spaces.  The space $\Meas(\Omega_v)$ of finite signed Borel measures is a Banach space under the total-variation norm $\norm{\nu}_{\rm TV}=|\nu|(\Omega_v)$; it contains the probability measures $\mathcal{P}(\Omega_v)$ and the Dirac measures $\delta_x$.  The space of densities
\begin{equation}
  \Hil_v \;:=\; L^1(\Omega_v,\mu_v),
  \qquad
  \norm{f}_1 \;:=\; \int_{\Omega_v}\abs{f(x_v)}\,d\mu_v(x_v),
  \label{eq:L1}
\end{equation}
is a Banach space (the Riesz--Fischer theorem); the subscript $1$ refers to the $L^1$ norm and is unrelated to the subscript of $m_1$.  For a set of vertices $A$ we write $\Hil_A:=L^1(\Omega_A,\mu_A)$.  The map $f\mapsto f\mu_v$ embeds $\Hil_v$ isometrically into $\Meas(\Omega_v)$ as the measures absolutely continuous with respect to $\mu_v$ (Radon--Nikodym), and a non-negative $f$ with $\norm{f}_1=1$ is a probability density.  Dirac measures are not in $\Hil_v$, which is why the operators below are defined on $\Meas(\Omega_v)$.  Spectral statements use Hilbert spaces $L^2$ with respect to probability measures determined by the model (the prior and the prior predictive distribution); these are introduced in Section~\ref{Sec:equiv}, where the required square-integrability is stated as an explicit assumption rather than inferred from boundedness of densities.

\subsubsection{Markov Kernels and Operators}

\begin{definition}[Markov kernel and Markov operator]
  \label{def:kernel}
  Let $A$ and $B$ be disjoint sets of vertices.  A \emph{Markov kernel} from $\Omega_A$ to $\Omega_B$ is a map $K:\Omega_A\times\mathcal{F}_B\to[0,1]$ such that
  \begin{enumerate}[label=(\roman*)]
    \item for each $x_A\in\Omega_A$, the set function $K(x_A,\,\cdot\,):S\mapsto K(x_A,S)$ is a probability measure on $(\Omega_B,\mathcal{F}_B)$;
    \item for each $S\in\mathcal{F}_B$, the map $x_A\mapsto K(x_A,S)$ is $\mathcal{F}_A$-measurable.
  \end{enumerate}
  The kernel is \emph{dominated} if there is a jointly measurable function $k:\Omega_A\times\Omega_B\to[0,\infty)$, the \emph{transition density}, with
  \begin{equation}
    K(x_A,S)=\int_S k(x_A,x_B)\,d\mu_B(x_B)
    \label{eq:kernel_density}
  \end{equation}
  for all $x_A\in\Omega_A$ and $S\in\mathcal{F}_B$; in particular $\int_{\Omega_B}k(x_A,x_B)\,d\mu_B(x_B)=1$ for every $x_A$.  When $B=\{v\}$ is a single vertex we write $\Omega_v$, $x_v$, and $\mu_v$.  Independently of the disjointness assumption on kernels, for any two standard Borel spaces $\Omega$ and $\Omega'$ a bounded linear map $T:\Meas(\Omega)\to\Meas(\Omega')$ is a \emph{Markov operator} if it maps $\mathcal{P}(\Omega)$ into $\mathcal{P}(\Omega')$; in particular this applies to $\Omega=\Omega_A$ and $\Omega'=\Omega_B$ for arbitrary, possibly overlapping, sets of vertices $A$ and $B$, as is needed for the extension and marginalization operators of Definition~\ref{def:extension}.
\end{definition}

When the kernel is a CPD, $k(x_A,x_B)=p(x_B\mid x_A)$ is the conditional probability density of $x_B$ given $x_A$.  All CPDs of the population models considered here are dominated.  Deterministic relations (such as $\chi_{\rm eff}$ as a function of the component spins) are Markov kernels but are not dominated; in this paper they enter through marginalization (push-forward) operators, and the one place where an undominated kernel is attached to a vertex is flagged in Section~\ref{Sec:GWModels}.

Each dominated kernel induces a \emph{push-forward operator} $T_{A\to B}:\Meas(\Omega_A)\to\Meas(\Omega_B)$,
\begin{equation}
  (T_{A\to B}\,\nu)(dx_B)
  := \left(\int_{\Omega_A} k(x_A,x_B)\,\nu(dx_A)\right)\mu_B(dx_B),
  \label{eq:push}
\end{equation}
which on densities $\nu=f\mu_A$ reads $(T_{A\to B}f)(x_B)=\int_{\Omega_A}f(x_A)\,k(x_A,x_B)\,d\mu_A(x_A)$: $T_{A\to B}$ maps a distribution of the parent values to the induced distribution of the children, which is the operator-theoretic realization of marginalizing out the parents.

\begin{lemma}[Push-forward properties]
  \label{lem:basic}
  Let $T=T_{A\to B}$ be induced by a dominated kernel with density $k$.  Then:
  \begin{enumerate}[label=(\roman*)]
    \item $T\nu$ is a well-defined finite signed measure, absolutely continuous with respect to $\mu_B$;
    \item if $\nu\geq0$, then $T\nu\geq0$ and $(T\nu)(\Omega_B)=\nu(\Omega_A)$;
    \item $\norm{T\nu}_{\rm TV}\leq\norm{\nu}_{\rm TV}$ for every $\nu$, where TV denotes the total variation norm, so $T$ is a Markov operator of norm one, and it restricts to a contraction $\Hil_A\to\Hil_B$;
    \item for every $x\in\Omega_A$, $T\delta_x=k(x,\cdot)\,\mu_B$.
  \end{enumerate}
\end{lemma}

\begin{proof}
  (i)--(ii) For $\nu\geq0$, Tonelli's theorem (applicable because $k\geq0$ is jointly measurable and $\mu_B$ is $\sigma$-finite) gives
  $\int_{\Omega_B}\int_{\Omega_A}k\,d\nu\,d\mu_B=\int_{\Omega_A}\bigl(\int_{\Omega_B}k\,d\mu_B\bigr)d\nu=\nu(\Omega_A)<\infty$.
  Hence the inner integral is finite for $\mu_B$-a.e.\ $x_B$, is measurable in $x_B$, and $T\nu$ is a non-negative measure of total mass $\nu(\Omega_A)$.  For general $\nu$ use the Jordan decomposition $\nu=\nu^+-\nu^-$ and linearity.
  (iii) By linearity, the triangle inequality, and (ii), $\norm{T\nu}_{\rm TV}\leq\norm{T\nu^+}_{\rm TV}+\norm{T\nu^-}_{\rm TV}=\nu^+(\Omega_A)+\nu^-(\Omega_A)=\norm{\nu}_{\rm TV}$; equality holds for $\nu\geq0$.  The restriction to densities is the $L^1$ statement because $f\mapsto f\mu$ is isometric.
  (iv) Insert $\nu=\delta_x$ in \eqref{eq:push}.
\end{proof}

\begin{definition}[Dirac input]
  \label{def:dirac}
  For $x\in\Omega_A$, the Dirac measure $\delta_x\in\mathcal{P}(\Omega_A)$ is $\delta_x(B)=1$ if $x\in B$ and $0$ otherwise.
\end{definition}

By Lemma~\ref{lem:basic}(iv), applying a push-forward operator to $\delta_x$ evaluates the transition density at the given parent value, $(T_{A\to B}\delta_x)(dx_B)=p(x_B\mid x_A=x)\,\mu_B(dx_B)$, for \emph{every} $x$.  This is the operator-theoretic way of conditioning on a given hyperparameter value.

\begin{remark}[Abstract Operators vs.\ Discretized Implementations]
  \label{rem:continuous_vs_discrete}
  The operator-graph framework presented throughout this paper
  operates within infinite-dimensional spaces of measures and
  densities on continuous state spaces.  Each $\Meas(\Omega_v)$ is a
  Banach space of finite signed measures, each $\Hil_v=L^1(\Omega_v,\mu_v)$ is a Banach
  space of integrable functions on a state
  space $\Omega_v$, and every Markov operator
  $T_v$ is defined by a jointly measurable transition density
  $k_v:\Omega_{\Pa(v)}\times\Omega_v\to[0,\infty)$
  (Definition~\ref{def:kernel}), with the single exception of the fixed completion kernels of Section~\ref{Sec:GWModels}, which are treated there.  All theorems established here,
  including the Bayesian-network factorization
  (Proposition~\ref{prop:factor}), marginalization by composition
  (Theorem~\ref{thm:marg}), the spectral
  structure of the two-component mass model (Theorem~\ref{thm:gausseigen}), and the
  exact spectral representation (Theorem~\ref{thm:main}), are
  proved in this continuous, infinite-dimensional setting
  and do not depend on any finite discretization.

  This is fundamentally different from discretized Bayesian network
  implementations in which each $\Omega_v$ is replaced by a finite
  set $\{s_1,\ldots,s_K\}$ and each Markov operator $T_v$ is
  represented by a finite conditional probability table (CPT) of
  dimension $|\Omega_{\Pa(v)}|\times|\Omega_v|$, as in standard
  probabilistic graphical model software.  Such representations
  correspond formally to approximating $T_v$ through a
  measurable partition
  $\{\Omega_v^{(j)}\}_{j=1}^K$ of each state space; they are not fundamental to the
  theory but are numerical approximations whose accuracy must be
  controlled separately from the operator-algebraic results.

  This distinction is especially important for the detection and
  selection operators (Section~\ref{Sec:detectionnode}).  In the
  continuous theory the detection probability
  $p_{\rm det}(\Theta)\in[0,1]$ is a measurable function on
  the continuous latent-parameter space, and the associated Markov
  operators $T_{\Theta\to d}$ and $T_{d\to I_{\rm det}}$ are bounded and mass-preserving by
  Lemma~\ref{lem:basic}.  Representing the detection process on a
  coarsely discretized state space introduces systematic biases in
  the normalization integral $\beta(\Lambda)$
  (Eq.~\eqref{eq:beta_path}) and can produce pathological behavior
  in the inferred posterior (Section~\ref{Sec:GraphPhilosophy}), because the continuous selection
  boundary is not faithfully represented on a coarse grid over the
  high-dimensional parameter space $\Omega_\Theta$.  Practical
  strategies for addressing this in numerical implementations of the
  Bayesian network are deferred to the companion paper.
\end{remark}

\subsubsection{Composition of Operators}

If $K_1$ is a dominated kernel from $\Omega_A$ to $\Omega_B$ with density $k_1$ and $K_2$ one from $\Omega_B$ to $\Omega_C$ with density $k_2$, then by Tonelli's theorem $T_{B\to C}\circ T_{A\to B}$ is the push-forward operator of the dominated kernel with density
\begin{equation}
  k^{\rm comp}(x_A,x_C)
  = \int_{\Omega_B} k_2(x_B,x_C)\,k_1(x_A,x_B)\,d\mu_B(x_B),
  \label{eq:CK}
\end{equation}
the Chapman--Kolmogorov equation.  Associativity of composition is inherited from function composition.  If $A\cap A'=\emptyset$ and $B\cap B'=\emptyset$, the \emph{tensor product} of kernels with densities $k$ (from $\Omega_A$ to $\Omega_B$) and $k'$ (from $\Omega_{A'}$ to $\Omega_{B'}$) is the dominated kernel from $\Omega_{A\cup A'}$ to $\Omega_{B\cup B'}$ with density $k(x_A,x_B)\,k'(x_{A'},x_{B'})$; its push-forward operator $T\otimes T'$ satisfies $(T\otimes T')(\nu\otimes\nu')=T\nu\otimes T'\nu'$ on product measures.

\subsection{Operator Graphs, Factorization, and Marginalization}
\label{Sec:opgraphs}

Let $G=(V,E)$ be a DAG.  All graphs in this paper are finite, i.e.\ $V$ is a finite set.  We write $(u,v)\in E$, or $u\to v$, for a directed edge, $\Pa(v)=\{u:(u,v)\in E\}$ for the parent set of $v$, $\mathrm{Ch}(v)=\{w:(v,w)\in E\}$ for its set of children, and $R=\{v:\Pa(v)=\emptyset\}$ for the set of roots.  A directed path $(v_0,v_1,\ldots,v_\ell)$ is a sequence with $(v_{j-1},v_j)\in E$; its length is $\ell$.  The \emph{ancestors} of $v$ are the vertices $u\neq v$ from which a directed path leads to $v$, and we write $\mathrm{An}(v)$ for this set; the \emph{descendants} of $v$ are the vertices $w\neq v$ to which a directed path leads from $v$, and the \emph{non-descendants} of $v$ are the vertices $w\neq v$ that are not descendants of $v$; we write $\mathrm{ND}(v)$ for this set.  When several graphs are in play we indicate the graph by a subscript, as in $\Pa_G(v)$, $\mathrm{Ch}_G(v)$, and $\mathrm{An}_G(v)$, and we abbreviate $\Pa_{G_{\rm phys}}$ to $\Pa_{\rm phys}$ (and similarly for other named graphs).

\begin{definition}[Topological ordering]
  \label{def:toporder}
  A \emph{topological ordering} of $G$ is an enumeration $v_1,\ldots,v_n$ of $V$ such that $(v_i,v_j)\in E$ implies $i<j$.  Every (finite) DAG admits one: if every vertex had a parent, then, starting from any vertex and repeatedly passing to a parent, we would visit some vertex twice among finitely many, which produces a directed cycle; hence acyclicity guarantees a vertex without parents, which is placed first, and the argument is repeated on the remaining graph, which is again a finite DAG.  Because roots have no parents, the ordering can be chosen with the roots first, $R=\{v_1,\ldots,v_{n_R}\}$ with $n_R:=|R|$; we always do so, and write $V^{(j)}:=\{v_1,\ldots,v_j\}$.
\end{definition}

\begin{definition}[Operator graph]
  \label{def:opgraph}
  An \emph{operator graph} $\Tc_G$ on $G$ assigns to every non-root vertex $v$ a dominated Markov kernel $K_v$ from $\Omega_{\Pa(v)}$ to $\Omega_v$, with transition density $k_v(x_{\Pa(v)},x_v)=p(v\mid\Pa(v))$, the CPD of $v$ given \emph{all} of its parents jointly, together with the induced \emph{family operator} $T_v:=T_{\Pa(v)\to v}:\Meas(\Omega_{\Pa(v)})\to\Meas(\Omega_v)$.  We write $\Tc_G=(T_v)_{v\in V\setminus R}$.  A \emph{root prior} is a probability measure $\rho_R\in\mathcal{P}(\Omega_R)$.
\end{definition}

The operator of a vertex with several parents acts on the \emph{joint} distribution of its parents; it is not determined by, and cannot be assembled from, single-edge kernels $p(v\mid u)$ for individual parents $u$.  When $|\Pa(v)|=1$, $T_v=T_{u\to v}$ is an edge operator.  The edges of $G$ record which coordinates each kernel may depend on.

\begin{definition}[Extension and marginalization operators]
  \label{def:extension}
  Let $\Tc_G$ be an operator graph.  For a vertex $v$ and a set $A\subseteq V$ with $\Pa(v)\subseteq A$ and $v\notin A$, the \emph{extension operator} $E_v^A:\Meas(\Omega_A)\to\Meas(\Omega_{A\cup\{v\}})$ is
  \begin{equation}
    (E_v^A\nu)(dx_A,dx_v) := \nu(dx_A)\,k_v(x_{\Pa(v)},x_v)\,\mu_v(dx_v).
    \label{eq:extension}
  \end{equation}
  For $B\subseteq A$, the \emph{marginalization operator} $\Pi_{A\to B}:\Meas(\Omega_A)\to\Meas(\Omega_B)$ is the push-forward of measures under the coordinate projection $\Omega_A\to\Omega_B$; we use $\Pi$ rather than $M$ for these operators to keep $M$ free for the mass vertex of Definition~\ref{def:canonical}.  We write $E_v$ when $A$ is clear from the context.
\end{definition}

Formula \eqref{eq:extension} is the dominated case of $(E_v^A\nu)(dx_A,dx_v):=\nu(dx_A)\,K_v(x_{\Pa(v)},dx_v)$, which is a Markov operator for every (not necessarily dominated) Markov kernel $K_v$ by the same argument as Lemma~\ref{lem:extension}.  Statements about the joint law as a measure carry over without change to this general form; statements about densities require the kernels concerned to be dominated.

The extension operator keeps the parents while adjoining the child; this is what allows a vertex with several children to be handled without losing the joint law of its children.  Categorically, $E_v^A$ is the kernel $K_v$ applied after copying $x_A$ \cite{2019arXiv190807021F,ChoJacobs2019}.

\begin{lemma}[Extension and marginalization]
  \label{lem:extension}
  $E_v^A$ and $\Pi_{A\to B}$ are Markov operators of norm one.  Moreover, for $\Pa(v)\subseteq A$,
  \begin{equation}
    \Pi_{A\cup\{v\}\to\{v\}}\circ E_v^A \;=\; T_v\circ \Pi_{A\to\Pa(v)}.
    \label{eq:family_from_extension}
  \end{equation}
  In particular $T_v=\Pi_{\Pa(v)\cup\{v\}\to\{v\}}\circ E_v^{\Pa(v)}$.
\end{lemma}

\begin{proof}
  For $\nu\geq0$, Tonelli's theorem gives $(E_v^A\nu)(\Omega_{A\cup\{v\}})=\int\bigl(\int k_v\,d\mu_v\bigr)d\nu=\nu(\Omega_A)$; together with the Jordan decomposition this shows that $E_v^A$ is a well-defined Markov operator of norm one, exactly as in Lemma~\ref{lem:basic}.  Projections push probability measures to probability measures and 
  $|\Pi\nu|\leq\Pi|\nu|$, so $\Pi_{A\to B}$ is a Markov operator of norm one.  For \eqref{eq:family_from_extension}, both sides evaluated on $\nu$ equal $\bigl(\int k_v(x_{\Pa(v)},x_v)\,\nu(dx_A)\bigr)\mu_v(dx_v)$, because the integrand depends on $x_A$ only through $x_{\Pa(v)}$.
\end{proof}

\begin{proposition}[Factorization]
  \label{prop:factor}
  Let $\Tc_G$ be an operator graph with root prior $\rho_R$, and fix a topological ordering $v_1,\ldots,v_n$ with roots first.  Define $\rho^{(n_R)}:=\rho_R$ and, for $j=n_R+1,\ldots,n$,
  \begin{equation}
    \rho^{(j)} := E_{v_j}^{V^{(j-1)}}\,\rho^{(j-1)}\in\mathcal{P}(\Omega_{V^{(j)}}),
    \qquad \rho_V:=\rho^{(n)}.
    \label{eq:recursion_op}
  \end{equation}
  Write $\rho_A:=\Pi_{V\to A}\,\rho_V$ for the marginal of $\rho_V$ on $A\subseteq V$.  Then:
  \begin{enumerate}[label=(\roman*)]
    \item \emph{(Factorization)}  $\rho_V(dx_V)=\rho_R(dx_R)\prod_{j>n_R}k_{v_j}(x_{\Pa(v_j)},x_{v_j})\,\mu_{V\setminus R}(dx_{V\setminus R})$.  
    
    In particular, if $\rho_R$ has the product density $\prod_{v\in R}p(v)$ with respect to $\mu_R$, then $\rho_V$ has density
    \begin{equation}
      \rho_V(x_V)=\prod_{v\in V}p(v\mid\Pa(v))
      \label{eq:final_factorization}
    \end{equation}
    with respect to $\mu_V$ (with $p(v\mid\emptyset):=p(v)$).  The measure $\rho_V$ does not depend on the chosen topological ordering.
    \item \emph{(Consistency)} $\Pi_{V\to V^{(j)}}\,\rho_V=\rho^{(j)}$ for every $j\geq n_R$.
    \item \emph{(Marginal recursion)} $\rho_{v_j}=T_{v_j}\,\rho_{\Pa(v_j)}$ for every $j>n_R$.
    \item \emph{(Directed Markov property)} For every $j>n_R$, the conditional distribution of $x_{v_j}$ given $x_{V^{(j-1)}}$ has density $k_{v_j}(x_{\Pa(v_j)},\cdot)$; hence $x_{v_j}$ is conditionally independent of $x_{V^{(j-1)}\setminus\Pa(v_j)}$ given $x_{\Pa(v_j)}$.
  \end{enumerate}
\end{proposition}

\begin{proof}
  (i) By induction on $j$ using \eqref{eq:extension}: if $\rho^{(j-1)}(dx_{V^{(j-1)}})=\rho_R(dx_R)\prod_{n_R<i<j}k_{v_i}\,\mu(dx)$, then applying $E_{v_j}$ multiplies by $k_{v_j}(x_{\Pa(v_j)},x_{v_j})\mu_{v_j}(dx_{v_j})$, which is well defined because $\Pa(v_j)\subseteq V^{(j-1)}$.  Each $\rho^{(j)}$ is a probability measure by Lemma~\ref{lem:extension}.  The resulting expression is a product over vertices and therefore independent of the ordering.

  (ii) In a topological ordering, $v_n$ has no children, so $x_{v_n}$ appears in (i) only in the factor $k_{v_n}$, whose $\mu_{v_n}$-integral is $1$ for every value of the parents.  Integrating out $x_{v_n}$ therefore gives $\rho^{(n-1)}$; repeating the argument for $v_{n-1},\ldots,v_{j+1}$ (each of which has no children among the remaining vertices) gives the claim.  All interchanges of integration are justified by Tonelli's theorem, since every factor is non-negative.

  (iii) By (ii), $\rho^{(j)}=E_{v_j}\rho^{(j-1)}$ is the marginal of $\rho_V$ on $V^{(j)}$.  Marginalizing it further onto $\{v_j\}$ and using \eqref{eq:family_from_extension} with $A=V^{(j-1)}$ gives 
  \begin{center}
  $\rho_{v_j}=T_{v_j}\Pi_{V^{(j-1)}\to\Pa(v_j)}\rho^{(j-1)}=T_{v_j}\rho_{\Pa(v_j)}$. \notag
  \end{center}

  (iv) By (ii) and \eqref{eq:extension},  
  \begin{align}
  \rho^{(j)}(dx_{V^{(j-1)}},dx_{v_j})&=\rho^{(j-1)}(dx_{V^{(j-1)}})\,\nonumber\\
  &\quad \times k_{v_j}(x_{\Pa(v_j)},x_{v_j})\,\mu_{v_j}(dx_{v_j}), \notag
  \end{align}
  which exhibits $k_{v_j}(x_{\Pa(v_j)},\cdot)$ as a conditional density of $x_{v_j}$ given $x_{V^{(j-1)}}$.  It depends on $x_{V^{(j-1)}}$ only through $x_{\Pa(v_j)}$, which is the stated conditional independence.
\end{proof}

Proposition~\ref{prop:factor} shows that the joint law of a Bayesian network is generated from the root prior by a product of extension operators, and that the familiar marginal recursion $\rho_v=T_v\rho_{\Pa(v)}$ requires the \emph{joint} parental marginal $\rho_{\Pa(v)}$, which in general is not determined by the single-vertex marginals of the parents.  We say that a probability measure $P$ on $\Omega_V$ satisfies the \emph{directed local Markov property} of $G$ if, for every $v\in V$, $x_v$ is conditionally independent under $P$ of $x_{\mathrm{ND}(v)\setminus\Pa(v)}$ given $x_{\Pa(v)}$; for a root $v$ this means that $x_v$ is independent of $x_{\mathrm{ND}(v)}$.  Part (iv) is the weaker statement in which $\mathrm{ND}(v)$ is replaced by the predecessors of $v$ in one fixed ordering; Theorem~\ref{thm:algebra}(iii) upgrades it to the local property.  The converse---every distribution with a density with respect to $\mu_V$ that satisfies the directed local Markov property of $G$ factorizes as in \eqref{eq:final_factorization}---is the recursive-factorization theorem for DAGs \cite{Lauritzen1990}; it is used in Theorem~\ref{thm:algebra}.

\begin{corollary}[Affine structure]
  \label{cor:convex}
  Let $G$ be a DAG.
  \begin{enumerate}[label=(\roman*)]
    \item For each non-root $v$, the set of dominated Markov kernels from $\Omega_{\Pa(v)}$ to $\Omega_v$ is convex, and $k_v\mapsto T_v$ is affine.
    \item With all other kernels and the root prior held fixed, the map $k_v\mapsto\rho_V$ is affine; that is, $\rho_V$ is multi-affine in the kernels.
    \item With the operator graph held fixed, $\rho_R\mapsto\rho_V$ is the restriction to $\mathcal{P}(\Omega_R)$ of a linear map.  Consequently, for any $O\subseteq V$, the set of laws $\{\rho_O:\rho_R\in\mathcal{P}(\Omega_R)\}$ is convex.
  \end{enumerate}
  By contrast, the set of joint laws $\rho_V$ obtained from all operator graphs on a fixed $G$ with a fixed root prior is not convex in general.
\end{corollary}

\begin{proof}
  (i) If $k^{(1)}_v,k^{(2)}_v$ are transition densities and $t\in[0,1]$, then $k^{(t)}_v:=tk^{(1)}_v+(1-t)k^{(2)}_v$ is non-negative, jointly measurable, and integrates to $t+(1-t)=1$ in $x_v$ for every parent value; the associated kernel is measurable in the parents as a linear combination of measurable functions.  The push-forward operator \eqref{eq:push} is linear in $k$.  (ii) By Proposition~\ref{prop:factor}(i), $\rho_V$ is a product in which $k_v$ appears exactly once.  (iii) Each $E_v$ in \eqref{eq:recursion_op} is linear, and so is $\Pi_{V\to O}$; a linear map sends convex sets to convex sets.  For the final statement, let $G$ have a single root $h$ with $\rho_R=\delta_{h_0}$ and two children $a,b$, each with state space $\{0,1\}$ and counting measure.  Every operator graph on $G$ generates $\rho_V=\delta_{h_0}\otimes p_a\otimes p_b$ with $p_a:=k_a(h_0,\cdot)$ and $p_b:=k_b(h_0,\cdot)$, so the law of $(x_a,x_b)$ is the $2\times2$ matrix $p_ap_b^{\mathsf T}$, which has rank one.  Now take two probability vectors $p_1\neq p_2$ on $\{0,1\}$ and the two operator graphs with $k_a(h_0,\cdot)=k_b(h_0,\cdot)=p_1$ and $k_a(h_0,\cdot)=k_b(h_0,\cdot)=p_2$, respectively, so that the same law is used for $a$ and $b$ within each graph.  The mixture of the two generated laws has $(a,b)$-matrix $\tfrac12(p_1p_1^{\mathsf T}+p_2p_2^{\mathsf T})$.  Since $p_1$ and $p_2$ both have entries summing to one and $p_1\neq p_2$, they are linearly independent, so this matrix has rank two and is not of the form $p_ap_b^{\mathsf T}$.  (If only one of the two children changed its law between the two graphs, the mixture would remain of rank one, which is why the same law is used for $a$ and $b$.)
\end{proof}

The convexity that is relevant for Bayesian inference is that of part~(iii): predictive distributions are linear in the prior.

\begin{theorem}[Marginalization by composition]
  \label{thm:marg}
  Let $\Tc_G$ be an operator graph with roots $R$, and let $O\subseteq V\setminus R$.
  \begin{enumerate}[label=(\roman*)]
    \item For every $x_R\in\Omega_R$, the measure $\Pi_{V\to O}\,E_{v_n}\cdots E_{v_{n_R+1}}\,\delta_{x_R}$ is a probability measure on $\Omega_O$ with density
    \begin{equation}
      p(x_O\mid x_R)=\int_{\Omega_{V\setminus(R\cup O)}}\ \prod_{v\notin R}k_v(x_{\Pa(v)},x_v)\ d\mu_{V\setminus(R\cup O)}.
      \label{eq:marg_general}
    \end{equation}
    \item \emph{(Layered graphs.)} Suppose $V=H\sqcup\Theta\sqcup X$ (where $\sqcup$ denotes a disjoint union) with $R=H$, $\Pa(v)\subseteq H\cup\Theta$ for $v\in\Theta$, and $\Pa(v)\subseteq\Theta\cup X$ for $v\in X$.  Then $p(\Theta\mid H):=\prod_{v\in\Theta}k_v$ and $p(X\mid\Theta):=\prod_{v\in X}k_v$ are transition densities of dominated kernels from $\Omega_H$ to $\Omega_\Theta$ and from $\Omega_\Theta$ to $\Omega_X$, with \emph{layer operators} $T_{H\to\Theta}$ and $T_{\Theta\to X}$, and the \emph{total forward operator}
    \begin{equation}
      T_{H\to X}:=T_{\Theta\to X}\circ T_{H\to\Theta}
      \label{eq:full_forward}
    \end{equation}
    satisfies, for every $x_H$,
    \begin{equation}
      p(X\mid H)=\int_{\Omega_\Theta}p(X\mid\Theta)\,p(\Theta\mid H)\,d\mu_\Theta ,
      \label{eq:marg}
    \end{equation}
    where $p(X\mid H)$ is the density of $T_{H\to X}\,\delta_{x_H}$ with respect to $\mu_X$.
    \item \emph{(Sectors.)} If, in addition, $\Theta=\Theta_1\sqcup\cdots\sqcup\Theta_S$ and $H=H_1\sqcup\cdots\sqcup H_S$ with $\Pa(v)\subseteq H_s$ for $v\in\Theta_s$, then $T_{H\to\Theta}=\bigotimes_{s=1}^S T_{H_s\to\Theta_s}$.
  \end{enumerate}
\end{theorem}

\begin{proof}
  (i) By Proposition~\ref{prop:factor}(i) with $\rho_R=\delta_{x_R}$, $E_{v_n}\cdots E_{v_{n_R+1}}\delta_{x_R}=\delta_{x_R}\otimes\bigl(\prod_{v\notin R}k_v\bigr)\mu_{V\setminus R}$; its marginal on $O$ is obtained by integrating out the coordinates in $V\setminus(R\cup O)$, which gives \eqref{eq:marg_general}.  It is a probability measure by Lemma~\ref{lem:extension}.
  (ii) The products $\prod_{v\in\Theta}k_v$ and $\prod_{v\in X}k_v$ are non-negative and jointly measurable.  To see that each integrates to $1$, integrate over $x_\Theta$ (respectively $x_X$) in reverse topological order: each step integrates a factor $k_v$ whose variable $x_v$ appears in no remaining factor, giving $1$ by Tonelli's theorem.  Equation \eqref{eq:marg} is then \eqref{eq:marg_general} with $O=X$, written via the Chapman--Kolmogorov equation \eqref{eq:CK}.
  (iii) The kernel density $\prod_s\prod_{v\in\Theta_s}k_v$ is a product of factors depending on disjoint sets of variables, which is the tensor product of kernels.
\end{proof}

Theorem~\ref{thm:marg} is the precise sense in which hierarchical marginalization over latent variables is an operation on the graph: the conditional law of the observations given the hyperparameters is the image of the Dirac input under a composition of Markov operators.  A formulation as a \emph{sum} over directed paths is available in general only for graphs in which every non-root vertex has a single parent: the family operator of a vertex with several parents acts on the joint law of its parents (Proposition~\ref{prop:factor}(iii)), and this joint law is not a linear function of the single-vertex marginals of the parents.  On single-parent graphs the path sum is the Neumann series of an operator Laplacian (Theorem~\ref{thm:kernel}).

\begin{figure*}[th!]
\includegraphics[width=\textwidth]{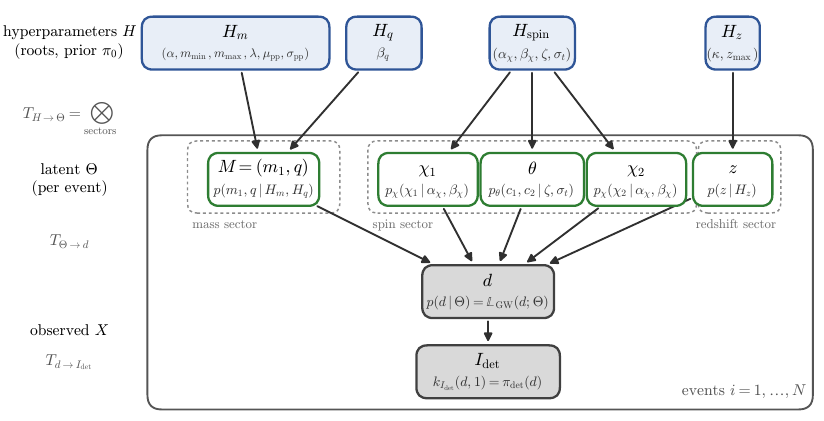}
\caption{The canonical DAG $G_{\rm phys}$ of Definition~\ref{def:canonical}.  The roots are the hyperparameter vertices $H=\{H_m,H_q,H_{\rm spin},H_z\}$, each shown with its hyperparameters.  Each latent vertex of $\Theta=\{M,\chi_1,\chi_2,\theta,z\}$ and each observed vertex of $X=\{d,I_{\rm det}\}$ is shown with its transition density, Eqs.~\eqref{eq:mass_cpd}, \eqref{eq:beta_dist}, \eqref{eq:tilt_joint}, \eqref{eq:redshift_cpd}, \eqref{eq:signal_kernel}, and \eqref{eq:det_pipeline}.  The dashed boxes mark the mass, spin, and redshift sectors, whose disjoint parent sets give the tensor product $T_{H\to\Theta}$ of Eq.~\eqref{eq:tensor}.  The plate denotes the $N$ copies $\Theta_i\sqcup X_i$ of the catalog graph $G^{(N)}_{\rm phys}$, which share the hyperparameter vertices.  The detection indicator $I_{\rm det}$ is a child of the data $d$ only (Remark~\ref{rem:detection_child}).}
\label{fig:canonical_dag}
\end{figure*}

\subsection{Explicit Specification of the Canonical BBH Population Model}
\label{Subsubsec:CanonicalDAG}

\begin{definition}[Canonical DAG]
  \label{def:canonical}
  The \emph{canonical DAG} is the directed acyclic graph $G_{\rm phys}=(V,E)$ with vertex partition $V=H\sqcup\Theta\sqcup X$ defined as follows.
  \begin{enumerate}[label=(\alph*)]
    \item The \emph{hyperparameter layer} is $H=\{H_m,H_q,H_{\rm spin},H_z\}$, where the vertex $H_m$ takes values $(\alpha,m_{\min},m_{\max},\lambda,\mu_{\rm pp},\sigma_{\rm pp})$ (primary-mass distribution), where every value in $\Omega_{H_m}$ satisfies $0<m_{\rm lo}\leq m_{\min}<\min(m_{\max},m_{\rm pp,max})$ and $m_{\max}\leq m_{\rm hi}$, so that in particular $m_{\min}>0$ and the normalizations \eqref{eq:CPL_def} and \eqref{eq:CG_def} are strictly positive, $H_q$ takes values $\beta_q$ (mass-ratio distribution; called \texttt{beta} in \texttt{gwpopulation}, written $\beta_q$ here to keep $\beta$ free for the selection function \eqref{eq:beta_path}), $H_{\rm spin}$ takes values $(\alpha_\chi,\beta_\chi,\zeta,\sigma_t)$ (spin magnitudes and tilts), and $H_z$ takes values $(\kappa,z_{\max})$ (redshift evolution).  The hyperparameter vector is $\Lambda=x_H\in\Omega_H=\Omega_{H_m}\times\Omega_{H_q}\times\Omega_{H_{\rm spin}}\times\Omega_{H_z}$, with prior $\pi_0=\pi_{0,m}\otimes\pi_{0,q}\otimes\pi_{0,{\rm spin}}\otimes\pi_{0,z}$.
    \item The \emph{latent layer} is $\Theta=\{M,\chi_1,\chi_2,\theta,z\}$, the true (noise-free) parameters of an event: the mass vertex $M$ takes values $(m_1,q)\in\Omega_M:=[m_{\rm lo},m_{\rm hi}]\times[0,1]$, with $m_{\rm hi}$ enclosing the prior support of $m_{\max}$ and the upper truncation $m_{\rm pp,max}$ of the Gaussian component (Section~\ref{Sec:mass_cpd}); for $i=1,2$, $\chi_i\in[0,1]$ is a spin magnitude; the tilt vertex $\theta$ takes values $c=(c_1,c_2)\in[-1,1]^2$, where $c_i:=\cos\theta_i$ is the cosine of the tilt angle $\theta_i$ of the $i$th black hole; and $z\in[0,z_{\rm hi}]$ is the redshift, with $z_{\rm hi}$ enclosing the prior support of $z_{\max}$.
    \item The \emph{observed layer} is $X=\{d,I_{\rm det}\}$: the strain data $d\in\Omega_d$ of the event and the detection indicator $I_{\rm det}\in\{0,1\}$.
    \item The parent sets are $\Pa(M)=\{H_m,H_q\}$, $\Pa(\chi_1)=\Pa(\chi_2)=\Pa(\theta)=\{H_{\rm spin}\}$, $\Pa(z)=\{H_z\}$, $\Pa(d)=\Theta$, and $\Pa(I_{\rm det})=\{d\}$.  Equivalently, $E$ consists of the directed edges $(H_m,M)$, $(H_q,M)$, $(H_{\rm spin},\chi_1)$, $(H_{\rm spin},\chi_2)$, $(H_{\rm spin},\theta)$, $(H_z,z)$, $(\vartheta,d)$ for every $\vartheta\in\Theta$, and $(d,I_{\rm det})$.
    \item \emph{(Catalog.)} For a catalog of $N$ events, $G^{(N)}_{\rm phys}$ consists of the hyperparameter layer $H$ together with $N$ copies $\Theta_i\sqcup X_i$ ($i=1,\ldots,N$) of the latent and observed layers, each with the parent structure of (d) and the \emph{same} hyperparameter vertices.  The event layers are conditionally independent given $H$.
  \end{enumerate}
\end{definition}

The graph $G_{\rm phys}$ (Fig.~\ref{fig:canonical_dag}) is layered in the sense of Theorem~\ref{thm:marg}(ii), and its latent layer splits into the sectors $\{M\}$, $\{\chi_1,\chi_2,\theta\}$, $\{z\}$ with disjoint parent sets, so Theorem~\ref{thm:marg}(iii) applies.  The primary mass $m_1$ and the mass ratio $q$ are carried by \emph{one} vertex $M$: the \texttt{two\_component\_primary\_mass\_ratio} kernel \eqref{eq:mass_cpd} is a joint law of $(m_1,q)$ in which $q$ depends on $m_1$, and Section~\ref{Sec:edge_cpd_consistency} shows that drawing $m_1$ and $q$ as two vertices with common parents and no edge between them would assert a false independence.  For the same reason the two tilts are carried by one vertex $\theta$: the \texttt{iid\_spin\_orientation\_gaussian\_isotropic} kernel \eqref{eq:tilt_joint} is a joint law of $(c_1,c_2)$ in which the two tilts are correlated, whereas the two spin magnitudes are independent given $H_{\rm spin}$ and occupy separate vertices.  The detection indicator is a child of the data, not of $\Theta$; Section~\ref{Sec:detectionnode} shows that this is what reproduces the standard selection-corrected likelihood.  We now state the transition density of every vertex of the canonical \texttt{gwpopulation} model.

\subsubsection{Mass Submodel}
\label{Sec:mass_cpd}

For the \texttt{two\_component\_primary\_mass\_ratio} model of \texttt{gwpopulation} \cite{2019PhRvD.100d3030T}, which builds on the power-law-plus-peak parameterization of Ref.~\cite{2018ApJ...856..173T}, define the following normalization constants.  Each integral below is evaluated in closed form and depends only on the hyperparameters.

The \emph{power-law normalization} is
\begin{equation}
  C_{\rm PL}(\alpha,m_{\min},m_{\max})
  := \int_{m_{\min}}^{m_{\max}} m_1^{-\alpha}\,dm_1,
  \label{eq:CPL_def}
\end{equation}
which evaluates to
$(m_{\max}^{1-\alpha}-m_{\min}^{1-\alpha})/(1-\alpha)$
for $\alpha\neq 1$, and to $\ln(m_{\max}/m_{\min})$ for $\alpha=1$.

The \emph{mass-ratio normalization} (conditional on $m_1$) is
\begin{equation}
  C_q(\beta_q,m_1,m_{\min})
  := \int_{m_{\min}/m_1}^{1} q^{\beta_q}\,dq,
  \label{eq:Cq_def}
\end{equation}
which evaluates to $[1-(m_{\min}/m_1)^{\beta_q+1}]/(\beta_q+1)$ for
$\beta_q\neq -1$, and to $\ln(m_1/m_{\min})$ for $\beta_q=-1$; for $m_1>m_{\min}$ these values are finite and strictly positive for every real $\beta_q$, because $m_{\min}>0$ (Definition~\ref{def:canonical}(a)) makes the lower limit strictly positive.  Note that
the lower limit $m_{\min}/m_1\in(0,1)$ enforces $m_2=q\,m_1\geq
m_{\min}$.

The \emph{Gaussian-component normalization} is
\begin{align}
  \mathcal{N}_{\rm pp}(m_1)&:=\frac{1}{\sigma_{\rm pp}\sqrt{2\pi}}\,
       e^{-(m_1-\mu_{\rm pp})^2/(2\sigma_{\rm pp}^2)},\nonumber\\
  C_G(\mu_{\rm pp},\sigma_{\rm pp},m_{\min})
  &:= \int_{m_{\min}}^{m_{\rm pp,max}}\mathcal{N}_{\rm pp}(m_1)\,dm_1,
  \label{eq:CG_def}
\end{align}
which evaluates to 
\begin{align}
\Phi_{\mathcal N}[(m_{\rm pp,max}-\mu_{\rm pp})/\sigma_{\rm pp}]-
\Phi_{\mathcal N}[(m_{\min}-\mu_{\rm pp})/\sigma_{\rm pp}]\,,    
\end{align}
where $\Phi_{\mathcal N}(x):=(2\pi)^{-1/2}
\int_{-\infty}^x e^{-t^2/2}\,dt$ is the cumulative distribution function (CDF) of the standard normal distribution.  Here $\mu_{\rm pp}$ and $\sigma_{\rm pp}$ are the location and width of the Gaussian (``peak'') component, and $m_{\rm pp,max}$ is its fixed upper truncation (\texttt{gaussian\_mass\_maximum} in \texttt{gwpopulation}, $100\,M_\odot$ by default), which is a model constant rather than a hyperparameter and in general differs from $m_{\max}$.  Below, we drop the arguments of $C_{\rm PL}$, $C_q$, and $C_G$ when they are clear from the context.

With the indicator functions, $\bone_{\rm PL}(m_1):=\bone_{[m_{\min},m_{\max}]}(m_1)$ and $\bone_{\rm pp}(m_1):=\bone_{[m_{\min},m_{\rm pp,max}]}(m_1)$ of the two component supports (where $\bone_S$ denotes the indicator function of a set $S$), the joint conditional PDF of the primary mass and mass ratio, i.e.\ the transition density of the mass vertex $M$, is then
  \begin{align}
  p(m_1,q\mid H_m,H_q)
  &= \frac{q^{\beta_q}}{C_q(\beta_q,m_1,m_{\min})}
    \nonumber\\
  &\quad\times\biggl[\frac{(1-\lambda)\,m_1^{-\alpha}\,\bone_{\rm PL}(m_1)}{C_{\rm PL}}\nonumber\\
  &\qquad\qquad+
   \frac{\lambda\,\mathcal{N}_{\rm pp}(m_1)\,\bone_{\rm pp}(m_1)}
           {C_G}\biggr],
  \label{eq:mass_cpd}
  \end{align}
valid for $m_1>m_{\min}$ and $q\in[m_{\min}/m_1,1]$,
and zero otherwise (the line $m_1=m_{\min}$, where $C_q=0$, has measure zero).  The parameter $\lambda\in[0,1]$ is the Gaussian
mixing fraction.  Direct integration confirms $\iint p(m_1,q\mid
H)\,dq\,dm_1=1$: the $q$-integral gives $1$ by definition of $C_q$,
and the $m_1$-integral then combines the power-law and Gaussian
components, each of which integrates to $1$ by definition of $C_{\rm PL}$
and $C_G$, with weights $(1-\lambda)$ and $\lambda$, giving $(1-\lambda)+\lambda=1$.  Note that \eqref{eq:mass_cpd} factorizes as $p(m_1\mid H_m)\,p(q\mid m_1,\beta_q,m_{\min})$ with $p(q\mid m_1,\beta_q,m_{\min})=q^{\beta_q}/C_q(\beta_q,m_1,m_{\min})$, which depends on $m_1$.

\subsubsection{Spin Submodel}
\label{Sec:spin_cpd}

For the combined \texttt{iid\_spin\_magnitude\_beta} \cite{2019PhRvD.100d3012W} and
\texttt{iid\_spin\_orientation\_gaussian\_isotropic} \cite{2017PhRvD..96b3012T} model, let
$H_{\rm spin}=(\alpha_\chi,\beta_\chi,\zeta,\sigma_t)$ with
$\alpha_\chi,\beta_\chi>0$, $\zeta\in[0,1]$, $\sigma_t>0$.  (The mixing fraction $\zeta$ is called \texttt{xi\_spin} in \texttt{gwpopulation}; we write $\zeta$ to keep $\xi$ free for the eliminated vertices of Section~\ref{Sec:refine}.)

The \emph{spin-magnitude distribution} for each black hole is a Beta
distribution on $[0,1]$ (maximum spin magnitude $a_{\max}=1$):
\begin{equation}
  p_\chi(\chi\mid\alpha_\chi,\beta_\chi)
  := \frac{\chi^{\alpha_\chi-1}(1-\chi)^{\beta_\chi-1}}{B(\alpha_\chi,\beta_\chi)},
  \quad \chi\in[0,1],
  \label{eq:beta_dist}
\end{equation}
where $B(\alpha_\chi,\beta_\chi)=\Gamma(\alpha_\chi)\Gamma(\beta_\chi)/
\Gamma(\alpha_\chi+\beta_\chi)$ is the Beta function (the normalization).
This density is unbounded at $\chi=0$ for $\alpha_\chi<1$ and at $\chi=1$ for $\beta_\chi<1$, and it is not square-integrable when $\alpha_\chi\leq\tfrac12$ or $\beta_\chi\leq\tfrac12$, because $\int_0^{1/2}\chi^{2(\alpha_\chi-1)}\,d\chi$ diverges exactly when $\alpha_\chi\leq\tfrac12$ and, symmetrically, $\int_{1/2}^1(1-\chi)^{2(\beta_\chi-1)}\,d\chi$ diverges exactly when $\beta_\chi\leq\tfrac12$; it is, however, always a probability density, which is all the $L^1$ and measure-theoretic results require.

The \emph{spin-tilt distribution} in $c=(c_1,c_2)\in[-1,1]^2$ is
an isotropic-Gaussian mixture at the level of the binary.  Its normalization constant is
\begin{align}
  C_t(\sigma_t)
  :=& \int_{-1}^{1}
       \frac{1}{\sigma_t\sqrt{2\pi}}\,
       e^{-(c-1)^2/(2\sigma_t^2)}\,dc\nonumber\\
  =& \Phi_{\mathcal N}\!\left(\tfrac{2}{\sigma_t}\right)-\Phi_{\mathcal N}(0),
  \label{eq:Ct}
\end{align}
and the tilt density of the binary is
\begin{equation}
  p_\theta(c_1,c_2\mid\zeta,\sigma_t)
  := \frac{1-\zeta}{4}
     + \zeta\prod_{i=1}^2\frac{e^{-(c_i-1)^2/(2\sigma_t^2)}}
            {C_t(\sigma_t)\,\sigma_t\sqrt{2\pi}}.
  \label{eq:tilt_joint}
\end{equation}
Here $\zeta$ is the fraction of binaries in which \emph{both} spins are drawn from the preferentially aligned
(Gaussian) component, while $1-\zeta$ is the fraction in which both are isotropic (uniform over
$[-1,1]$).  Integrating \eqref{eq:tilt_joint} over $c_2$ gives the marginal density of a single tilt,
\begin{equation}
  p_c(c\mid\zeta,\sigma_t)
  = \frac{1-\zeta}{2}
     + \frac{\zeta\,e^{-(c-1)^2/(2\sigma_t^2)}}
            {C_t(\sigma_t)\,\sigma_t\sqrt{2\pi}},
  \quad c\in[-1,1],
  \label{eq:tilt_dist}
\end{equation}
but \eqref{eq:tilt_joint} is not the product $p_c(c_1)\,p_c(c_2)$: a direct computation gives $\mathrm{Cov}(c_1,c_2)=\zeta(1-\zeta)\,\bar c_G^{\,2}>0$ for $0<\zeta<1$, where $\bar c_G>0$ is the mean of the truncated Gaussian component.  Equivalently, \eqref{eq:tilt_joint} is the result of eliminating a per-binary label $\ell\in\{\text{aligned},\text{isotropic}\}$ with $P(\ell=\text{aligned})=\zeta$ that is a parent of both tilts; since such a label has two children, the elimination condition of Definition~\ref{def:refine} requires the two tilts to be grouped into the single vertex $\theta$ first (Theorem~\ref{thm:coarsegrain} and Remark~\ref{rem:coarsegrain}(c)).  The transition densities of the spin vertices are $k_{\chi_i}=p_\chi(\chi_i\mid\alpha_\chi,\beta_\chi)$ for $i=1,2$ and $k_\theta=p_\theta(c_1,c_2\mid\zeta,\sigma_t)$, so that the joint spin CPD factorizes
as
\begin{align}
  p(\chi_1,\chi_2,c_1,c_2\mid H_{\rm spin})
  &= p_\theta(c_1,c_2\mid\zeta,\sigma_t)\nonumber\\
  &\quad\times\prod_{i=1}^{2}p_\chi(\chi_i\mid\alpha_\chi,\beta_\chi),
  \label{eq:spin_cpd}
\end{align}
where $c_i=\cos\theta_i$.

\subsubsection{Redshift Submodel}
\label{Sec:redshift_cpd}

For \texttt{PowerLawRedshift} \cite{2018ApJ...863L..41F} with $H_z=(\kappa,z_{\max})$, define
the comoving volume element $dV_c/dz(z) = 4\pi c\,d_C^2(z)/[H_0
E(z)]$ with $E(z)=[\Omega_{\rm m}(1+z)^3+\Omega_\Lambda]^{1/2}$ and $d_C(z)$
the comoving distance, and the normalization constant
\begin{equation}
  C_z(\kappa,z_{\max})
  := \int_0^{z_{\max}}
       (1+z')^{\kappa-1}\,
       \frac{dV_c}{dz'}(z')\,dz'.
  \label{eq:Cz}
\end{equation}
The redshift CPD is
\begin{equation}
  p(z\mid H_z)
  = \frac{1}{C_z(\kappa,z_{\max})}\,
    (1+z)^{\kappa-1}\,
    \frac{dV_c}{dz}(z),
  \label{eq:redshift_cpd}
\end{equation}
for $z\in[0,z_{\max}]$.  This is proportional to the differential
comoving volume times $(1+z)^{\kappa-1}$, representing a merger rate
density $\mathcal{R}(z)\propto(1+z)^\kappa$ in the source frame; the
additional factor of $(1+z)^{-1}$ converts from source-frame to
detector-frame rate.  (Here $c$ is the speed of light and $\Omega_{\rm m},\Omega_\Lambda$ are cosmological density parameters, not state spaces.  In \texttt{gwpopulation}, $\kappa$ is called \texttt{lamb} and $z_{\max}$ is a fixed model constant, $z_{\max}=2.3$ by default; we keep $z_{\max}$ in $H_z$ for generality.)

\subsubsection{Data, Detection, and Selection}
\label{Sec:lik_det}
\label{Sec:detectionnode}

The data vertex has the transition density
\begin{equation}
  k_d(x_\Theta,d)
  := p(d\mid\Theta)
  = \mathbb{L}_{\rm GW}(d;\Theta),
  \label{eq:signal_kernel}
\end{equation}
the gravitational-wave likelihood (the sampling density of the strain data given the true source parameters), whose push-forward is the \emph{signal-model operator} $T_{\Theta\to d}$.  The detection vertex has the kernel
\begin{equation}
  k_{I_{\rm det}}(d,1)=\pi_{\rm det}(d),\qquad k_{I_{\rm det}}(d,0)=1-\pi_{\rm det}(d),
  \label{eq:det_pipeline}
\end{equation}
where $\pi_{\rm det}:\Omega_d\to[0,1]$ is measurable: the probability that the search pipeline flags data $d$ as a detection.  For a deterministic threshold, $\pi_{\rm det}=\mathbf{1}_{\mathcal{D}}$ with $\mathcal{D}=\{d:{\rm SNR}(d)>{\rm SNR}_{\rm thr}\}$, the detectable region, for a detection statistic ${\rm SNR}(d)$ (e.g.\ the network signal-to-noise ratio) and a threshold ${\rm SNR}_{\rm thr}$.  The \emph{detection probability} of a source is the Chapman--Kolmogorov composition along $\Theta\to d\to I_{\rm det}$, evaluated at $I_{\rm det}=1$:
\begin{align}
  p_{\rm det}(\Theta)
  &:= \int_{\Omega_d}\pi_{\rm det}(d)\,p(d\mid\Theta)\,d\mu_d(d)\nonumber\\
  &\;= \bigl(T_{d\to I_{\rm det}}T_{\Theta\to d}\,\delta_{x_\Theta}\bigr)(\{1\}).
  \label{eq:pdet_path}
\end{align}
By Theorem~\ref{thm:marg}(ii)--(iii), with the latent layer kernel $p(\Theta\mid H)=p(m_1,q\mid H_m,H_q)\,p(\chi_1,\chi_2,c_1,c_2\mid H_{\rm spin})\,p(z\mid H_z)$, the joint distribution of one event factorizes as
\begin{align}
  p(H,\Theta,X)
  &= \pi_0(H)\, p(m_1,q\mid H_m,H_q)\nonumber\\
  &\quad\times p(\chi_1,\chi_2,c_1,c_2\mid H_{\rm spin})\,p(z\mid H_z)\nonumber\\
  &\quad\times p(d\mid\Theta)\,k_{I_{\rm det}}(d,I_{\rm det}),
  \label{eq:joint}
\end{align}
where $\pi_0(H)$ denotes the density, with respect to $\mu_H$, of the product prior $\pi_0$ of Definition~\ref{def:canonical}(a) (in general $\pi_0(H)\,\mu_H(dH)$ is read as $\pi_0(dH)$, as in Proposition~\ref{prop:factor}(i)), and
\begin{equation}
  T_{H\to\Theta}=T_{H_m,H_q\to M}\otimes T_{H_{\rm spin}\to(\chi_1,\chi_2,\theta)}\otimes T_{H_z\to z}.
  \label{eq:tensor}
\end{equation}
The \emph{population likelihood} of data $d$ and the \emph{selection function} are
\begin{align}
  p(d\mid\Lambda) &:= \int_{\Omega_\Theta}p(d\mid\Theta)\,p(\Theta\mid\Lambda)\,d\mu_\Theta,
  \label{eq:pop_lik}\\
  \beta(\Lambda)
  &:= \int_{\Omega_d}\pi_{\rm det}(d)\,p(d\mid\Lambda)\,d\mu_d \nonumber\\
  &\;= \int_{\Omega_\Theta}p_{\rm det}(\Theta)\,p(\Theta\mid\Lambda)\,d\mu_\Theta \nonumber\\
  &\;= \bigl(T_{H\to I_{\rm det}}\,\delta_\Lambda\bigr)(\{1\}),
  \label{eq:beta_path}
\end{align}
where $T_{H\to I_{\rm det}}:=T_{d\to I_{\rm det}}T_{\Theta\to d}T_{H\to\Theta}$ and the two integrals agree by Tonelli's theorem.  Thus $\beta(\Lambda)$ is the probability that the forward operator assigns to the detectable outcome; it is obtained by applying a composition of Markov operators to $\delta_\Lambda$ and evaluating the result on $\{1\}$, rather than being an external correction.

\begin{definition}[Selection-conditioned likelihood]
  \label{def:selection}
  Assume $\beta(\Lambda)>0$ on $\Omega_H$.  The \emph{selection-conditioned} single-event density is the conditional density of $d$ given $I_{\rm det}=1$,
  \begin{equation}
    p_{\rm sel}(d\mid\Lambda) := \frac{\pi_{\rm det}(d)\,p(d\mid\Lambda)}{\beta(\Lambda)},
    \label{eq:psel}
  \end{equation}
  a probability density on $\Omega_d$.  For a catalog of $N$ detected events with data $d_1,\ldots,d_N$, modelled as independent draws from $p_{\rm sel}(\cdot\mid\Lambda)$ (equivalently, a Poisson process whose rate is marginalized under a scale-invariant prior \cite{2019MNRAS.486.1086M}), the likelihood is
  \begin{equation}
    \mathbb{L}_N(\Lambda)=\prod_{i=1}^N p_{\rm sel}(d_i\mid\Lambda)
    \;\propto\;\frac{\prod_{i=1}^N p(d_i\mid\Lambda)}{\beta(\Lambda)^N},
    \label{eq:hlik}
  \end{equation}
  where the omitted factor $\prod_i\pi_{\rm det}(d_i)$ does not depend on $\Lambda$ (and equals $1$ for a deterministic threshold).
\end{definition}

The catalog version of \eqref{eq:pop_lik} follows from Theorem~\ref{thm:marg}(i) applied to $G^{(N)}_{\rm phys}$: the kernels of distinct events involve disjoint latent variables, so Fubini's theorem gives $p(d_1,\ldots,d_N\mid\Lambda)=\prod_ip(d_i\mid\Lambda)$.

\begin{remark}[Why the detection indicator is a child of the data]
  \label{rem:detection_child}
  If the detection indicator were instead drawn as a child of $\Theta$, conditionally independent of the observed data given $\Theta$ (with kernel $p_{\rm det}(\Theta)$), the likelihood of a detected event would become $\int p(d_i\mid\Theta)\,p_{\rm det}(\Theta)\,p(\Theta\mid\Lambda)\,d\Theta/\beta(\Lambda)$.  This contains an extra factor $p_{\rm det}(\Theta)$ in the numerator, so it differs from the standard likelihood \eqref{eq:hier_lik} and biases inference; this is the `unphysical DAG' of Essick and Fishbach \cite{essick2024}, who demonstrate such biases in GW population inference, and the graph $\Theta\to d\to I_{\rm det}$ used here is their physical one.  In the unphysical DAG the vertex $d$ is not removed: the edge $d\to I_{\rm det}$ is replaced by an edge $\Theta\to I_{\rm det}$ carrying the marginal kernel $p_{\rm det}(\Theta)$ of \eqref{eq:pdet_path}.  The reason this changes the likelihood is that the replacement preserves the conditional law of $I_{\rm det}$ given $\Theta$, namely $P(I_{\rm det}=1\mid\Theta)=p_{\rm det}(\Theta)$, but not the joint law of $(d,I_{\rm det})$ given $\Theta$, and the likelihood uses the joint law because $d$ is observed (Section~\ref{Sec:edge_cpd_consistency}, Cases~1 and~2).  In practice, $p(d_i\mid\Theta)$ is evaluated by reweighting parameter-estimation posterior samples, $p(d_i\mid\Theta)\propto p(\Theta\mid d_i)/\pi_{\rm PE}(\Theta)$, where $\pi_{\rm PE}$ is the sampling prior; the posterior is a computational device, not a kernel of the graph.  If the data are replaced by a lower-dimensional statistic $y=s(d)$, the same structure must be kept: the kernel of $y$ is its sampling density $p(y\mid\Theta)$, and the detection indicator must be a child of the observed statistic.
\end{remark}

\begin{remark}[Approximations of the detection probability]
  \label{rem:pdet_approx}
  To leading post-Newtonian order the network signal-to-noise ratio is dominated by the detector-frame total mass, the mass ratio, and the luminosity distance, with spins entering as sub-leading corrections.  Numerical implementations (deferred to a companion paper) therefore often replace $p_{\rm det}(\Theta)$ by an approximation $p_{\rm det}(m_1,q,z):=\int p_{\rm det}(\Theta)\,\pi_{\rm ref}(\chi_1,\chi_2,c_1,c_2)\,d\chi_1\,d\chi_2\,dc_1\,dc_2$ for a reference spin distribution $\pi_{\rm ref}$, or by a neural-network surrogate trained on injections.  These are approximations of the function $p_{\rm det}$ entering $\beta(\Lambda)$ in \eqref{eq:beta_path}; they do not change the graph.
\end{remark}

\begin{definition}[Observational equivalence]
  \label{def:obs_equiv}
  Two hyperparameter values $\Lambda,\Lambda'\in\Omega_H$ are \emph{observationally equivalent}, written $\Lambda\sim\Lambda'$, if they induce the same selection-conditioned law of the data of a detected event:
  \begin{equation}
    p_{\rm sel}(d\mid\Lambda)=p_{\rm sel}(d\mid\Lambda')
    \quad\text{for $\mu_d$-almost every }d.
    \label{eq:obs_equiv}
  \end{equation}
  For models indexed by different DAGs $G_\iota$ ($\iota\in\mathcal{I}$) sharing the same data space, the same definition applies to pairs $(\iota,\Lambda)$ and $(\iota',\Lambda')$.
\end{definition}

\subsection{Consistency Between Graph Structure and CPD Factorization}
\label{Sec:edge_cpd_consistency}

An operator graph is faithful to the probability model it is meant to represent only if the factorization asserted by its DAG (Proposition~\ref{prop:factor}) is the factorization of the CPDs actually implemented.  The conditional independences asserted by a DAG are read off by d-separation: if two sets of vertices $A$ and $B$ are d-separated by $C$ in $G$, then $x_A$ and $x_B$ are conditionally independent given $x_C$, written $x_A\perp x_B\mid x_C$, under every distribution of the form \eqref{eq:final_factorization} (the directed global Markov property \cite{Lauritzen1990,Lauritzen1996}).  The requirement has two directions.

\paragraph{Case 1: the graph must not assert an independence that the CPD does not have.}
Suppose the mass sector were drawn with two vertices $m_1$ and $q$, both with parent set $\{H_m,H_q\}$, no edge between them, and the data vertex $d$ as their only common child.  Every path between $m_1$ and $q$ either passes through a parent in $\{H_m,H_q\}$ (blocked when conditioning on $H$) or through the collider $d$ (blocked because neither $d$ nor its descendant $I_{\rm det}$ is conditioned on).  Hence $m_1$ and $q$ are d-separated by $H$, and the graph asserts $m_1\perp q\mid H$, i.e.\ $p(m_1,q\mid H)=p(m_1\mid H)\,p(q\mid H)$.  This is false for \eqref{eq:mass_cpd}, in which the conditional density of $q$ depends on $m_1$ through $C_q(\beta_q,m_1,m_{\min})$ and through the support $q\geq m_{\min}/m_1$.  Two faithful representations exist: a single vertex $M=(m_1,q)$ with parents $\{H_m,H_q\}$ (adopted in Definition~\ref{def:canonical}), or two vertices with edges $H_m\to m_1$, $H_q\to m_1$, $H_m\to q$, $H_q\to q$, and $m_1\to q$, using the factorization noted after \eqref{eq:mass_cpd}.  The first is obtained from the second by grouping the convex set $\{m_1,q\}$ (Definition~\ref{def:refine}(c)), and both encode the same set of joint laws of $(m_1,q)$ given $H$: a product of kernels on the two-vertex graph is a kernel on $M$ by Definition~\ref{def:refine}(c), and conversely a transition density $k_M(x_H,(m_1,q))$ of the grouped vertex is the product of $k_{m_1}(x_H,m_1):=\int_0^1k_M(x_H,(m_1,q'))\,dq'$ and $k_q((x_H,m_1),q):=k_M(x_H,(m_1,q))/k_{m_1}(x_H,m_1)$, with $k_q$ replaced by a fixed probability density on $[0,1]$ where $k_{m_1}=0$; both are jointly measurable transition densities, and their product equals $k_M$ for Lebesgue-a.e.\ $(m_1,q)$ for every $x_H$.  The edge $H_q\to m_1$ is not needed for the kernel \eqref{eq:mass_cpd}, whose $m_1$-marginal depends only on $H_m$, but without it the two-vertex graph admits only kernels of $m_1$ that do not depend on $H_q$ and therefore encodes a strictly smaller family; both graphs, however, contain the kernel \eqref{eq:mass_cpd}.  The same argument applies without change to the two tilts: drawn as two vertices $\theta_1,\theta_2$, carrying the tilt cosines $c_1$ and $c_2$, with the common parent $H_{\rm spin}$ and no edge between them, they would be d-separated by $H$, which is false for the binary-level mixture \eqref{eq:tilt_joint}; hence the single tilt vertex $\theta$ of Definition~\ref{def:canonical}.

\paragraph{Case 2: the graph must not hide a coupling behind a compressed edge.}
Replacing a multi-step mechanism by a single edge is legitimate only if the joint law of all retained variables is preserved, not merely a marginal.  The detection mechanism is the canonical example.  Compressing the path $\Theta\to d\to I_{\rm det}$ into a single edge $\Theta\to I_{\rm det}$ with the marginal kernel $p_{\rm det}(\Theta)$ of \eqref{eq:pdet_path} (either by eliminating $d$ altogether or, as in the unphysical DAG of Remark~\ref{rem:detection_child}, by keeping $d$ as a child of $\Theta$ and replacing the edge $d\to I_{\rm det}$ by $\Theta\to I_{\rm det}$) preserves the law of $I_{\rm det}$ given $\Theta$, but it is not a valid simplification of the model, because $d$ is observed and is correlated with $I_{\rm det}$ given $\Theta$ (Remark~\ref{rem:detection_child}).  In terms of Definition~\ref{def:refine}, only \emph{unobserved} vertices may be eliminated.  The replacement of the edge also fails Case~1, since the resulting graph asserts $I_{\rm det}\perp d\mid\Theta$; the detection example therefore illustrates both directions at once.

\paragraph{General principle.}
\emph{The vertex set, the parent sets, and the transition densities must be chosen jointly so that the factorization asserted by Proposition~\ref{prop:factor} for the chosen graph is exactly the factorization of the CPDs one intends to implement}.  Specifically, the graph must not assert independence that is not in the CPD (Case~1), and it must not compress a mechanism into a single edge unless the joint law of the retained variables is preserved (Case~2).  Both directions concern which vertices and edges exist, not the numerical values of the CPDs, and hence they must be settled before any Level~A (operator-identification) question is meaningful.

\subsection{Population Inference as Operator Identification}
\label{Sec:opinfer}

Fix a DAG and a measurable parameterization $\Lambda\mapsto\Tc_G^\Lambda$ of its operator graph by hyperparameters $\Lambda\in\Omega_H$ with prior $\pi_0$, and let $p_{\rm sel}(\cdot\mid\Lambda)$ be the induced selection-conditioned densities.  We work with versions of these densities that satisfy the following condition:
\begin{enumerate}[label=(V)]
  \item the map $(\Lambda,d)\mapsto p_{\rm sel}(d\mid\Lambda)$ is jointly Borel on $\Omega_H\times\Omega_d$, and $p_{\rm sel}(\cdot\mid\Lambda)=p_{\rm sel}(\cdot\mid\Lambda')$ \emph{pointwise} whenever $\Lambda\sim\Lambda'$.
\end{enumerate}
For a general DAG we do not prove that such versions exist: a generic construction through a measurable section of the class map yields only a universally measurable version, for which the images used in the proof of Proposition~\ref{prop:opinfer}(iii) below need not be analytic.  We therefore state (V) as an explicit hypothesis of Proposition~\ref{prop:opinfer}.  It holds in the two cases used in this paper.  First, it holds when, for every $\Lambda$, the density $p_{\rm sel}(\cdot\mid\Lambda)$ is continuous in $d$, the map $\Lambda\mapsto p_{\rm sel}(d\mid\Lambda)$ is Borel for every $d$, and every non-empty relatively open subset of $\Omega_d$ has positive $\mu_d$-measure: two continuous functions that agree $\mu_d$-a.e.\ then agree everywhere, and a function that is Borel in $\Lambda$ and continuous in $d$ on the separable metric space $\Omega_d$ is jointly Borel (it is a Carath\'eodory function).  Second, under assumptions (A1)--(A2) of Section~\ref{Sec:equiv}, the function $(\Lambda,d)\mapsto\bar p(d)\,F(\Psi(\Lambda),d)$ of Theorem~\ref{thm:main} satisfies (V): it is jointly Borel because $F$ is jointly measurable and $\Psi$ is continuous (Lemma~\ref{lem:recon}), by Theorem~\ref{thm:main}(ii) it is a version of $p_{\rm sel}(\cdot\mid\Lambda)$ for every $\Lambda$, and it depends on $\Lambda$ only through $\Psi(\Lambda)$, which by Theorem~\ref{thm:main}(i) takes the same value on each observational equivalence class.  The posterior given a catalog $d_{1:N}$ with evidence $0<\mathcal{Z}_N:=\int\mathbb{L}_N\,d\pi_0<\infty$ is $\pi(d\Lambda\mid d_{1:N})=\mathcal{Z}_N^{-1}\mathbb{L}_N(\Lambda)\,\pi_0(d\Lambda)$; it depends on the version of $\mathbb{L}_N$ only through its $\pi_0$-equivalence class.

\begin{proposition}[Operator identification]
  \label{prop:opinfer}
  Assume that the versions of $p_{\rm sel}$ satisfy (V).  Then:
  \begin{enumerate}[label=(\roman*)]
    \item The posterior depends on the operator graph only through the map $\Lambda\mapsto p_{\rm sel}(\cdot\mid\Lambda)$.  In particular, two parameterizations that induce the same map produce the same posterior for every catalog.
    \item The posterior density with respect to the prior, $\mathbb{L}_N(\Lambda)/\mathcal{Z}_N$, is constant on every observational equivalence class.
    \item Let $\eta:\Omega_H\to Y$ be a measurable map into a standard Borel space $Y$ such that $\eta(\Lambda)=\eta(\Lambda')$ if and only if $\Lambda\sim\Lambda'$, and let $\pi_0(\cdot\mid\eta=y)$ be the disintegration of $\pi_0$ along $\eta$, i.e.\ the $\eta_\#\pi_0$-almost surely unique family of probability measures concentrated on the fibres $\eta^{-1}(y)$ with $\pi_0=\int_Y\pi_0(\cdot\mid\eta=y)\,(\eta_\#\pi_0)(dy)$ \cite{Kechris1995}.  Then
    \begin{equation}
      \pi(\cdot\mid d_{1:N})=\int_Y\pi_0(\cdot\mid\eta=y)\,\pi(\eta\in dy\mid d_{1:N}),
      \label{eq:within_class}
    \end{equation}
    i.e.\ the data update only the distribution of the class $\eta(\Lambda)$, never the conditional distribution within a class.
  \end{enumerate}
\end{proposition}

\begin{proof}
  (i) and (ii) are immediate from \eqref{eq:hlik} and the choice of versions.  (iii) For the fixed catalog, $\Lambda\mapsto\mathbb{L}_N(\Lambda)=\prod_ip_{\rm sel}(d_i\mid\Lambda)$ is Borel, because every section of a jointly Borel function is Borel (V).  By (ii), $\mathbb{L}_N$ is constant on the fibres of $\eta$, so $\mathbb{L}_N=h\circ\eta$ for a function $h$ on $\eta(\Omega_H)$.  This set is analytic, hence universally measurable.  For a Borel set $B\subseteq[0,\infty)$, the sets $\mathbb{L}_N^{-1}(B)$ and $\mathbb{L}_N^{-1}(B^c)$ are Borel, so their images under the Borel map $\eta$ are analytic \cite{Kechris1995}; thus $h^{-1}(B)=\eta(\mathbb{L}_N^{-1}(B))$ and its complement in $\eta(\Omega_H)$, namely $\eta(\mathbb{L}_N^{-1}(B^c))$, are disjoint analytic sets, so by the Lusin separation theorem $h^{-1}(B)$ is a relatively Borel subset of $\eta(\Omega_H)$ \cite{Kechris1995}.  Extended by $0$ off $\eta(\Omega_H)$, $h$ is therefore measurable for the completion of $\eta_\#\pi_0$, which is all that is used below.  Since $\pi_0=\int\pi_0(\cdot\mid\eta=y)\,(\eta_\#\pi_0)(dy)$ and $\pi_0(\cdot\mid\eta=y)$ is concentrated on $\eta^{-1}(y)$, where $h\circ\eta=h(y)$, we get $\pi(\cdot\mid d_{1:N})=\mathcal{Z}_N^{-1}\int\pi_0(\cdot\mid\eta=y)\,h(y)\,(\eta_\#\pi_0)(dy)$, and $\mathcal{Z}_N^{-1}h\,\eta_\#\pi_0$ is the law of $\eta$ under the posterior.
\end{proof}

A map $\eta$ as in (iii) is provided explicitly by the spectral embedding of Theorem~\ref{thm:main}(i).  Locally, the hyperparameter directions that the likelihood cannot see are those in the null space of the Fisher information matrix of $p_{\rm sel}(\cdot\mid\Lambda)$ \cite{Rothenberg1971}.  Within a fixed DAG, therefore, population inference identifies the operator graph only up to observational equivalence; Theorem~\ref{thm:main} shows that observational equivalence classes are exactly the level sets of the spectral coordinates.

\section{DAG Structure and Operator Algebras}
\label{Sec:MathMeth2}

\subsection{Categorical Status of Observational Operators}
\label{Sec:obs_operators}

Every non-root vertex $v$ of the canonical DAG $G_{\rm phys}$
defines a bounded Markov operator $T_v:\Meas(\Omega_{\Pa(v)})\to\Meas(\Omega_v)$ via
Definitions~\ref{def:kernel} and~\ref{def:opgraph}, regardless of
the physical interpretation of that vertex.  The family operators of
$G_{\rm phys}$ fall into three physically distinct classes of the
same mathematical type, all valid Markov operators and
all Markov arrows of the same operator algebra $\Ac(\Tc_{G_{\rm phys}})$ (Definition~\ref{def:algebra}).

\emph{(i) Astrophysical population operators.}  The operators
$T_{H_m,H_q\to M}$, $T_{H_{\rm spin}\to\chi_i}$, $T_{H_{\rm spin}\to\theta}$,
and $T_{H_z\to z}$ act from hyperparameter space to
latent-parameter space with kernels
\eqref{eq:mass_cpd}--\eqref{eq:redshift_cpd}.  They encode the
conditional distribution of physical BBH parameters under the
population model $\Lambda$ and constitute the ``astrophysical''
layer of the DAG.

\emph{(ii) Signal-model operators.}  The operator
$T_{\Theta\to d}$ acts from latent parameter
space $\Meas(\Omega_\Theta)$ to the data space
$\Meas(\Omega_d)$ with transition density
$k_d(x_\Theta,d)=p(d\mid\Theta)$, the gravitational-wave likelihood
\eqref{eq:signal_kernel} (not the parameter-estimation posterior; see Remark~\ref{rem:detection_child}).
This is a valid Markov operator satisfying Lemma~\ref{lem:basic}
in the same sense as the astrophysical operators: it is
bounded, non-negative, and norm-preserving on probability measures.

\emph{(iii) Selection operators.}  The operator $T_{d\to I_{\rm det}}$
(Section~\ref{Sec:detectionnode}) encodes the detection pipeline with
kernel $k_{I_{\rm det}}(d,1)=\pi_{\rm det}(d)$,
and the composed operator $T_{H\to I_{\rm det}}=
T_{d\to I_{\rm det}}\circ T_{\Theta\to d}\circ T_{H\to\Theta}$
implements the full selection effect from hyperparameters to detection.
Selection effects therefore arise as induced marginals of the
observational operators on the detection outcome
$\{I_{\rm det}=1\}$: the normalization $\beta(\Lambda)=
(T_{H\to I_{\rm det}}\delta_\Lambda)(\{1\})$ is the probability
mass that the composed operator assigns to the detectable outcome,
as shown in Eq.~\eqref{eq:beta_path}.  This composite is a Markov arrow of
$\Ac(\Tc_{G_{\rm phys}})$ and requires no external correction.  Selection effects enter through the joint law of $(d,I_{\rm det})$, not only through the marginal detection probability $p_{\rm det}$ (Remark~\ref{rem:detection_child}).

From the operator-algebraic perspective, the three classes have the
same structure. Each satisfies Lemma~\ref{lem:basic}, each enters the total forward operator $T_{H\to X}$ and the selection function $\beta(\Lambda)$ through compositions (Theorem~\ref{thm:marg}, Eq.~\eqref{eq:beta_path}), and
the operator algebra $\Ac(\Tc_{G_{\rm phys}})$ is
generated by the extension operators of all three classes jointly
(Definition~\ref{def:algebra}).  Thus, the asymmetry between astrophysical
and observational operators is semantic, and it reflects the physical
distinction between what nature produces and what the detector
measures.  This is particularly
important for numerical implementations
(Remark~\ref{rem:continuous_vs_discrete}): while discretization of
the astrophysical operators introduces manageable approximation
errors, discretizing the selection operator can produce pathological
normalization artifacts because $T_{d\to I_{\rm det}}$
lives on a continuous high-dimensional data space that resists coarse
finite approximation.

\subsection{The Operator Algebra and Universal Representation}
\label{Sec:algebra}

The operators of an operator graph act between \emph{different} spaces, and the composition of two of them is defined only when the codomain of one is the domain of the other.  To obtain an algebra, we place all of them in one Banach space.

\begin{definition}[Operator algebra of an operator graph]
  \label{def:algebra}
  Let $\Tc_G$ be an operator graph on $G=(V,E)$.  Let
  \begin{equation}
    \mathcal{X}_G:=\bigoplus_{A\subseteq V}\Meas(\Omega_A),
    \qquad \norm{(\nu_A)_A}:=\sum_{A\subseteq V}\norm{\nu_A}_{\rm TV},
    \label{eq:XG}
  \end{equation}
  with the convention $\Meas(\Omega_\emptyset)=\R$, and let $P_A$ denote the projection of $\mathcal{X}_G$ onto its $A$-summand.  An operator $S:\Meas(\Omega_A)\to\Meas(\Omega_B)$ is identified with the bounded operator on $\mathcal{X}_G$ that acts as $S$ from the $A$-summand into the $B$-summand and as zero elsewhere.  The \emph{operator algebra of $\Tc_G$}, $\Ac(\Tc_G)$, is the norm closure of the unital algebra generated by
  \begin{enumerate}[label=(\roman*)]
    \item the projections $P_A$, $A\subseteq V$;
    \item the marginalization operators $\Pi_{A\to B}$, $B\subseteq A\subseteq V$;
    \item the extension operators $E_v^A$ of Definition~\ref{def:extension}, built from the kernels of $\Tc_G$, for all $v\notin A$ with $\Pa(v)\subseteq A$.
  \end{enumerate}
  An element $a\in\Ac(\Tc_G)$ with $a=P_BaP_A$ whose restriction $\Meas(\Omega_A)\to\Meas(\Omega_B)$ is a Markov operator is called a \emph{Markov arrow} from $A$ to $B$.
\end{definition}

\begin{remark}[Structure of $\Ac(\Tc_G)$]
  \label{rem:algebra}
  (a) $\Ac(\Tc_G)$ is a unital Banach algebra, as a closed unital subalgebra of the bounded operators on $\mathcal{X}_G$; its unit is $\sum_AP_A$.
  (b) Markov arrows are closed under composition (when composable) and under convex combinations of arrows with the same domain and codomain.  Sums and general scalar multiples of Markov arrows are elements of the algebra but not Markov arrows; statements about probability distributions are therefore always statements about Markov arrows.
  (c) The family operators $T_v=\Pi_{\Pa(v)\cup\{v\}\to\{v\}}E_v^{\Pa(v)}$ (Lemma~\ref{lem:extension}), the layer operators of Theorem~\ref{thm:marg}, the total forward operator $T_{H\to X}$, and the selection operator $T_{H\to I_{\rm det}}$ are Markov arrows of $\Ac(\Tc_G)$; for example $T_{H\to X}=\Pi_{V\to X}\,E_{v_n}\cdots E_{v_{n_R+1}}$ restricted to the $H$-summand.  Tensor products of sector operators with disjoint parent sets, as in \eqref{eq:tensor}, are products of extension and marginalization operators by Theorem~\ref{thm:marg}(iii) and need no separate closure.
  (d) The Banach-algebra spectrum is not where the inferential content resides.  For instance, in the smaller algebra generated on $\bigoplus_{v}\Meas(\Omega_v)$ by single-parent edge operators and the identities (which contains no marginalization operators), acyclicity makes the off-diagonal part nilpotent, so the spectrum of every element is the set of its diagonal scalars.  The spectral content of the framework is carried instead by the \emph{singular values} of individual Markov arrows in suitable Hilbert spaces (Section~\ref{Sec:equiv}).
  (e) The algebra is not closed under adjoints.  In the Hilbert-space setting of Section~\ref{Sec:equiv}, the adjoint of a forward Markov operator is a conditional expectation in the reverse direction---a Bayesian inverse \cite{ChoJacobs2019,10.1145/3371125}---and this is where posterior quantities live (Definition~\ref{def:K}).
\end{remark}

\begin{theorem}[Joint distributions as images of the root prior]
  \label{thm:algebra}
  Let $\Tc_G$ be an operator graph with root prior $\rho_R$, and $v_1,\ldots,v_n$ a topological ordering with roots first.
  \begin{enumerate}[label=(\roman*)]
    \item The operator $a_G:=E_{v_n}\cdots E_{v_{n_R+1}}$, restricted to the $R$-summand, is a Markov arrow of $\Ac(\Tc_G)$ from $R$ to $V$, independent of the chosen ordering, and
    \begin{equation}
      \rho_V=a_G\,\rho_R .
      \label{eq:univ}
    \end{equation}
    \item For every $A\subseteq V$, the marginal $\rho_A=\Pi_{V\to A}\,a_G\,\rho_R$ is the image of $\rho_R$ under a Markov arrow of $\Ac(\Tc_G)$.
    \item Fix a product root prior $\rho_R=\bigotimes_{v\in R}\rho_v$ whose factors have densities.  As $\Tc_G$ ranges over all operator graphs on $G$, the set $\{a_G\rho_R\}$ is exactly the set of probability measures on $\Omega_V$ that have a density with respect to $\mu_V$, have root marginals $\rho_v$, and satisfy the directed local Markov property of $G$.
  \end{enumerate}
\end{theorem}

\begin{proof}
  (i) Each $E_{v_j}$ is a generator and a Markov operator (Lemma~\ref{lem:extension}), so the product is a Markov arrow; \eqref{eq:univ} is the definition \eqref{eq:recursion_op}.  For any $\nu\in\Meas(\Omega_R)$, $a_G\nu=\nu\otimes\prod_{j>n_R}k_{v_j}\,\mu_{V\setminus R}$ by the computation in Proposition~\ref{prop:factor}(i), which is independent of the ordering; hence so is the operator.  (ii) $\Pi_{V\to A}$ is a generator.  (iii) Write $p(v)$ for the density of $\rho_v$ with respect to $\mu_v$, $v\in R$.  By Proposition~\ref{prop:factor}(i), $a_G\rho_R$ has the density $g:=\prod_{v\in R}p(v)\prod_{v\notin R}k_v$ with respect to $\mu_V$, and by Proposition~\ref{prop:factor}(ii) with $j=n_R$ its marginal on $\Omega_R$ is $\rho_R$, so its root marginals are the $\rho_v$.  To verify the directed local Markov property, fix $v\in V$ and let $N:=\mathrm{ND}(v)$.  The set $N$ contains the parents of each of its elements: if $u\in\Pa(w)$ with $w\in N$, and $u$ were $v$ or a descendant of $v$, then $w$ would be a descendant of $v$.  In particular no edge leads from $v$ or from a descendant of $v$ into $N$, and every root other than $v$ lies in $N$, because a root is a descendant of no vertex.  If $v\notin R$, all roots lie in $N$, and we order $V$ as follows: first the vertices of $N$, in a topological ordering of the subgraph induced on $N$ with the roots first (the roots of this subgraph are exactly the roots of $G$, because $N$ contains the parents of its elements); then $v$; then the descendants of $v$, in a topological ordering of the subgraph they induce.  By the observation just made, this is a topological ordering of $G$ with roots first, and in it the predecessors of $v$ are exactly the vertices of $N$.  Since $\rho_V$ does not depend on the ordering (Proposition~\ref{prop:factor}(i)), Proposition~\ref{prop:factor}(iv) applied to this ordering gives $x_v\perp x_{N\setminus\Pa(v)}\mid x_{\Pa(v)}$.  If $v\in R$, we order $V$ as follows: first the roots, with $v$ last among them; then the vertices of $N\setminus R$, in a topological ordering of the subgraph they induce; then the descendants of $v$.  This is again a topological ordering with roots first, because the parents of a vertex of $N\setminus R$ lie in $N$ and no edge leads from $v$ or a descendant of $v$ into $N$.  With $j:=|R|+|N\setminus R|$, Proposition~\ref{prop:factor}(i)--(ii) shows that the marginal of $a_G\rho_R$ on $\{v\}\cup N=V^{(j)}$ has the density $p(v)\cdot\prod_{w\in R\setminus\{v\}}p(w)\prod_{u\in N\setminus R}k_u$, and no factor after $p(v)$ depends on $x_v$, because $\Pa(u)\subseteq N$ for $u\in N$.  Hence $x_v\perp x_N$, which is the directed local Markov property at a root.

  Conversely, let $P=f\mu_V$ be a probability measure with root marginals $\rho_v$ that satisfies the directed local Markov property.  Every root is a non-descendant of every other root, so for any enumeration $r_1,\ldots,r_{n_R}$ of $R$ the variable $x_{r_i}$ is independent of $(x_{r_1},\ldots,x_{r_{i-1}})$; the roots are therefore mutually independent, and the root marginal of $P$ is $\rho_R$.  For $A\subseteq V$ let $f_A$ denote the marginal density of $x_A$ (with $f_\emptyset:=1$), and for $v\in V$ let $f(x_v\mid x_{\Pa(v)}):=f_{\Pa(v)\cup\{v\}}/f_{\Pa(v)}$ on $\{f_{\Pa(v)}>0\}$.  By the recursive-factorization theorem \cite{Lauritzen1990}, $f=\prod_{v\in V}f(x_v\mid x_{\Pa(v)})$ $\mu_V$-a.e.\ on the set where all $f_{\Pa(v)}>0$.  For $v\notin R$ set $k_v(x_{\Pa(v)},\cdot):=f(\cdot\mid x_{\Pa(v)})$ where $f_{\Pa(v)}(x_{\Pa(v)})>0$, and $k_v(x_{\Pa(v)},\cdot):=q_v$ elsewhere, where $q_v$ is a fixed probability density with respect to $\mu_v$ (it exists because $\mu_v$ is $\sigma$-finite and non-zero).  Each $k_v$ is jointly measurable and integrates to one in $x_v$, so these kernels define an operator graph; let $g$ be the density of $a_G\rho_R$, as above.  On the set $S:=\bigcup_{v\notin R}\{x_V:f_{\Pa(v)}(x_{\Pa(v)})=0\}$ we have $\int_Sf\,d\mu_V\leq\sum_{v\notin R}\int_{\{f_{\Pa(v)}=0\}}f_{\Pa(v)}\,d\mu_{\Pa(v)}=0$, so $f=0$ $\mu_V$-a.e.\ on $S$, while $g=f$ $\mu_V$-a.e.\ off $S$ by the recursive factorization.  Hence $g\geq f$ $\mu_V$-a.e.; since both integrate to one, $g=f$ $\mu_V$-a.e., i.e.\ $a_G\rho_R=f\mu_V$.  (A non-product prior on the hyperparameters corresponds to grouping the roots into a single vertex.)
\end{proof}

\subsection{The Operator-Weighted Laplacian}
\label{Sec:laplacian}

The classical graph Laplacian $L=D-A$ encodes graph connectivity through scalar weights.  For a Bayesian network, a linear recursion on single-vertex marginals is available in general only when every non-root vertex has a single parent, because a vertex with several parents requires the \emph{joint} law of its parents (Proposition~\ref{prop:factor}(iii)), which is not determined by, and in particular not a linear function of, the single-vertex marginals of the parents.  We therefore define the operator Laplacian on single-parent graphs.  This is no loss of generality for layered models: grouping each layer into one vertex turns $G_{\rm phys}$ into the chain $H\to\Theta\to X$, and the catalog graph $G^{(N)}_{\rm phys}$ into the tree $H\to\Theta_i\to X_i$, $i=1,\ldots,N$.

\begin{definition}[Operator Laplacian]
  \label{def:laplacian}
  Let $G$ be a DAG in which every non-root vertex $v$ has exactly one parent $\mathrm{pa}(v)$ (a forest), and let $\Tc_G$ be an operator graph on $G$.  On $\mathcal{X}^{\rm vert}_G:=\bigoplus_{v\in V}\Meas(\Omega_v)$, with the norm $\sum_v\norm{f_v}_{\rm TV}$, define the \emph{operator-weighted adjacency operator} $W$ by $(Wf)_v:=T_{\mathrm{pa}(v)\to v}f_{\mathrm{pa}(v)}$ for $v\notin R$ and $(Wf)_r:=0$ for $r\in R$.  The \emph{operator Laplacian} is
  $\Lc_G:=I-W$, where $I$ is the identity operator on $\mathcal{X}^{\rm vert}_G$, 
  \begin{equation}
    (\Lc_G f)_v = \begin{cases} f_v, & v\in R,\\ f_v-T_vf_{\mathrm{pa}(v)}, & v\notin R,\end{cases}
    \label{eq:Laction}
  \end{equation}
  with $T_v=T_{\mathrm{pa}(v)\to v}$.
\end{definition}

The component $(\Lc_Gf)_v$ measures the discrepancy between the measure $f_v$ at $v$ and the one predicted by pushing the measure at its parent through the CPD, as the graph Laplacian measures local imbalances.

\begin{theorem}[Path-sum inverse of the Laplacian]
  \label{thm:kernel}
  In the setting of Definition~\ref{def:laplacian}, let $\ell$ be the length of the longest directed path in $G$.
  \begin{enumerate}[label=(\roman*)]
    \item $W^{\ell+1}=0$, so $\Lc_G$ is invertible with
    \begin{equation}
      \Lc_G^{-1}=\sum_{j=0}^{\ell}W^j,
      \label{eq:pathsum}
    \end{equation}
    and $(\Lc_G^{-1})_{vu}=T_\gamma$ if a directed path $\gamma$ leads from $u$ to $v$, and $0$ otherwise.  Here $T_\gamma$ is the composition of the edge operators along $\gamma$ (the identity for $u=v$); in a forest the path from $u$ to $v$ is unique if it exists.  In particular $\ker\Lc_G=\{0\}$.
    \item For every root prior $\rho_R$ with root marginals $s_r:=\rho_r$, let $s\in\mathcal{X}^{\rm vert}_G$ equal $s_r$ at the roots and $0$ elsewhere.  Then $f:=\Lc_G^{-1}s$ is the system of single-vertex marginals of $\rho_V=a_G\rho_R$, i.e.\ $f_v=\rho_v$ for all $v$.  Conversely, a family $f=(f_v)$ of probability measures is the marginal system of some $\rho_V$ generated by $\Tc_G$ if and only if $\Lc_Gf$ vanishes off the roots.
  \end{enumerate}
\end{theorem}

\begin{proof}
  (i) In a topological ordering, $W$ maps the $u$-component only into components of children of $u$, so it is strictly block lower triangular, and $(W^j)_{vu}$ is the sum over directed paths of length $j$ from $u$ to $v$ of the compositions of edge operators along them.  There are no paths of length $\ell+1$, so $W^{\ell+1}=0$ and the Neumann series terminates: $(I-W)\sum_{j\le\ell}W^j=I-W^{\ell+1}=I$, and likewise on the other side.  In a forest, two distinct directed paths from $u$ to $v$ would give $v$ (or an intermediate vertex) two parents, so at most one path exists.  Invertibility gives $\ker\Lc_G=\{0\}$.
  (ii) By (i), $f=\Lc_G^{-1}s$ is the unique solution of $f_r=s_r$ for $r\in R$ and $f_v=T_{\mathrm{pa}(v)\to v}f_{\mathrm{pa}(v)}$ for $v\notin R$.  By Proposition~\ref{prop:factor}(iii) (with $\Pa(v)=\{\mathrm{pa}(v)\}$), the marginals of $\rho_V$ satisfy the same equations, so $f_v=\rho_v$.  Conversely, if $\Lc_Gf$ vanishes off the roots, then $f=\Lc_G^{-1}(\Lc_Gf)$ is the marginal system generated by any root prior with root marginals $f_r$, for example their product.
\end{proof}

A homogeneous formulation ``$\Lc_Gf=0$ for consistent marginals'' cannot hold for any Laplacian of this form, since $\ker\Lc_G=\{0\}$: consistent marginal systems are the solutions of the \emph{inhomogeneous} equation with the root marginals as source, and the \emph{path sum} is the Green's operator $\Lc_G^{-1}$.

\paragraph{Canonical example.}
Let $G_{\rm chain}$ denote the chain $H\to\Theta\to X$ obtained from $G_{\rm phys}$ by grouping each layer into one vertex.  Its adjacency operator $W$ has the blocks $T_{H\to\Theta}$ and $T_{\Theta\to X}$, and
\begin{equation}
  \Lc_{G_{\rm chain}}^{-1}\begin{pmatrix}\rho_H\\0\\0\end{pmatrix}
  =\begin{pmatrix}\rho_H\\ T_{H\to\Theta}\rho_H\\ T_{\Theta\to X}T_{H\to\Theta}\rho_H\end{pmatrix},
  \label{eq:Lcanon}
\end{equation}
the prior, the prior predictive distribution of the source parameters, and the prior predictive distribution of the observations.  The unique path operator from $H$ to $X$ is the total forward operator $T_{H\to X}$ of Theorem~\ref{thm:marg}; for $\rho_H=\delta_\Lambda$, the $X$-component is $p(X\mid\Lambda)\,\mu_X$.

\subsection{Refinement, Coarse-Graining, and \texttt{gwpopulation}}
\label{Sec:refine}

\begin{definition}[Elimination, refinement, and grouping]
  \label{def:refine}
  Let $G=(V,E)$ be a DAG with roots $R$ and a designated set $O\subseteq V\setminus R$ of observed vertices.
  \begin{enumerate}[label=(\alph*)]
    \item \emph{Elimination.}  Let $\Xi\subseteq V\setminus(R\cup O)$ be a set of unobserved, non-root vertices.  The \emph{elimination} $G_{-\Xi}$ is the graph with vertex set $V\setminus\Xi$ and an edge $u\to v$ whenever $G$ contains a directed path from $u$ to $v$ whose intermediate vertices (if any) all lie in $\Xi$.  We say that $\Xi$ satisfies the \emph{elimination condition} (E) if, for every connected component $C$ of the subgraph of $G$ induced on $\Xi$ (connected when edge directions are ignored), the vertices of $C$ have at most one child outside $\Xi$, i.e.\ $\bigl(\bigcup_{\xi\in C}\mathrm{Ch}(\xi)\bigr)\setminus\Xi$ is empty or a single vertex, which we denote by $v_C$.
    \item \emph{Refinement.}  $G'$ is a \emph{refinement} of $G$ if $G=G'_{-\Xi}$ for some $\Xi$ satisfying (E); that is, $G'$ is obtained from $G$ by inserting latent vertices that resolve the mechanism behind a CPD.
    \item \emph{Grouping.}  A set $B\subseteq V$ is \emph{convex} if no directed path leaves $B$ and returns to it.  Grouping a convex set $B$ into a single vertex with state space $\Omega_B$, whose parents are the parents of $B$ outside $B$ and whose children are the children of $B$ outside $B$, yields a DAG.  Given an operator graph on $G$, the product $\prod_{v\in B}k_v$ is a transition density from the parents of $B$ to $\Omega_B$ (integrate in reverse topological order, as in Theorem~\ref{thm:marg}(ii)), and with this kernel the grouped operator graph generates the same joint law (Proposition~\ref{prop:factor}(i)); conversely, the grouped graph admits every kernel on $\Omega_B$, so grouping can only enlarge the model class.  This is how the layers $H$, $\Theta$, $X$, the mass vertex $M=(m_1,q)$, and the tilt vertex $\theta$ with values $c=(c_1,c_2)$ are formed.
  \end{enumerate}
\end{definition}

The elimination condition ensures that the eliminated graph is faithful.  If a latent vertex has children in two different places outside $\Xi$ (e.g., a metallicity variable affecting both mass and redshift), then eliminating it creates a dependence between those children that the elimination graph does not encode.  In that case, one first groups the affected children into one vertex (Definition~\ref{def:refine}(c)), or adds the corresponding latent--latent edges (Section~\ref{Sec:ConditionalIndependence}).

\begin{theorem}[Coarse-graining of synthesis models by latent-variable elimination]
  \label{thm:coarsegrain}
  Let $G^+$ be a DAG with vertex set $V\sqcup\Xi$, roots $R$, and observed vertices $O$, where the set $\Xi\subseteq(V\sqcup\Xi)\setminus(R\cup O)$ of vertices to be eliminated satisfies the elimination condition (E) of Definition~\ref{def:refine}(a), and $V$ is the set of retained vertices.  Let $G:=G^+_{-\Xi}$ be the elimination of $\Xi$, a DAG with vertex set $V$, and let $\Tc^+$ be an operator graph on $G^+$ with transition densities $k_u$ for $u\notin R$.  In the application we have in mind, $\Tc^+$ is a population-synthesis model augmented with the data and detection layer, and $\Xi$ collects its per-event microscopic variables (Remark~\ref{rem:coarsegrain}(b)).
  \begin{enumerate}[label=(\roman*)]
    \item \emph{(Effective kernels.)}  For $v\in V$ let $\Xi_v$ be the set of vertices $\xi\in\Xi$ from which $G^+$ has a directed path to $v$ whose intermediate vertices (if any) all lie in $\Xi$; we call such a path \emph{$\Xi$-internal}, and $\Xi_v$ the set of eliminated ancestors of $v$ through $\Xi$.  Let $\Omega_{\Xi_v}$ and $\mu_{\Xi_v}$ be the corresponding product space and product reference measure, and let $\Xi_0:=\Xi\setminus\bigcup_{v\in V}\Xi_v$ be the set of vertices of $\Xi$ with a $\Xi$-internal path to no vertex of $V$.  (An ancestor of $v$ in $\Xi$ that reaches $v$ only through retained vertices is not in $\Xi_v$; for instance, in the layered case below, $\Xi$ is an ancestor of the data vertex $d$ but $\Xi_d=\emptyset$.)  The function
    \begin{align}
      k^{\rm eff}_{v}(x_{\Pa_G(v)},x_{v})
      &:=\int_{\Omega_{\Xi_v}}k_{v}\bigl(x_{\Pa_{G^+}(v)},x_{v}\bigr)\nonumber\\
      &\qquad\times\prod_{\xi\in \Xi_v}k_\xi\bigl(x_{\Pa_{G^+}(\xi)},x_\xi\bigr)\,d\mu_{\Xi_v}(x_{\Xi_v})
      \label{eq:quotient_cpd}
    \end{align}
    (equal to $k_v$ when $\Xi_v=\emptyset$) depends only on $x_{\Pa_G(v)}$ and $x_v$, and it is a transition density from $\Omega_{\Pa_G(v)}$ to $\Omega_{v}$.  These kernels define an operator graph $\Tc$ on $G$.  The graphs $G$ and $G^+$ have the same roots, and for every root prior $\rho_R$ the marginal on $\Omega_V$ of the joint law generated by $\Tc^+$ equals the joint law $\rho_V$ generated by $\Tc$.  In the layered case, in which $\Xi$ is grouped into a single vertex (Definition~\ref{def:refine}(c)) whose parents lie in $H$ and whose only child is the grouped latent layer $\Theta$, with $\Pa_{G^+}(\Theta)=\{\Xi\}$, this reads
    \begin{align}
      T^{\rm eff}_{H\to\Theta}&=T_{\Xi\to\Theta}\circ T_{H\to\Xi},\nonumber\\
      p_{\rm eff}(\Theta\mid H)&=\int_{\Omega_\Xi}p(\Theta\mid\Xi)\,p(\Xi\mid H)\,d\mu_\Xi .
      \label{eq:quotient_op}
    \end{align}
    \item \emph{(Corner algebra.)}  Identify $\mathcal{X}_G=\bigoplus_{A\subseteq V}\Meas(\Omega_A)$ with $e\,\mathcal{X}_{G^+}$, where $e:=\sum_{A\subseteq V}P_A$ is the sum of the coordinate projections of Definition~\ref{def:algebra} onto the summands indexed by subsets of $V$.  Then every generator of $\Ac(\Tc)$ lies in the corner algebra $e\,\Ac(\Tc^+)\,e$, and hence $\Ac(\Tc)$ is a closed unital subalgebra of $e\,\Ac(\Tc^+)\,e$ (with unit $e$).
    \item \emph{(Ideal quotients lose the effective operators.)}  Let $\mathcal{J}$ be the closed two-sided ideal of $\Ac(\Tc^+)$ generated by $\{P_A: A\cap\Xi\neq\emptyset\}$, i.e.\ the smallest closed subspace of $\Ac(\Tc^+)$ that contains these projections and is closed under multiplication on either side by elements of $\Ac(\Tc^+)$.  Every effective extension operator $E^{{\rm eff},A}_{v}$, i.e.\ the extension operator of Definition~\ref{def:extension} built from the kernel $k^{\rm eff}_v$, with $\Xi_v\neq\emptyset$ lies in $\mathcal{J}$, so the quotient map $\Ac(\Tc^+)\to\Ac(\Tc^+)/\mathcal{J}$ sends it to zero.
  \end{enumerate}
\end{theorem}

\begin{proof}
  (i) Two graph-theoretic facts come first.  (a) If $\xi\in\Xi$ lies in the component $C$, every $\Xi$-internal directed path from $\xi$ to a vertex of $V$ stays in $C$ until it first enters $V$, and it enters $V$ at $v_C$: a child in $\Xi$ of a vertex of $C$ is adjacent to it and hence in $C$, and a child outside $\Xi$ is $v_C$ by (E).  Consequently $\xi\in C$ can belong to $\Xi_v$ only for $v=v_C$, so the sets $\Xi_v$ are pairwise disjoint and $\Xi_v\neq\emptyset$ only if $v=v_C$ for some $C$; moreover every $\Xi$-internal path from $\xi\in\Xi_v$ to $v$ has all its intermediate vertices in $\Xi_v$, since each of them has a $\Xi$-internal path to $v$.  Every child $c$ of a vertex $\xi\in\Xi_v$ lies in $\Xi_v\cup\{v\}\cup\Xi_0$: if $c\notin\Xi$, then $c=v_C=v$; if $c\in\Xi$ has a $\Xi$-internal path to a vertex of $V$, that vertex is $v_C=v$ and $c\in\Xi_v$; otherwise $c\in\Xi_0$.  Every parent $p\in\Xi$ of a vertex of $\Xi_v\cup\{v\}$ lies in $\Xi_v$, because prepending the edge from $p$ to a $\Xi$-internal path to $v$ (or taking the edge $p\to v$ itself) gives a $\Xi$-internal path from $p$ to $v$.  Finally, every child $c$ of a vertex $\xi\in\Xi_0$ lies in $\Xi_0$: if $c\notin\Xi$, the edge $\xi\to c$ would be a $\Xi$-internal path from $\xi$ to $c\in V$, and if $c\in\Xi_v$ for some $v$, then $\xi\in\Xi_v$ by the previous statement; both contradict $\xi\in\Xi_0$.  (b) $\Pa_G(v)$ is the set of parents in $V$ of the vertices of $\Xi_v\cup\{v\}$, equivalently the set of parents of $\Xi_v\cup\{v\}$ outside $\Xi_v$, by (a).  Indeed, for $u\in V$, $u\to v$ is an edge of $G=G^+_{-\Xi}$ iff $G^+$ has a path $u\to\xi_1\to\cdots\to\xi_j\to v$ with all $\xi_i\in\Xi$; either $j=0$ and $u$ is a parent of $v$, or $\xi_1$ has the $\Xi$-internal path $\xi_1\to\cdots\to\xi_j\to v$, so $\xi_1\in\Xi_v$ and $u$ is a parent of $\xi_1$.  Conversely, a parent $u\in V$ of $v$ gives the edge directly, and a parent $u\in V$ of some $\xi\in\Xi_v$ gives such a path by prepending $u\to\xi$ to a $\Xi$-internal path from $\xi$ to $v$.  In particular $G$ and $G^+$ have the same roots.  The roots of $G^+$ lie in $V$, since $\Xi$ contains no roots.  If $\Pa_{G^+}(v)\neq\emptyset$, then either $v$ has a parent in $V$, which lies in $\Pa_G(v)$, or $v$ has a parent in $\Xi$, which lies in $\Xi_v$; in the latter case, every vertex of $\Xi_v$ has a parent and its parents in $\Xi$ lie in $\Xi_v$, so following parents inside the finite acyclic set $\Xi_v$ ends at a vertex of $\Xi_v$ with a parent in $V$, which lies in $\Pa_G(v)$.  Hence $\Pa_G(v)\neq\emptyset$ whenever $\Pa_{G^+}(v)\neq\emptyset$, and the converse is immediate from (b).

  Now integrate the factorization of Proposition~\ref{prop:factor}(i) for $\Tc^+$ over $x_\Xi$ using Tonelli's theorem, which applies because every factor is non-negative and jointly measurable.  We first integrate over $x_{\Xi_0}$, in reverse topological order: since all children of a vertex of $\Xi_0$ lie in $\Xi_0$, at each step the variable $x_\xi$ being integrated occurs in no remaining factor other than $k_\xi$, whose integral over $x_\xi$ is $1$ for every value of the parents.  After this step only the factors $k_\xi$, $\xi\in\bigcup_v\Xi_v$, and $k_v$, $v\in V\setminus R$, remain.  For each $v$, by (a) the variables $x_{\Xi_v}$ now occur only in the factors $k_\xi$ ($\xi\in\Xi_v$) and $k_v$: a vertex of $\Xi_v$ has no child in $V$ other than $v$, no child in $\Xi_{v'}$ for $v'\neq v$, and its children in $\Xi_0$ have already been integrated out.  Since the sets $\Xi_v$ are pairwise disjoint, the integrals over the different $x_{\Xi_v}$ separate, and integrating over $x_{\Xi_v}$ replaces these factors by \eqref{eq:quotient_cpd}.  This function is non-negative and jointly measurable, and it integrates to $1$ in $x_v$: integrate first over $x_v$, which removes $k_v$, and then over $x_{\Xi_v}$ in reverse topological order; at each step the integrated variable $x_\xi$ occurs in no remaining factor other than $k_\xi$, because the children of $\xi$ in $\Xi_v\cup\{v\}$ come later in the topological order and have already been integrated out.  By (a) and (b) its arguments are $x_v$ and $x_{\Pa_G(v)}$.  The resulting product over $v\in V$ is the factorization of an operator graph on $G$, and $G$ is acyclic because its edges correspond to directed paths of $G^+$.  For \eqref{eq:quotient_op}, apply this with $v=\Theta$: the grouped vertex $\Xi$ has the single child $\Theta$, so $\Xi_\Theta=\{\Xi\}$, while $\Xi_v=\emptyset$ for every other retained vertex (in particular for $d$, which $\Xi$ reaches only through $\Theta$); \eqref{eq:quotient_cpd} then reduces to the Chapman--Kolmogorov composition \eqref{eq:CK}.

  (ii) The generators of $\Ac(\Tc)$ are the $P_A$ and $\Pi_{A\to B}$ with $A,B\subseteq V$, which are also generators of $\Ac(\Tc^+)$ and satisfy $eP_Ae=P_A$ and $e\Pi_{A\to B}e=\Pi_{A\to B}$, together with the extension operators of $\Tc$.  If $\Xi_v=\emptyset$, the kernel and parents of $v$ are unchanged by (b) and $E^A_v$ is a generator of $\Ac(\Tc^+)$.  If $\Xi_v\neq\emptyset$ and $\Pa_G(v)\subseteq A\subseteq V\setminus\{v\}$, let $\xi_1,\ldots,\xi_m$ be the vertices of $\Xi_v$ in topological order.  By (a) and (b) the parents of $\xi_j$ lie in $A\cup\{\xi_1,\ldots,\xi_{j-1}\}$ and those of $v$ in $A\cup\Xi_v$, so
  \[
    E^{\rm eff,A}_{v}=\Pi_{A\cup\Xi_v\cup\{v\}\to A\cup\{v\}}\;E_{v}\,E_{\xi_m}\cdots E_{\xi_1}
  \]
  as operators on $\Meas(\Omega_A)$.  Indeed, both sides send $\nu$ to $\nu(dx_A)\,k^{\rm eff}_{v}(x_{\Pa_G(v)},x_{v})\,\mu_{v}(dx_{v})$ by \eqref{eq:quotient_cpd} and Tonelli's theorem.  The right-hand side is a product of generators of $\Ac(\Tc^+)$ that starts in the $A$-summand and ends in the $(A\cup\{v\})$-summand, both contained in $e\mathcal{X}_{G^+}$, so it lies in $e\Ac(\Tc^+)e$.  The corner $e\Ac(\Tc^+)e$ is a norm-closed algebra with unit $e$, so it contains the closed unital algebra generated by these elements, which is $\Ac(\Tc)$.

  (iii) In the factorization of (ii), $E_{\xi_1}$ maps the $A$-summand into the $(A\cup\{\xi_1\})$-summand, so $E_{\xi_1}=P_{A\cup\{\xi_1\}}E_{\xi_1}\in\mathcal{J}$, and hence the product lies in $\mathcal{J}$.
\end{proof}

\begin{remark}[Scope of the coarse-graining theorem]
  \label{rem:coarsegrain}
  (a) Theorem~\ref{thm:coarsegrain}(iii) shows why coarse graining must be represented by the \emph{corner} $e\Ac(\Tc^+)e$ rather than by the quotient by the ideal $\mathcal{J}$ generated by the projections onto the summands that involve coordinates in $\Xi$: the effective population operator is a composite that passes through $\Xi$, and such composites lie in that ideal.
  (b) The theorem concerns \emph{per-event} microscopic variables---initial binary parameters, realized natal kicks, the metallicity of the progenitor---that are drawn independently for each binary.  Global microphysical parameters shared by all binaries, such as the common-envelope efficiency $\alpha_{\rm CE}$ or the kick-velocity dispersion $\sigma_{\rm kick}$, are hyperparameters.  Marginalizing them yields an exchangeable rather than independent model, $\int\prod_ip(d_i\mid\Xi_{\rm g})\,p(\Xi_{\rm g}\mid H)\,d\Xi_{\rm g}\neq\prod_i\int p(d_i\mid\Xi_{\rm g})\,p(\Xi_{\rm g}\mid H)\,d\Xi_{\rm g}$, so the relation between a synthesis model with global parameters and a \texttt{gwpopulation} model is an approximation (a choice of effective kernel family), not an exact elimination.
  (c) The eliminated latent layer is a single grouped vertex unless the effective kernel factorizes across sectors.  When a microscopic variable influences several sectors (e.g.\ metallicity affecting both masses and the delay-time distribution in redshift), the faithful eliminated model has latent--latent dependence, i.e.\ it is of the type $G_{\rm dep}$ of Section~\ref{Sec:ConditionalIndependence}, not $G_{\rm phys}$.  The simplest instance already appears in the canonical model: the spin-orientation kernel \eqref{eq:tilt_joint} is the elimination of a per-binary label with the two children $\theta_1,\theta_2$ (the single-tilt vertices carrying $c_1$ and $c_2$), which is faithful only after the tilts are grouped into the vertex $\theta$.
\end{remark}

\subsection{Exact Spectral Representation of Bayesian Inference}
\label{Sec:equiv}

\begin{figure*}[th!]
\includegraphics[width=\textwidth]{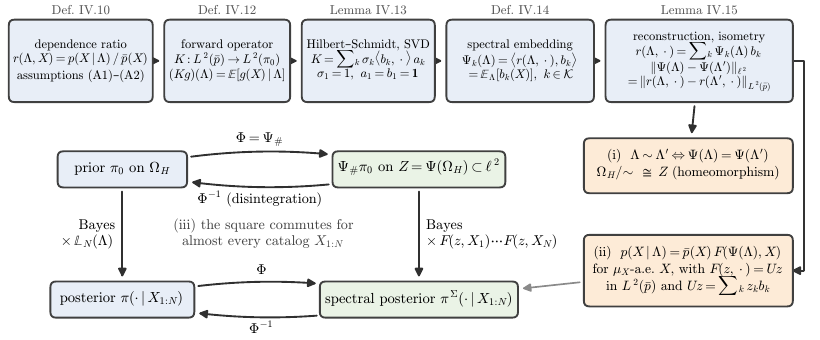}
\caption{Logic of the proof of Theorem~\ref{thm:main}.  Top row: under (A1)--(A2), the dependence ratio $r$ of the selection-conditioned density $p(X\mid\Lambda)=p_{\rm sel}(X\mid\Lambda)$ (Definition~\ref{def:spec-setting}) is the kernel of the forward operator $K$ (Definition~\ref{def:K}), which is Hilbert--Schmidt with the singular value decomposition \eqref{eq:svd} (Lemma~\ref{lem:HS}); the expectations of its singular functions $b_k$ define the spectral embedding $\Psi$ (Definition~\ref{def:Psi}), which reconstructs $r$ and satisfies the isometry \eqref{eq:isometry} (Lemma~\ref{lem:recon}).  All inner products in the top row are those of $L^2(\bar p)$.  Right: conclusions (i) and (ii), where $U$ is the isometry $Uz=\sum_kz_kb_k$ and $F$ is a version of $U$ on $Z$.  Bottom left: conclusion (iii).  The push-forward $\Phi=\Psi_\#$ and its inverse $\Phi^{-1}$, given by the disintegration of $\pi_0$ along $\Psi$, map the prior and the posterior on $\Omega_H$ to the push-forward prior and the spectral posterior \eqref{eq:spectral_posterior} on $Z$, so that, for almost every catalog $X_{1:N}$, the Bayes update by $\mathbb{L}_N(\Lambda)$ on $\Omega_H$ corresponds to the update by $F(z,X_1)\cdots F(z,X_N)$ on $Z$. 
Conclusion (i) is not used in the proof of (ii) or (iii); it identifies $Z$ with $\Omega_H/{\sim}$, so that the spectral posterior is a posterior on the observational equivalence classes (Remark~\ref{rem:main}(a)).}
\label{fig:spectral_map}
\end{figure*}

We now establish the central result of the framework; Fig.~\ref{fig:spectral_map} summarizes the logic of its proof.  Throughout this subsection a single detected event is described by its \emph{observation} $X$, with values in a standard Borel space $\Omega_X$ carrying a $\sigma$-finite reference measure $\mu_X$.  For the canonical model, $X=d$ is the strain data of a detected event (whose detection indicator equals $1$), so that $\Omega_X=\Omega_d$ and $\mu_X=\mu_d$; in this subsection $X$ therefore denotes a single observation, not the observed layer $\{d,I_{\rm det}\}$ of Definition~\ref{def:canonical}, and $z$ denotes a point of the spectral image $Z$ of Theorem~\ref{thm:main}, not the redshift.  The single-event likelihood is the selection-conditioned density $p_{\rm sel}$ of Definition~\ref{def:selection}, and we write $T^{\rm sel}_{H\to X}$ for the Markov operator induced by the kernel $p_{\rm sel}$, so that $T^{\rm sel}_{H\to X}\delta_\Lambda=p_{\rm sel}(\cdot\mid\Lambda)\,\mu_X$.  The observation space is common to all models under consideration.

\begin{definition}[Bayesian inference object]
  \label{def:bayesobj}
  Let $\pi_0$ be a prior on the hyperparameter space $\Omega_H$.  The \emph{Bayesian inference object} for a catalog $X_{1:N}=(X_1,\ldots,X_N)$ of $N$ detected events is the posterior
  \begin{align}
    \pi(d\Lambda\mid X_{1:N})
    &= \frac{\prod_{i=1}^Np_{\rm sel}(X_i\mid\Lambda)\,\pi_0(d\Lambda)}{\int\prod_{i=1}^Np_{\rm sel}(X_i\mid\Lambda')\,\pi_0(d\Lambda')}\nonumber\\
    &\propto\;\pi_0(d\Lambda)\,\frac{\prod_{i=1}^Np(X_i\mid\Lambda)}{\beta(\Lambda)^N},
    \label{eq:posterior}
  \end{align}
  where, in the second line only, $p(X_i\mid\Lambda)$ denotes, for the canonical model, the population likelihood $p(d\mid\Lambda)$ of \eqref{eq:pop_lik} evaluated at $d=X_i$, whose measure $p(d\mid\Lambda)\,\mu_d$ is the $d$-marginal of $T_{H\to X}\delta_\Lambda$ (Theorem~\ref{thm:marg}), and $\beta(\Lambda)=(T_{H\to I_{\rm det}}\delta_\Lambda)(\{1\})$ is the selection function \eqref{eq:beta_path}; the omitted factor $\prod_i\pi_{\rm det}(X_i)$ does not depend on $\Lambda$ (Definition~\ref{def:selection}).  From Definition~\ref{def:spec-setting} on, $p(X\mid\Lambda)$ denotes instead the selection-conditioned density $p_{\rm sel}(X\mid\Lambda)$.
\end{definition}

\begin{definition}[Spectral setting]
  \label{def:spec-setting}
  Let $\Omega_H$ be a compact metric space with a Borel probability measure $\pi_0$ of \emph{full support}, i.e.\ every non-empty open subset of $\Omega_H$ has positive $\pi_0$-measure.  For a finite family of DAG models $\{G_\iota\}_{\iota\in\mathcal{I}}$ with a common observation space we take $\Omega_H:=\bigsqcup_{\iota\in\mathcal{I}}\Omega_{H_\iota}$, the disjoint union of the (compact metric) hyperparameter spaces, with $\pi_0$ the joint prior on the pair $(\iota,\Lambda)$.  Write $p(X\mid\Lambda)$ for the selection-conditioned single-event density $p_{\rm sel}(X\mid\Lambda)$; it is jointly measurable in $(\Lambda,X)$ by Tonelli's theorem, and $\int p(X\mid\Lambda)\,d\mu_X(X)=1$ for every $\Lambda$.  Define the \emph{prior predictive density}
  \begin{equation}
    \bar p(X):=\int_{\Omega_H}p(X\mid\Lambda)\,d\pi_0(\Lambda),
    \label{eq:prior_pred}
  \end{equation}
  the density of the prior predictive law $\bar P:=\bar p\,\mu_X$ of a single observation, and the \emph{dependence ratio} $r(\Lambda,X):=p(X\mid\Lambda)/\bar p(X)$ on $\{\bar p>0\}$, with $r:=0$ on $\{\bar p=0\}$.  We write $L^2(\pi_0):=L^2(\Omega_H,\pi_0)$ and $L^2(\bar p):=L^2(\Omega_X,\bar P)$ for the real Hilbert spaces with inner products $\inner{f}{f'}_{L^2(\pi_0)}=\int ff'\,d\pi_0$ and $\inner{g}{g'}_{L^2(\bar p)}=\int gg'\,\bar p\,d\mu_X$.  We assume:
  \begin{enumerate}[label=(A\arabic*)]
    \item for every $\Lambda\in\Omega_H$, $p(\cdot\mid\Lambda)=0$ $\mu_X$-a.e.\ on $\{\bar p=0\}$;
    \item the map $\Lambda\mapsto r(\Lambda,\cdot)$ is continuous from $\Omega_H$ into $L^2(\bar p)$.
  \end{enumerate}
\end{definition}

Assumption (A1) says that no hyperparameter value predicts data that the prior predictive law excludes; it holds automatically for $\pi_0$-almost every $\Lambda$, and (A1) requires it for every $\Lambda$.  Assumption (A2) is a regularity condition in $\Lambda$.

\begin{lemma}[A sufficient condition]
  \label{lem:A2}
  Suppose $\Omega_H$ is compact, $\Lambda\mapsto p(X\mid\Lambda)$ is continuous for $\mu_X$-a.e.\ $X$, the sets $\{p(\cdot\mid\Lambda)>0\}$ coincide for all $\Lambda$ up to $\mu_X$-null sets, and the likelihood ratios are uniformly bounded: $p(X\mid\Lambda)\leq C\,p(X\mid\Lambda')$ for all $\Lambda,\Lambda'$ and $\mu_X$-a.e.\ $X$, with a constant $C<\infty$.  Then (A1) and (A2) hold.
\end{lemma}

\begin{proof}
  (A1) holds because $\{\bar p>0\}$ coincides with the common set $\{p(\cdot\mid\Lambda)>0\}$ up to a $\mu_X$-null set.  On it, $\bar p(X)\geq C^{-1}p(X\mid\Lambda)$, so $0\leq r\leq C$.  If $\Lambda_n\to\Lambda$, then $r(\Lambda_n,X)\to r(\Lambda,X)$ for $\mu_X$-a.e.\ $X$, and $|r(\Lambda_n,\cdot)-r(\Lambda,\cdot)|^2\leq4C^2$ is integrable against the probability measure $\bar P$; dominated convergence gives convergence in $L^2(\bar p)$.
\end{proof}

Assumption (A2) is a regularity condition on the population model that must be verified case by case; it holds, for instance, for the mixing model of Section~\ref{Sec:eigenmodes} whenever the mixing weight depends continuously on the hyperparameter.  When the support of $p(\cdot\mid\Lambda)$ moves with $\Lambda$ (for instance through $m_{\min}$ in \eqref{eq:mass_cpd}), the hypotheses of Lemma~\ref{lem:A2} fail and (A2) must be checked directly.

\begin{definition}[Forward operator and Bayesian inverse]
  \label{def:K}
  Define $K:L^2(\bar p)\to L^2(\pi_0)$ by
  \begin{equation}
    (Kg)(\Lambda):=\int_{\Omega_X}g(X)\,p(X\mid\Lambda)\,d\mu_X(X)=\Ex[g(X)\mid\Lambda],
    \label{eq:Kdef}
  \end{equation}
  the expectation of $g(X)$ under $p(\cdot\mid\Lambda)$; $K$ is well defined and bounded by Lemma~\ref{lem:HS}.  Its adjoint is
  \begin{equation}
    (K^*f)(X)=\int_{\Omega_H}f(\Lambda)\,r(\Lambda,X)\,d\pi_0(\Lambda)=\Ex[f(\Lambda)\mid X],
    \label{eq:Kstar}
  \end{equation}
  the posterior mean of $f(\Lambda)$ given a single observation $X$, i.e.\ the posterior-mean (Bayesian-inverse) operator.  The forward operator of the model, written for densities relative to the prior and the prior predictive, is $K^*$: for $f\in L^2(\pi_0)$, $T^{\rm sel}_{H\to X}(f\pi_0)=(\bar p\,K^*f)\,\mu_X$.
\end{definition}

\begin{lemma}[Hilbert--Schmidt structure]
  \label{lem:HS}
  Under (A1)--(A2), $K$ is a Hilbert--Schmidt operator with
  \begin{equation}
    \norm{K}_{\rm HS}^2=\iint r^2\,d\pi_0\,d\bar P=1+\chi^2\bigl(P_{\Lambda X}\,\Vert\,\pi_0\otimes\bar P\bigr),
    \label{eq:HSnorm}
  \end{equation}
  where $P_{\Lambda X}(d\Lambda,dX)=\pi_0(d\Lambda)\,p(X\mid\Lambda)\,\mu_X(dX)$ is the joint law and $\chi^2(P\Vert Q)=\int(dP/dQ)^2dQ-1$.  Moreover $\norm{K}=1$ and $K\bone=\bone=K^*\bone$.  Hence $K$ has a singular value decomposition
  \begin{equation}
    K=\sum_{k\geq1}\sigma_k\,\inner{b_k}{\cdot}_{L^2(\bar p)}\,a_k,
    \label{eq:svd}
  \end{equation}
  with $1=\sigma_1\geq\sigma_2\geq\cdots\geq0$, $\sigma_k\to0$, $\{a_k\}$ orthonormal in $L^2(\pi_0)$, $\{b_k\}$ orthonormal in $L^2(\bar p)$, $Kb_k=\sigma_ka_k$, $K^*a_k=\sigma_kb_k$, and $a_1=b_1=\bone$ may be chosen.
\end{lemma}

\begin{proof}
  By (A2) and compactness, $\Lambda\mapsto\norm{r(\Lambda,\cdot)}^2_{L^2(\bar p)}$ is bounded, so $\iint r^2\,d\pi_0\,d\bar P<\infty$.  By (A1), $p(X\mid\Lambda)=r(\Lambda,X)\,\bar p(X)$ for every $\Lambda$ and $\mu_X$-a.e.\ $X$, so $(Kg)(\Lambda)=\int g\,r(\Lambda,\cdot)\,d\bar P$: the operator $K$ has the kernel $r\in L^2(\pi_0\otimes\bar P)$ and is therefore Hilbert--Schmidt, hence compact, and admits a singular value decomposition \cite{ReedSimon1980}.  For the same reason $P_{\Lambda X}$ has density $r$ with respect to $\pi_0\otimes\bar P$, which gives \eqref{eq:HSnorm}, and Fubini's theorem gives \eqref{eq:Kstar}.  Jensen's inequality gives $\norm{Kg}^2_{L^2(\pi_0)}=\int(\Ex[g(X)\mid\Lambda])^2d\pi_0\leq\int\Ex[g(X)^2\mid\Lambda]\,d\pi_0=\norm{g}^2_{L^2(\bar p)}$, so $\norm{K}\leq1$.  Also $K\bone=\int p(X\mid\cdot)\,d\mu_X=\bone$ and $K^*\bone=\int r(\Lambda,\cdot)\,d\pi_0=\bar p/\bar p=\bone$ on $\{\bar p>0\}$, so $(\bone,\bone)$ is a singular pair with singular value $1=\norm{K}$.
\end{proof}

\begin{definition}[Spectral data and spectral embedding]
  \label{def:Psi}
  Let $\mathcal{K}:=\{k:\sigma_k>0\}$, a finite or countable index set, and $\ell^2:=\ell^2(\mathcal{K})$.  The \emph{spectral data} of the model are $\Sigma:=(\sigma_k,a_k,b_k)_{k\in\mathcal{K}}$.  The \emph{spectral embedding} $\Psi:\Omega_H\to\ell^2$ is
  \begin{align}
    \Psi_k(\Lambda)&:=\inner{r(\Lambda,\cdot)}{b_k}_{L^2(\bar p)}\nonumber\\
    &\;=\int_{\Omega_X}b_k(X)\,p(X\mid\Lambda)\,d\mu_X(X)\nonumber\\
    &\;=\Ex_\Lambda[b_k(X)],
    \qquad k\in\mathcal{K};
    \label{eq:spectral_data}
  \end{align}
  $\Psi(\Lambda)\in\ell^2$ by Bessel's inequality, with $\norm{\Psi(\Lambda)}_{\ell^2}\leq\norm{r(\Lambda,\cdot)}_{L^2(\bar p)}$.  Since $(Kb_k)(\Lambda)=\Psi_k(\Lambda)$ for every $\Lambda$ and $Kb_k=\sigma_ka_k$, $\Psi_k$ is a representative of $\sigma_ka_k$ defined at \emph{every} $\Lambda$.  The functions $b_k$ are the \emph{canonical observables} of the model, and $\Psi(\Lambda)$ collects their expectations at $\Lambda$; with $b_1=\bone$, $\Psi_1\equiv1$.
\end{definition}

\begin{lemma}[Reconstruction and isometry]
  \label{lem:recon}
  For every $\Lambda\in\Omega_H$, $r(\Lambda,\cdot)=\sum_{k\in\mathcal{K}}\Psi_k(\Lambda)\,b_k$ in $L^2(\bar p)$.  Moreover, for all $\Lambda,\Lambda'$,
  \begin{equation}
    \norm{\Psi(\Lambda)-\Psi(\Lambda')}_{\ell^2}=\norm{r(\Lambda,\cdot)-r(\Lambda',\cdot)}_{L^2(\bar p)},
    \label{eq:isometry}
  \end{equation}
  and in particular $\Psi$ is continuous.
\end{lemma}

\begin{proof}
  Let $g\in\ker K$.  The function $\Lambda\mapsto(Kg)(\Lambda)=\inner{r(\Lambda,\cdot)}{g}_{L^2(\bar p)}$ is continuous by (A2) and vanishes $\pi_0$-a.e.; since $\pi_0$ has full support, it vanishes identically.  Hence $r(\Lambda,\cdot)\in(\ker K)^\perp=\overline{\spn}\{b_k:k\in\mathcal{K}\}$ for every $\Lambda$, and both statements follow from Parseval's identity in this closed subspace, since $\{b_k\}_{k\in\mathcal{K}}$ is an orthonormal basis of it.
\end{proof}

\begin{theorem}[Exact spectral representation of hierarchical inference]
  \label{thm:main}
  Assume Definition~\ref{def:spec-setting}, including (A1)--(A2).  Let $Z:=\Psi(\Omega_H)\subset\ell^2$ and let $U:\ell^2\to L^2(\bar p)$ be the isometry $Uz:=\sum_{k\in\mathcal{K}}z_kb_k$.  A \emph{version} of $U$ on $Z$ is a jointly measurable function $F:Z\times\Omega_X\to[0,\infty)$ with $F(z,\cdot)=Uz$ in $L^2(\bar p)$ for every $z\in Z$.  Versions exist: since $\Psi$ is a continuous surjection of the compact metric space $\Omega_H$ onto $Z$, the image $\Psi(O)$ of every open set $O\subseteq\Omega_H$ is $\sigma$-compact, hence Borel, so the Kuratowski--Ryll-Nardzewski selection theorem \cite{Kechris1995} provides a Borel map $\Lambda^\star:Z\to\Omega_H$ with $\Psi\circ\Lambda^\star={\rm id}_Z$, and $F(z,X):=r(\Lambda^\star(z),X)$ is a version by Lemma~\ref{lem:recon}.  Finally, let $\pi_0(\cdot\mid\Psi=z)$ denote the \emph{disintegration} of $\pi_0$ along $\Psi$, i.e.\ the $\Psi_\#\pi_0$-almost surely unique family of Borel probability measures on $\Omega_H$ with $\pi_0(\Psi^{-1}(z)\mid\Psi=z)=1$ and $\pi_0=\int_Z\pi_0(\cdot\mid\Psi=z)\,(\Psi_\#\pi_0)(dz)$ \cite{Kechris1995}.
  \begin{enumerate}[label=(\roman*)]
    \item \emph{(Identifiability is spectral.)}  $\Lambda\sim\Lambda'$ if and only if $\Psi(\Lambda)=\Psi(\Lambda')$.  Consequently $\Psi$ induces a homeomorphism $\Omega_H/{\sim}\;\to Z$, and $Z$ is compact.
    \item \emph{(Factorization of the likelihood.)}  For every $\Lambda\in\Omega_H$, $p(X\mid\Lambda)=\bar p(X)\,F(\Psi(\Lambda),X)$ for $\mu_X$-almost every $X$.  If representatives of the $b_k$ can be chosen with $\sum_{k\in\mathcal{K}}\sup_{\Lambda}|\Psi_k(\Lambda)|\,|b_k(X)|<\infty$ for every $X$ (for instance, if only finitely many $\sigma_k$ are non-zero), the series $\sum_kz_kb_k(X)$ converges absolutely on $Z\times\Omega_X$ and, with negative values replaced by zero, may itself be taken as $F$, so that $p(X\mid\Lambda)=\bar p(X)\sum_k\sigma_k\,a_k(\Lambda)\,b_k(X)$ with $a_k:=\Psi_k/\sigma_k$.
    \item \emph{(The explicit equivalence map $\Phi$.)}  Let $\mathsf{D}_H$ be the set of Borel probability measures on $\Omega_H$ of the form $\rho=(h\circ\Psi)\,\pi_0$ for a Borel function $h:Z\to[0,\infty)$, and let $\mathsf{D}_Z$ be the set of Borel probability measures on $Z$ that are absolutely continuous with respect to $\Psi_\#\pi_0$.  Define
    \begin{equation}
      \Phi(\rho):=\Psi_\#\rho,\qquad
      \Phi^{-1}(\tilde\rho):=\int_Z\pi_0(\,\cdot\mid\Psi=z)\,\tilde\rho(dz);
      \label{eq:equiv}
    \end{equation}
    $\Phi^{-1}(\tilde\rho)$ does not depend on the choice of the disintegration, because $\tilde\rho\ll\Psi_\#\pi_0$.  Then $\Phi:\mathsf{D}_H\to\mathsf{D}_Z$ is a bijection with inverse $\Phi^{-1}$.  Moreover, almost surely under the prior predictive distribution of an $N$-event catalog $X_{1:N}$, the posterior \eqref{eq:posterior} belongs to $\mathsf{D}_H$, and
    \begin{align}
      \Phi\bigl(\pi(\cdot\mid &X_{1:N})\bigr)=\pi^\Sigma(\cdot\mid X_{1:N}),\nonumber\\
      \pi^\Sigma(dz\mid X_{1:N})&:=
      \frac{\prod_{i=1}^NF(z,X_i)\,(\Psi_\#\pi_0)(dz)}{\int_Z\prod_{i=1}^NF(z',X_i)\,(\Psi_\#\pi_0)(dz')}.
      \label{eq:spectral_posterior}
    \end{align}
    The \emph{spectral posterior} $\pi^\Sigma$ is computed from the spectral data (through $F$) and the push-forward prior alone, and $\pi(\cdot\mid X_{1:N})=\Phi^{-1}(\pi^\Sigma(\cdot\mid X_{1:N}))$.
    \item \emph{(Model index.)}  If $\Omega_H=\bigsqcup_\iota\Omega_{H_\iota}$, then $(\iota,\Lambda)\sim(\iota',\Lambda')$ if and only if $\Psi(\iota,\Lambda)=\Psi(\iota',\Lambda')$, and the posterior model probabilities are
    \begin{equation}
      p(\iota\mid X_{1:N})=\int_Z\pi_0(\iota\mid\Psi=z)\,\pi^\Sigma(dz\mid X_{1:N}),
      \label{eq:model_post}
    \end{equation}
    with $\pi_0(\iota\mid\Psi=z):=\pi_0(\{\iota\}\times\Omega_{H_\iota}\mid\Psi=z)$; this equals $\pi^\Sigma(\Psi(\Omega_{H_\iota})\mid X_{1:N})$ when the images $\Psi(\Omega_{H_\iota})$ are pairwise disjoint.
    \item \emph{(Information content.)}  $\sum_{k\geq2}\sigma_k^2=\chi^2(P_{\Lambda X}\Vert\pi_0\otimes\bar P)$.  For each $n$, the truncation $\sum_{k\leq n}\sigma_k\,a_k\otimes b_k$ is a best rank-$n$ approximation of $r$ in $L^2(\pi_0\otimes\bar P)$, with squared error $\sum_{k>n}\sigma_k^2$.  For every $f\in L^2(\pi_0)$, $\Ex[f(\Lambda)\mid X]=\sum_k\sigma_k\inner{f}{a_k}_{L^2(\pi_0)}\,b_k(X)$ in $L^2(\bar p)$.
    \item \emph{(Gauge.)}  $\Sigma$ is unique up to simultaneous sign changes of $(a_k,b_k)$ and simultaneous orthogonal rotations of the $a_k$ and of the $b_k$ within the (finite-dimensional) singular subspaces of repeated non-zero singular values.  Under such a change $\Psi\mapsto O\Psi$ and $\pi^\Sigma\mapsto O_\#\pi^\Sigma$ for an orthogonal $O$ on $\ell^2$, while $\pi(\cdot\mid X_{1:N})$ is unchanged.
  \end{enumerate}
\end{theorem}

\begin{proof}
  (i) If $\Psi(\Lambda)=\Psi(\Lambda')$, Lemma~\ref{lem:recon} gives $r(\Lambda,\cdot)=r(\Lambda',\cdot)$ $\bar P$-a.e., hence $p(\cdot\mid\Lambda)=p(\cdot\mid\Lambda')$ $\mu_X$-a.e.\ on $\{\bar p>0\}$; on $\{\bar p=0\}$ both vanish a.e.\ by (A1).  Conversely, equal likelihoods give equal $r(\Lambda,\cdot)$ in $L^2(\bar p)$ and hence equal $\Psi$.  Thus $\Psi$ is constant exactly on the equivalence classes.  It is continuous (Lemma~\ref{lem:recon}), so it induces a continuous bijection from the compact space $\Omega_H/{\sim}$ (with the quotient topology) onto the metric space $Z$.  Such a bijection is a homeomorphism, and $Z$ is compact.

  (ii) For each $\Lambda$, $F(\Psi(\Lambda),\cdot)=U\Psi(\Lambda)=r(\Lambda,\cdot)$ $\bar P$-a.e.\ by Lemma~\ref{lem:recon}, which gives the identity $\mu_X$-a.e.\ on $\{\bar p>0\}$; on $\{\bar p=0\}$ both sides vanish $\mu_X$-a.e.\ by (A1).  Under the summability condition, $|z_k|=|\Psi_k(\Lambda^\star(z))|\leq\sup_\Lambda|\Psi_k(\Lambda)|$, so the series converges absolutely and defines a jointly measurable function.  Its partial sums converge to $Uz$ in $L^2(\bar p)$, and a subsequence converges $\bar P$-a.e., so the pointwise sum agrees with $Uz$ in $L^2(\bar p)$; since $Uz=r(\Lambda^\star(z),\cdot)\geq0$, replacing negative values by zero does not change its class.

  (iii) Let $\rho=(h\circ\Psi)\pi_0\in\mathsf{D}_H$.  For a Borel set $B\subseteq Z$, $\Psi_\#\rho(B)=\int_{\Psi^{-1}(B)}h\circ\Psi\,d\pi_0=\int_Bh\,d(\Psi_\#\pi_0)$, so $\Phi(\rho)=h\cdot\Psi_\#\pi_0\in\mathsf{D}_Z$.  Moreover $\Phi^{-1}(h\cdot\Psi_\#\pi_0)=\int_Z\pi_0(\cdot\mid\Psi=z)\,h(z)\,(\Psi_\#\pi_0)(dz)=(h\circ\Psi)\pi_0=\rho$, because $\pi_0(\cdot\mid\Psi=z)$ is concentrated on $\Psi^{-1}(z)$, where $h\circ\Psi=h(z)$.  Conversely, for $\tilde\rho\in\mathsf{D}_Z$ let $h:=d\tilde\rho/d(\Psi_\#\pi_0)$; the same computation gives $\Phi^{-1}(\tilde\rho)=(h\circ\Psi)\pi_0\in\mathsf{D}_H$ and $\Phi(\Phi^{-1}\tilde\rho)=\tilde\rho$.  Hence $\Phi$ is a bijection with inverse $\Phi^{-1}$.  For the posterior: almost surely under the prior predictive law of $X_{1:N}$, $0<\int\prod_ip(X_i\mid\Lambda)\,d\pi_0<\infty$ and $\bar p(X_i)>0$ for all $i$, because the integral is the density of that law with respect to $\mu_X^{\otimes N}$.  The events are conditionally independent given $\Lambda$, and the factors $\bar p(X_i)$ do not depend on $\Lambda$ and cancel in \eqref{eq:posterior}.  By (ii) and Fubini's theorem, the exceptional set $\{(\Lambda,X_{1:N}):\exists i,\ p(X_i\mid\Lambda)\neq\bar p(X_i)F(\Psi(\Lambda),X_i)\}$ is $\pi_0\otimes\mu_X^{\otimes N}$-null, and hence, for almost every catalog, the posterior density with respect to $\pi_0$ equals $h\circ\Psi$ $\pi_0$-a.e., with the non-negative Borel function $h(z):=\prod_iF(z,X_i)\big/\int_Z\prod_iF(z',X_i)\,(\Psi_\#\pi_0)(dz')$.  Thus the posterior lies in $\mathsf{D}_H$, and by the first part $\Phi$ maps it to $h\cdot\Psi_\#\pi_0$, which is \eqref{eq:spectral_posterior}.

  (iv) Apply (i)--(iii) on the disjoint union, and note that $p(\iota\mid X_{1:N})=\pi(\{\iota\}\times\Omega_{H_\iota}\mid X_{1:N})=\int_Z\pi_0(\{\iota\}\times\Omega_{H_\iota}\mid\Psi=z)\,\pi^\Sigma(dz\mid X_{1:N})$ by (iii).  If the images are pairwise disjoint, $\pi_0(\iota\mid\Psi=z)=\bone_{\Psi(\Omega_{H_\iota})}(z)$ for $\Psi_\#\pi_0$-a.e.\ $z$.

  (v) The first identity is Lemma~\ref{lem:HS} with $\sigma_1=1$, since $\norm{K}_{\rm HS}^2=\sum_k\sigma_k^2$.  The truncation statement is the Eckart--Young--Schmidt theorem for Hilbert--Schmidt operators \cite{Schmidt1907,EckartYoung1936}.  The last identity is the singular value expansion $K^*=\sum_k\sigma_k\inner{a_k}{\cdot}_{L^2(\pi_0)}\,b_k$ combined with \eqref{eq:Kstar}.

  (vi) Uniqueness up to sign and rotation within the eigenspaces of $K^*K$ belonging to non-zero eigenvalues is standard for compact operators.  If $b'_k=\sum_jO_{kj}b_j$ (and correspondingly $a'_k=\sum_jO_{kj}a_j$) for an orthogonal $O$ acting within such eigenspaces, then $\Psi'=O\Psi$ and $U'=UO^{\mathsf T}$, so $U'\Psi'(\Lambda)=U\Psi(\Lambda)$: the likelihood, and hence the posterior on $\Omega_H$, is unchanged, while $\pi^\Sigma$ is transported by $O$.
\end{proof}

\begin{remark}[Interpretation and scope]
  \label{rem:main}
  (a) Theorem~\ref{thm:main} is an exact reparameterization.  Bayesian inference over hyperparameters modulo observational equivalence coincides with inference over the spectral coordinates $z=\Psi(\Lambda)$, i.e.\ over the expectations of the canonical observables $b_k$, computed from the spectral data and the push-forward prior.  It is a representation of hierarchical Bayesian inference, not a different or more general inference procedure.
  (b) Within a fixed DAG (Level~A), inference locates $z$ in the image $\Psi(\Omega_{H_\iota})$; comparison across DAGs (Level~B) compares the images $\Psi(\Omega_{H_\iota})$ in the common space $\ell^2$, Eq.~\eqref{eq:model_post}.  Bayes factors require the observation space to be common to the models compared, which is why the observed layer $\{d,I_{\rm det}\}$ of $G_{\rm phys}$ is built on the data $d$.
  (c) The normalization by the prior and the prior predictive is canonical.  It makes $\sigma_1=1$, ties the singular values to the $\chi^2$-information, and makes the singular values invariant under measurable bijective reparameterizations of $\Lambda$ and of $X$ (the singular functions transform by composition).  An analogous construction with other reference measures (e.g.\ Lebesgue measure on $\Omega_H$ and $\Omega_X$) is possible under analogous assumptions, but its singular values change under reparameterization and lose their information-theoretic meaning.
  (d) The expansion of Lemma~\ref{lem:HS} is the canonical expansion of the bivariate distribution of $(\Lambda,X)$ \cite{Lancaster1958,Buja1990}, and $\sigma_2$ is the Hirschfeld--Gebelein--R\'enyi maximal correlation between $\Lambda$ and $X$ \cite{Hirschfeld1935,Gebelein1941,Renyi1959}, i.e.\ the largest correlation between a function of the hyperparameters and a function of a single observation.  Operator formulations of Bayes' rule have also been developed in reproducing-kernel Hilbert spaces, where conditional distributions are embedded through a chosen positive-definite kernel \cite{Fukumizu2013}; here, by contrast, the Hilbert spaces and the operator $K$ are fixed canonically by the prior and the prior predictive distribution.  What the present framework adds is the use of this expansion as the organizing principle of hierarchical population inference on a DAG, the explicit map $\Phi$, and the classification of models through their spectral images.
  (e) If the data are iid from $P_{\Lambda_0}$, Doob's consistency theorem \cite{Doob1949,GhosalvdV2017}, applied to the identifiable parameter $z=\Psi(\Lambda)$, implies that for $\pi_0$-almost every $\Lambda_0$ the spectral posterior converges weakly to $\delta_{\Psi(\Lambda_0)}$ and the posterior on $\Omega_H$ concentrates on the class of $\Lambda_0$.
\end{remark}

\subsection{Worked Example: the Two-Component Mass Model}
\label{Sec:eigenmodes}

Fix all hyperparameters except the Gaussian mixing fraction $\lambda\in[0,1]$, with shape parameters $h_0=(\alpha,m_{\min},m_{\max},\mu_{\rm pp},\sigma_{\rm pp},\beta_q)$ and the spin and redshift hyperparameters held at given values.  Distributing the common factor $q^{\beta_q}/C_q(\beta_q,m_1,m_{\min})$ in \eqref{eq:mass_cpd} gives an exact rewriting of the mass kernel as a two-component mixture,
\begin{equation}
  p(m_1,q\mid\lambda,h_0)=(1-\lambda)\,\phi_{\rm PL}(m_1,q)+\lambda\,\phi_G(m_1,q),
  \label{eq:mass_mix}
\end{equation}
with the component densities
\begin{align}
  \phi_{\rm PL}(m_1,q)
  &:= \frac{m_1^{-\alpha}\,\bone_{\rm PL}(m_1)}{C_{\rm PL}}\,\frac{q^{\beta_q}}{C_q(\beta_q,m_1,m_{\min})},
  \label{eq:phiPL}\\
  \phi_G(m_1,q)
  &:= \frac{\mathcal{N}_{\rm pp}(m_1)\,\bone_{\rm pp}(m_1)}{C_G}\,\frac{q^{\beta_q}}{C_q(\beta_q,m_1,m_{\min})},
  \label{eq:phiG}
\end{align}
each a normalized density on $\Omega_M$, because the factor $q^{\beta_q}/C_q$ integrates to $1$ over $q$ for every $m_1$.  For a prior density $f$ on $[0,1]$, the restricted push-forward
\begin{align}
  (T_m^{(h_0)}f)(m_1,q)&:=\int_0^1f(\lambda)\,p(m_1,q\mid\lambda,h_0)\,d\lambda\nonumber\\
  &\;=\bar f_0\,\phi_{\rm PL}+\bar f_1\,\phi_G,
  \label{eq:Tmhat}
\end{align}
with $\bar f_0:=\int_0^1(1-\lambda)f(\lambda)\,d\lambda$ and $\bar f_1:=\int_0^1\lambda f(\lambda)\,d\lambda$, has range in $\spn\{\phi_{\rm PL},\phi_G\}$.  The spectral content of this structure at the level of the \emph{data} is made precise as follows.  For $a\in\{{\rm PL},G\}$ let
\begin{align}
  \psi_a(d):=\int_{\Omega_\Theta}&p(d\mid\Theta)\,\phi_a(m_1,q)\nonumber\\
  &\times p_{\rm rest}(\chi_1,\chi_2,c_1,c_2,z)\,d\mu_\Theta,
  \label{eq:psi_a}
\end{align}
where $p_{\rm rest}$ is the (fixed) spin and redshift kernel.  Let $\beta_a:=\int\pi_{\rm det}\,\psi_a\,d\mu_d>0$ and $\tilde\psi_a:=\pi_{\rm det}\,\psi_a/\beta_a$ be the selected component densities.  By \eqref{eq:psel}, the selection-conditioned likelihood is
\begin{equation}
  p_{\rm sel}(d\mid\lambda)=w(\lambda)\,\tilde\psi_G(d)+\bigl(1-w(\lambda)\bigr)\,\tilde\psi_{\rm PL}(d),
  \label{eq:mix_sel}
\end{equation}
with
\begin{equation}
  w(\lambda):=\frac{\lambda\beta_G}{(1-\lambda)\beta_{\rm PL}+\lambda\beta_G},
  \label{eq:wdef}
\end{equation}
where $w(\lambda)$ is the Gaussian fraction \emph{among detected events}, a continuous, strictly increasing bijection of $[0,1]$.

\begin{theorem}[Spectral structure of the two-component mass model]
  \label{thm:gausseigen}
  Let $\pi_0$ be a prior on $[0,1]$ with $\mathrm{Var}_{\pi_0}(w)>0$, let $\bar w:=\Ex_{\pi_0}[w]$, and suppose $\tilde\psi_G\neq\tilde\psi_{\rm PL}$ on a set of positive $\mu_d$-measure.  Let $\bar p=(1-\bar w)\tilde\psi_{\rm PL}+\bar w\,\tilde\psi_G$ be the prior predictive density and $g:=(\tilde\psi_G-\tilde\psi_{\rm PL})/\bar p$.  Then the operator $K$ of Definition~\ref{def:K} has exactly two non-zero singular values,
  \begin{equation}
    \sigma_1=1,\qquad \sigma_2=\mathrm{sd}_{\pi_0}(w)\,\norm{g}_{L^2(\bar p)},
    \label{eq:sigma2}
  \end{equation}
  with $a_1=b_1=\bone$, $a_2=(w-\bar w)/\mathrm{sd}_{\pi_0}(w)$, and $b_2=g/\norm{g}_{L^2(\bar p)}$, and the spectral embedding is
  \begin{equation}
    \Psi(\lambda)=\Bigl(1,\ \bigl(w(\lambda)-\bar w\bigr)\norm{g}_{L^2(\bar p)}\Bigr).
    \label{eq:spectral_decomp}
  \end{equation}
  Consequently $\lambda$ is identifiable, and the posterior of $\lambda$ is the pull-back of a spectral posterior on a line segment.  Moreover $\sigma_2^2=\chi^2(P_{\lambda X}\Vert\pi_0\otimes\bar P)$ equals $\mathrm{Var}_{\pi_0}(w)$ times the $\chi^2$-distinguishability $\norm{g}_{L^2(\bar p)}^2$ of the two selected components.
\end{theorem}

\begin{proof}
  Since $w\in[0,1]$ and $\mathrm{Var}_{\pi_0}(w)>0$, we have $0<\bar w<1$.  Hence $\bar p\geq\min(\bar w,1-\bar w)(\tilde\psi_{\rm PL}+\tilde\psi_G)$, which gives $|g|\leq1/\min(\bar w,1-\bar w)$ and $p_{\rm sel}(\cdot\mid\lambda)\leq\bar p/\min(\bar w,1-\bar w)$; in particular (A1) holds.  From \eqref{eq:mix_sel}, $p_{\rm sel}(\cdot\mid\lambda)-\bar p=(w(\lambda)-\bar w)(\tilde\psi_G-\tilde\psi_{\rm PL})$, i.e.
  \[
    r(\lambda,X)=1+\bigl(w(\lambda)-\bar w\bigr)\,g(X),
  \]
  which is continuous in $\lambda$ with values in $L^2(\bar p)$, so (A2) holds.  Therefore, for $g'\in L^2(\bar p)$, $(Kg')(\lambda)=\inner{r(\lambda,\cdot)}{g'}_{L^2(\bar p)}=\inner{\bone}{g'}_{L^2(\bar p)}\bone+\inner{g}{g'}_{L^2(\bar p)}(w(\lambda)-\bar w)$.  The two terms are orthogonal on both sides: $\inner{w-\bar w}{\bone}_{L^2(\pi_0)}=0$, and $\inner{g}{\bone}_{L^2(\bar p)}=\int(\tilde\psi_G-\tilde\psi_{\rm PL})\,d\mu_d=0$.  Normalizing both factors gives the singular value decomposition with the stated $\sigma_k$, $a_k$, $b_k$, and $\sigma_2>0$ because $g\neq0$.  Directly from Definition~\ref{def:Psi}, $\Psi_1(\lambda)=\inner{r(\lambda,\cdot)}{\bone}_{L^2(\bar p)}=1$ and $\Psi_2(\lambda)=\inner{r(\lambda,\cdot)}{g}_{L^2(\bar p)}/\norm{g}_{L^2(\bar p)}=(w(\lambda)-\bar w)\norm{g}_{L^2(\bar p)}$ for every $\lambda$, which is \eqref{eq:spectral_decomp}.  Since $r(\lambda,\cdot)\in\spn\{b_1,b_2\}$ for every $\lambda$, the conclusion of Lemma~\ref{lem:recon} holds here without the full-support assumption, and the proofs of Theorem~\ref{thm:main}(i)--(iii) apply without change.  The equivalence classes are single points: $p_{\rm sel}(\cdot\mid\lambda)=p_{\rm sel}(\cdot\mid\lambda')$ means $(w(\lambda)-w(\lambda'))(\tilde\psi_G-\tilde\psi_{\rm PL})=0$, i.e.\ $w(\lambda)=w(\lambda')$, i.e.\ $\lambda=\lambda'$.  The posterior statement is Theorem~\ref{thm:main}(iii), and the final identity is Theorem~\ref{thm:main}(v).
\end{proof}

In the absence of selection effects ($\pi_{\rm det}\equiv1$) we have $\beta_{\rm PL}=\beta_G=1$, hence $w=\lambda$ and $\tilde\psi_a=\psi_a$.  In the absence of both selection effects and measurement noise, i.e.\ formally $\pi_{\rm det}\equiv1$ and $d=\Theta$, $\tilde\psi_a$ reduces to $\phi_a$ times the fixed spin and redshift density; since $d=\Theta$ corresponds to the undominated kernel $\delta_{x_\Theta}$, this is a formal limit rather than an instance of Theorem~\ref{thm:gausseigen}.  In this limit \eqref{eq:spectral_decomp} states that the Gaussian mixing fraction is, up to an affine change of variables, the second spectral coordinate of the mass operator.  The Gaussian peak itself enters through the second canonical observable $b_2\propto(\tilde\psi_G-\tilde\psi_{\rm PL})/\bar p$, the data-space feature that best separates the two components relative to the prior predictive distribution.  The same argument applies to any finite mixture.

\begin{corollary}[Finite mixtures and formation channels]
  \label{cor:channels}
  Let the population be a mixture of $C$ components (e.g.\ formation channels), indexed by $a=1,\ldots,C$, with fractions $f=(f_1,\ldots,f_C)$ in the simplex and selected component densities $\tilde\psi_a$ with detection probabilities $\beta_a>0$, so that $p_{\rm sel}(\cdot\mid f)=\sum_aw_a(f)\,\tilde\psi_a$ with $w_a(f)=f_a\beta_a/\sum_{a'}f_{a'}\beta_{a'}$.  Let the prior on the fractions have full support and the per-component hyperparameters be held at given values.  Then $K$ has rank at most $C$, the spectral embedding $\Psi$ is an affine function of the detected fractions $w(f)=(w_1(f),\ldots,w_C(f))$, and $\Psi$ is injective (the fractions are identifiable) if and only if $\tilde\psi_1,\ldots,\tilde\psi_C$ are linearly independent.
\end{corollary}

\begin{proof}
  With $\bar w_a:=\Ex_{\pi_0}[w_a]>0$ (full support) and the prior predictive density $\bar p=\sum_a\bar w_a\tilde\psi_a$, we have $r(f,\cdot)=1+\sum_a(w_a(f)-\bar w_a)\,\tilde\psi_a/\bar p$, and $0\leq\tilde\psi_a/\bar p\leq1/\bar w_a$, so (A1)--(A2) hold.  Hence the range of $K$ satisfies $\mathrm{ran}\,K\subseteq\spn\{\bone,w_1-\bar w_1,\ldots,w_C-\bar w_C\}$, whose dimension is at most $C$ because $\sum_a(w_a-\bar w_a)=0$.  Each $\Psi_k(f)=\inner{r(f,\cdot)}{b_k}_{L^2(\bar p)}$ is affine in $w(f)$.  By Theorem~\ref{thm:main}(i), $\Psi(f)=\Psi(f')$ if and only if $\sum_a(w_a(f)-w_a(f'))\tilde\psi_a=0$.  If the $\tilde\psi_a$ are linearly independent, this forces $w(f)=w(f')$ and hence $f=f'$, because $f_a\propto w_a/\beta_a$.  If they are linearly dependent, choose a non-zero coefficient vector $u\in\R^C$ with $\sum_au_a\tilde\psi_a=0$.  Integrating gives $\sum_au_a=0$, so $w(f)+tu$ remains in the simplex for an interior $w(f)$ and small $|t|$, and it defines a different $f'$ with the same $p_{\rm sel}$.  The identifiability statement is the finite-mixture criterion of Yakowitz and Spragins \cite{YakowitzSpragins1968}, applied here to the selected templates; the spectral formulation adds the explicit embedding $\Psi$ and the rank bound.
\end{proof}

\subsection{Consistency with Orthodox Hierarchical Inference}
\label{Sec:orthodox}

The orthodox selection-corrected hierarchical likelihood \cite{2019MNRAS.486.1086M} for $N$ detected events with data $d_1,\ldots,d_N$ is
\begin{align}
  \mathbb{L}_N(\Lambda)
  &\propto \frac{\prod_{i=1}^N\int p(d_i\mid\Theta)\,p(\Theta\mid\Lambda)\,d\Theta}
    {\left[\int_{\mathcal{D}}\int p(d\mid\Theta)\,p(\Theta\mid\Lambda)\,d\Theta\,d\mu_d(d)\right]^N}\nonumber\\
  &= \frac{\prod_{i=1}^N\int p(d_i\mid\Theta)\,p(\Theta\mid\Lambda)\,d\Theta}
    {\left[\int p_{\rm det}(\Theta)\,p(\Theta\mid\Lambda)\,d\Theta\right]^N},
  \label{eq:hier_lik}
\end{align}
for a deterministic detection threshold with detectable region $\mathcal{D}$.

\begin{proposition}[Orthodox likelihood]
  \label{prop:orthodox}
  For the canonical DAG $G^{(N)}_{\rm phys}$ of Definition~\ref{def:canonical}, the selection-conditioned likelihood \eqref{eq:hlik} of a catalog of detected events coincides with \eqref{eq:hier_lik}.  Its numerator factors are the densities of $T_{\Theta\to d}T_{H\to\Theta}\,\delta_\Lambda$ evaluated at the data, $p(d_i\mid\Lambda)=\frac{d(T_{\Theta\to d}T_{H\to\Theta}\delta_\Lambda)}{d\mu_d}(d_i)$, and its denominator is $\beta(\Lambda)^N=\bigl[(T_{H\to I_{\rm det}}\delta_\Lambda)(\{1\})\bigr]^N$.  Consequently the orthodox posterior is exactly represented by the spectral posterior of Theorem~\ref{thm:main}, $\pi(\cdot\mid d_{1:N})=\Phi^{-1}(\pi^\Sigma(\cdot\mid d_{1:N}))$ for almost every catalog, whenever (A1)--(A2) hold.
\end{proposition}

\begin{proof}
  By \eqref{eq:hlik} and \eqref{eq:pop_lik}, $\mathbb{L}_N(\Lambda)\propto\prod_ip(d_i\mid\Lambda)/\beta(\Lambda)^N$, with $p(d_i\mid\Lambda)=\int p(d_i\mid\Theta)p(\Theta\mid\Lambda)\,d\Theta$ by Theorem~\ref{thm:marg}(ii).  By \eqref{eq:beta_path} with $\pi_{\rm det}=\mathbf{1}_{\mathcal{D}}$, $\beta(\Lambda)=\int_{\mathcal{D}}p(d\mid\Lambda)\,d\mu_d(d)=\int p_{\rm det}(\Theta)\,p(\Theta\mid\Lambda)\,d\mu_\Theta$.  The operator expressions are Theorem~\ref{thm:marg}(ii) and \eqref{eq:beta_path}, and the last statement is Theorem~\ref{thm:main}(iii) applied with $p=p_{\rm sel}$.
\end{proof}

Both the signal and the selection correction are therefore obtained by applying Markov arrows of the same operator algebra to the Dirac input $\delta_\Lambda$, with no external factors.

\section{Conditional Independence of Latent Variables}
\label{Sec:ConditionalIndependence}

\subsection{The Independence Assumption in the Canonical DAG}
\label{Subsec:independence_assumption}

In the canonical DAG $G_{\rm phys}$ introduced in
Section~\ref{Subsubsec:CanonicalDAG}, no directed edges exist between any two nodes
within the latent layer $\Theta$.  Specifically, there are no edges of
the form $M\to\chi_i$, $M\to z$, $\chi_1\to\chi_2$, or any other
connection among the five latent vertices
$\{M,\chi_1,\chi_2,\theta,z\}$; the only dependence between
$m_1$ and $q$ is internal to the mass vertex $M=(m_1,q)$, and the only
dependence between the two tilts is internal to the tilt vertex $\theta$.  By the
factorization established in
Proposition~\ref{prop:factor}, the absence of such edges encodes the
assumption that these variables are \emph{conditionally independent
given the hyperparameters} $H$:
\begin{align}
  p(\Theta\mid H)
  &= p(m_1,q\mid H_m,H_q)\, \nonumber \\ 
    & \quad \,\times \,p(\chi_1,\chi_2,c_1,c_2\mid H_{\rm spin})\,
    p(z\mid H_z).
  \label{eq:cond_indep}
\end{align}
This product factorization is not a consequence of the operator
formalism itself, but a modeling choice: it asserts that, given the
population-level hyperparameters, knowing the mass of a BBH event
provides no additional information about its spin magnitudes, tilt
angles, or redshift, and vice versa.  In the \texttt{gwpopulation} framework,
this assumption is implemented explicitly: the mass, spin, and redshift
submodels are evaluated independently and their outputs multiplied, as
in Eq.~\eqref{eq:joint}.  The tensor product structure of the forward
operator, Eq.~\eqref{eq:tensor}, is the algebraic expression of this
factorization (Theorem~\ref{thm:marg}(iii)).

This assumption is computationally convenient and analytically simple,
but it is a significant simplification of the true astrophysics.  In the
remainder of this section, we examine which aspects of the framework
depend on it and which are robust to its relaxation.

\subsection{Physical Motivation for Conditional Dependence}

Several physical mechanisms are expected to create population-level
correlations between the latent variables in $\Theta$, implying that
Eq.~\eqref{eq:cond_indep} is an approximation even after
conditioning on $H$.

\paragraph{Mass--redshift correlation.}
The merger rate density and the mass distribution of BBHs are both
expected to depend on the metallicity of the stellar progenitors \cite{2010ApJ...714.1217B,2022ApJ...931...17V}.  At
higher redshift, the average stellar metallicity is lower, which leads
to weaker stellar winds, less mass loss, and consequently heavier black
holes.  This creates a population-level correlation $p(m_1,z\mid H)\neq
p(m_1\mid H_m)\,p(z\mid H_z)$: the conditional distribution of primary
mass given redshift is shifted toward higher values at large $z$, even
after conditioning on the shared hyperparameters.  Within the
operator-graph framework, this dependence is encoded by a directed edge
$H_z\to M$ (if redshift hyperparameters directly govern the mass
distribution at each epoch), or more precisely by a latent-level edge
$z\to M$ (if the redshift of each individual event modulates the
probability of that event's mass), or by introducing an additional
shared latent node (such as metallicity) with edges to both $M$ and
$z$.

\paragraph{Mass--spin correlation.}
There is growing observational \cite{2021ApJ...922L...5C} and theoretical \cite{2016ApJ...832L...2R,2018PhRvD..98h4036G} evidence that BBH
formation channel influences both the mass ratio and the spin
orientations simultaneously.  Systems formed through isolated binary
evolution are expected to have mass ratios close to unity and spins
preferentially aligned with the orbital angular momentum, producing a
correlation between $q$ and the tilt cosines $c_i=\cos\theta_i$ (the
variables in which the tilt kernel \eqref{eq:tilt_joint} is written) in the latent layer.
Dynamically assembled BBHs in dense clusters tend to have more extreme
mass ratios and isotropically distributed spins.  If the formation
channel is not explicitly modelled as a latent variable, its effect
manifests as a residual latent-level dependence between $M=(m_1,q)$ and
$(\chi_i,\theta)$ that cannot be absorbed into any factorized
hyperparameter prior.  This can be represented by latent-level
edges such as $M\to\theta$ or $M\to\chi_i$.

\paragraph{Spin--spin correlations.}
For BBHs formed through common-envelope evolution, both component
black holes experience the same tidal environment and the same mass
transfer history \cite{Bavera2020,2021PhRvD.103f3032S}.  This creates correlations between $\chi_1$ and
$\chi_2$ that are not captured by the iid product form of the
magnitude kernel in Eq.~\eqref{eq:spin_cpd}, and correlations between
the tilts beyond the shared-label structure of Eq.~\eqref{eq:tilt_joint}.  The
iid spin-magnitude model currently used in \texttt{gwpopulation} explicitly neglects such
correlations by treating the two spin magnitudes as
independently drawn from identical distributions, and its
spin-orientation model correlates the two tilts only through a shared
label (both aligned or both isotropic).  Relaxing this
assumption requires introducing latent-level edges within the spin
sub-sector, e.g.\ $\chi_1\to\chi_2$, or a shared latent formation-channel
node with edges to all three spin vertices.

\subsection{The Extended DAG with Latent--Latent Edges}

Let $G_{\rm dep}=(V,E_{\rm dep})$ be the extended DAG obtained by
augmenting the canonical edge set $E$ with a set of
\emph{latent--latent edges} $E_{\Theta\Theta}\subset\Theta\times\Theta$,
so that $E_{\rm dep}=E\cup E_{\Theta\Theta}$.  The vertex set $V$
remains unchanged; only the edge set within the latent layer is
enriched.  The resulting graph is still a DAG, provided the added edges
do not create directed cycles, which requires that the latent-level
edges respect a topological ordering within $\Theta$.  For instance,
adding $z\to M$ and $M\to\chi_i$ is cycle-free; adding both
$M\to z$ and $z\to M$ would create a cycle and is forbidden.

By Proposition~\ref{prop:factor}, the joint distribution compatible
with $G_{\rm dep}$ factorizes as
\begin{align}
  p(H,\Theta,X)
  &= \pi_0(H)\, p(z\mid H_z)\, p(m_1,q\mid z,H_m,H_q)\nonumber\\
  &\quad\times p(c_1,c_2\mid M,H_{\rm spin})\prod_{i=1}^2p(\chi_i\mid M,H_{\rm spin})\nonumber\\
  &\quad\times p(d\mid\Theta)\, k_{I_{\rm det}}(d,I_{\rm det}),
\label{eq:joint_dep}
\end{align}
where the ordering $z\to M\to(\chi_i,\theta)$ has been adopted
as an illustrative example.  The main difference from
Eq.~\eqref{eq:joint} is that the CPDs of $M$, $\chi_i$, and
$\theta$ now condition on other latent variables in addition to the
hyperparameters: e.g.\ $p(m_1,q\mid z,H_m,H_q)$ instead of $p(m_1,q\mid H_m,H_q)$.
Each such CPD is still a Markov kernel and hence still defines a
bounded Markov operator; the difference is that the domain of that
operator now includes both a hyperparameter node and a latent parent
node.

\subsection{Impact on the Operator-Graph Structure}

\paragraph{New family operators.}
Each new edge $(u,v)\in E_{\Theta\Theta}$ enlarges the parent set of
$v$, so that the Markov operator of $v$ becomes the family operator
$T_v=T_{\Pa(v)\to v}$ (Definition~\ref{def:opgraph}) with transition density
$k_v(x_u,x_h,x_v)=p(v\mid u,\Pa(v)\cap H)$, where $\Pa(v)\cap H$ is the set of
hyperparameter parents of $v$ (which remain as before).  The
push-forward operator for $v$ in $G_{\rm dep}$ acts on the
\emph{joint} distribution over all parents of $v$, including both the
hyperparameter parents and the new latent parents:
\begin{equation}
  \frac{d(T_v\rho_{\Pa(v)})}{d\mu_v}(x_v)
  = \!\int\! k_v(x_u,x_h,x_v)\,\rho_{\Pa(v)}(dx_u,dx_h),
  \label{eq:new_edge_op}
\end{equation}
where $x_u$ ranges over the new latent parents and $x_h$ over the
hyperparameter parents.  This has the same structure as the
original push-forward formula~\eqref{eq:push}, but acts on a
higher-dimensional domain.

\paragraph{Replacement of the tensor product.}
The tensor product decomposition~\eqref{eq:tensor},
\begin{equation}
  T_{H\to\Theta}
  = T_{H_m,H_q\to M}
    \otimes T_{H_{\rm spin}\to(\chi_1,\chi_2,\theta)}
    \otimes T_{H_z\to z},
  \label{eq:tensor_recall}
\end{equation}
relies on the three sub-sectors being conditionally independent given
$H$, i.e.\ on their having disjoint hyperparameter parents and no latent
parents (Theorem~\ref{thm:marg}(iii)), and is therefore no longer valid when $E_{\Theta\Theta}\neq
\emptyset$.  In the extended DAG $G_{\rm dep}$ with edges $z\to M$
and $M\to(\chi_i,\theta)$, the latent layer kernel is
\begin{align}
  p^{\rm dep}(\Theta\mid H)&=p(z\mid H_z)\,p(m_1,q\mid z,H_m,H_q)\nonumber\\
  &\quad\times p(c_1,c_2\mid M,H_{\rm spin})\prod_{i=1}^2p(\chi_i\mid M,H_{\rm spin}),
  \label{eq:latent_dep}
\end{align}
and the correct forward operator is instead an \emph{ordered composition of extension operators}:
\begin{equation}
  T^{\rm dep}_{H\to\Theta}
  = \Pi_{H\cup\Theta\to\Theta}\;E_{\theta}E_{\chi_2}E_{\chi_1}\,E_M\,E_z
  \quad\text{on }\Meas(\Omega_H),
  \label{eq:chain_comp}
\end{equation}
where the extension operators (Definition~\ref{def:extension}) are applied along the
topological ordering $z\to M\to(\chi_i,\theta)$ of the latent layer, and the
hyperparameters are marginalized at the end.  The extension operators
retain the full joint law of the latent variables, which a chain of
single-vertex push-forwards $T_{M\to(\chi_i,\theta)}\circ T_{z\to M}\circ\cdots$ would lose.
The general expression follows from Proposition~\ref{prop:factor}
applied along any topological ordering of $G_{\rm dep}$.
Although this is a more complex algebraic object than a tensor product,
it remains a Markov arrow of the operator algebra $\Ac(\Tc_{G_{\rm dep}})$
by Definition~\ref{def:algebra}, since the algebra is closed
under composition.

\paragraph{Enriched path structure.}
In the canonical DAG $G_{\rm phys}$, every directed path from a
hyperparameter vertex to the data $d$ has length exactly
two: $H_j\to\vartheta\to d$ with $\vartheta\in\Theta$.  In $G_{\rm dep}$, the additional
latent--latent edges create longer paths.  For instance, the edge
$z\to M$ combined with $M\to d$ creates the
three-step path $H_z\to z\to M\to d$.  Marginalization over the latent
layer is still a composition of Markov operators
(Theorem~\ref{thm:marg}(ii)) and not a sum over these paths: the longer
paths are reflected in the latent layer kernel \eqref{eq:latent_dep},
which is integrated in topological order.  The marginal
likelihood becomes:
\begin{equation}
  p(X\mid H)
  = \int_{\Omega_\Theta}p(X\mid\Theta)\,p^{\rm dep}(\Theta\mid H)\,d\mu_\Theta .
  \label{eq:pathsum_dep}
\end{equation}
Each latent--latent edge contributes an additional conditional
dependence inside this integral and encodes an additional physical dependency.

\subsection{Impact on the Operator Algebra}

For a DAG $G$ with given state spaces, let $\mathfrak{P}(G)$ denote the set of joint laws on $\Omega_V$ that have a density with respect to $\mu_V$ and satisfy the directed local Markov property of $G$; by Theorem~\ref{thm:algebra}(iii), with a product root prior these are exactly the laws $a_G\rho_R$ generated by operator graphs on $G$.

\begin{proposition}[Strict enlargement of the model class]
  \label{prop:algebra_enlarge}
  Let $G_{\rm phys}=(V,E)$ and $G_{\rm dep}=(V,E_{\rm dep})$ with
  $E_{\rm dep}=E\cup E_{\Theta\Theta}$, and
  suppose $E_{\Theta\Theta}$ contains an edge $(u,v)\notin E$, where neither of the reference measures $\mu_u$, $\mu_v$ is concentrated on a single point.  Then:
  \begin{enumerate}[label=(\roman*)]
    \item every operator graph on $G_{\rm phys}$ defines an operator graph on $G_{\rm dep}$, through kernels that do not depend on the added parents, which generates the same joint law $a_G\rho_R$; not every operator graph on $G_{\rm dep}$ arises in this way.
    
    \item $\mathfrak{P}(G_{\rm phys})\subsetneq\mathfrak{P}(G_{\rm dep})$;
    
  \end{enumerate}
\end{proposition}

\begin{proof}
  (i) A kernel $k_v(x_{\Pa_{\rm phys}(v)},x_v)$, regarded as a function of $x_{\Pa_{\rm dep}(v)}\supseteq x_{\Pa_{\rm phys}(v)}$ that ignores the additional coordinates, is a kernel for $G_{\rm dep}$, and the two graphs have the same roots because every edge of $E_{\Theta\Theta}$ ends in $\Theta$.  Since the factorization of Proposition~\ref{prop:factor}(i) is the same product of densities for both graphs, the two operator graphs generate the same joint law.  The operator graph on $G_{\rm dep}$ constructed in (ii) has a kernel $k_v$ that depends on $x_u$, so it does not arise in this way.

  (ii) Let $P\in\mathfrak{P}(G_{\rm phys})$.  The directed local Markov property makes the roots mutually independent, so the root marginal of $P$ is a product of densities, and by Theorem~\ref{thm:algebra}(iii) $P$ is generated by an operator graph on $G_{\rm phys}$.  By (i), $P$ is generated with the same product root prior by an operator graph on $G_{\rm dep}$, so $P\in\mathfrak{P}(G_{\rm dep})$ by Theorem~\ref{thm:algebra}(iii).  For strictness, $u$ is a non-descendant of $v$ in $G_{\rm phys}$: $G_{\rm dep}\supseteq G_{\rm phys}$ contains $u\to v$ and is acyclic, so $G_{\rm phys}$ has no path from $v$ to $u$; and $u\notin\Pa_{\rm phys}(v)$ because $(u,v)\notin E$.  The directed local Markov property of $G_{\rm phys}$ therefore requires $x_v\perp x_u\mid x_{\Pa_{\rm phys}(v)}$ for every law in $\mathfrak{P}(G_{\rm phys})$.  Now choose an operator graph on $G_{\rm dep}$ as follows.  Take a product root prior whose factors have strictly positive densities, and kernels for all vertices other than $v$ with strictly positive transition densities.  Since $\Omega_u$ is standard Borel and $\mu_u$ is $\sigma$-finite and not concentrated on a single point, there is a measurable $B\subseteq\Omega_u$ with $\mu_u(B)>0$ and $\mu_u(\Omega_u\setminus B)>0$; for the same reason there are probability densities $f_1,f_2$ on $\Omega_v$ with $f_1\mu_v\neq f_2\mu_v$.  Set $k_v:=f_1$ if $x_u\in B$ and $k_v:=f_2$ otherwise, ignoring the other parents.  By Theorem~\ref{thm:algebra}(iii) the generated law lies in $\mathfrak{P}(G_{\rm dep})$.  Let $A$ consist of $u$, $\Pa_{\rm phys}(v)$, and all their ancestors in $G_{\rm dep}$; then $v\notin A$, since $v$ is not an ancestor of its own parents.  Because $A$ is ancestral, integrating out $x_{V\setminus A}$ in reverse topological order removes every kernel outside $A$, so the marginal density of $x_A$ is the product of the root density and the kernels of $A\setminus R$, which is strictly positive; integrating it further, the marginal density of $(x_u,x_{\Pa_{\rm phys}(v)})$ is strictly positive.  Hence the conditional probability of $\{x_u\in B\}$ given $x_{\Pa_{\rm phys}(v)}$ lies strictly between $0$ and $1$.  On the other hand, by Proposition~\ref{prop:factor}(iv) the conditional law of $x_v$ given $x_{\Pa_{\rm dep}(v)}$ is $k_v(x_u,\cdot)\,\mu_v$, a function of $x_u$ alone; since $\{u\}\cup\Pa_{\rm phys}(v)\subseteq\Pa_{\rm dep}(v)$, the tower property shows that the conditional law of $x_v$ given $(x_u,x_{\Pa_{\rm phys}(v)})$ is $f_1\mu_v$ or $f_2\mu_v$ according to whether $x_u\in B$.  If $x_v\perp x_u\mid x_{\Pa_{\rm phys}(v)}$ held, this conditional law would not depend on $x_u$, which would force $f_1\mu_v=f_2\mu_v$.  Hence $x_v$ and $x_u$ are not conditionally independent given $x_{\Pa_{\rm phys}(v)}$, and the law lies in $\mathfrak{P}(G_{\rm dep})\setminus\mathfrak{P}(G_{\rm phys})$.
\end{proof}

\begin{remark}
  Proposition~\ref{prop:algebra_enlarge} is a precise
  statement of the Level~B distinction introduced in
  Section~\ref{Sec:refine}: adding latent--latent edges to $G_{\rm
  phys}$ produces a different DAG (Definition~\ref{def:levels}),
  and it generates a strictly larger model class encoding a richer
  set of astrophysical hypotheses.  In particular, adding edges
  removes conditional-independence constraints and therefore
  \emph{enlarges} the set of distributions compatible with the
  extended model; the canonical model is the special case of
  $G_{\rm dep}$ in which the new kernels ignore their latent parents.
  We state the enlargement at the level of model classes and generated
  laws because a comparison of the algebras themselves is subtler: the
  extension operators of the two graphs have different admissible
  domains (Definition~\ref{def:extension}), and for an edge between
  vertices already joined by a directed path, compositions in the
  smaller graph may already produce operators of the new form.
\end{remark}

\subsection{Impact on the Laplacian}

The operator Laplacian is defined on single-parent graphs
(Definition~\ref{def:laplacian}), because a vertex with several parents
requires the joint law of its parents; it therefore does not acquire a
separate term for each new latent--latent edge.  For $G_{\rm dep}$ it is
used on the grouped chain $H\to\Theta\to X$, exactly as for
$G_{\rm phys}$: the form of Eq.~\eqref{eq:Lcanon} is unchanged, and only
the latent layer operator changes, from the tensor
product~\eqref{eq:tensor_recall} to the ordered
composition~\eqref{eq:chain_comp}.  The characterization of
Theorem~\ref{thm:kernel} continues to hold explicitly for the grouped
chain: $f=\Lc_{G_{\rm chain}}^{-1}s$ is the system of single-vertex
marginals of the joint distribution with root marginals $s$, and the
Green's operator $\Lc_{G_{\rm chain}}^{-1}$ is the path sum over the grouped chain.  The
proof is identical, as it relies only on Proposition~\ref{prop:factor},
which holds for any DAG.

\subsection{Impact on the Spectral Structure}

Theorem~\ref{thm:gausseigen} identifies the detected Gaussian mass
fraction, up to an affine change of variables, with the second spectral
coordinate of the forward operator $K$ of Definition~\ref{def:K}.  This result remains valid in $G_{\rm dep}$ whenever the
mixing fraction $\lambda$ enters the latent layer kernel
affinely, for instance, when the mass kernel
$p(m_1,q\mid z,H_m,H_q)$ is a $\lambda$-mixture of two components and
the spin kernels depend on $M$ but not on $\lambda$.  In that case the
total forward operator in $G_{\rm dep}$ satisfies
\begin{equation}
  p^{\rm dep}(d\mid\lambda)=(1-\lambda)\,\psi^{\rm dep}_{\rm PL}(d)+\lambda\,\psi^{\rm dep}_G(d),
  \label{eq:total_dep}
\end{equation}
with
\begin{align}
  \psi^{\rm dep}_a(d)&=\int_{\Omega_\Theta}p(d\mid\Theta)\,p(z\mid H_z)\,\phi_a(m_1,q\mid z)\nonumber\\
  &\quad\times p(c_1,c_2\mid M,H_{\rm spin})\prod_{i=1}^2p(\chi_i\mid M,H_{\rm spin})\,d\mu_\Theta,
\end{align}
where $p(\chi_i\mid M,H_{\rm spin})$ and $p(c_1,c_2\mid M,H_{\rm spin})$ now explicitly
depend on $M$.  Equation~\eqref{eq:total_dep} is the density of the
data before selection.  As in Section~\ref{Sec:eigenmodes}, let
$\beta^{\rm dep}_a:=\int\pi_{\rm det}\,\psi^{\rm dep}_a\,d\mu_d$ and
$\tilde\psi^{\rm dep}_a:=\pi_{\rm det}\,\psi^{\rm dep}_a/\beta^{\rm dep}_a$ be the
detection probabilities and selected densities of the two components; then
\eqref{eq:psel} gives
$p^{\rm dep}_{\rm sel}(d\mid\lambda)=w^{\rm dep}(\lambda)\,\tilde\psi^{\rm dep}_G(d)+\bigl(1-w^{\rm dep}(\lambda)\bigr)\,\tilde\psi^{\rm dep}_{\rm PL}(d)$,
with the detected Gaussian fraction
$w^{\rm dep}(\lambda):=\lambda\beta^{\rm dep}_G/[(1-\lambda)\beta^{\rm dep}_{\rm PL}+\lambda\beta^{\rm dep}_G]$
built from $\beta^{\rm dep}_a$ exactly as \eqref{eq:wdef} is built from $\beta_a$.
Provided $\beta^{\rm dep}_{\rm PL},\beta^{\rm dep}_G>0$,
$\mathrm{Var}_{\pi_0}(w^{\rm dep})>0$, and
$\tilde\psi^{\rm dep}_G\neq\tilde\psi^{\rm dep}_{\rm PL}$ on a set of positive
$\mu_d$-measure, these are the hypotheses of Theorem~\ref{thm:gausseigen}
with $\beta_a$, $\tilde\psi_a$, and $w$ replaced by $\beta^{\rm dep}_a$,
$\tilde\psi^{\rm dep}_a$, and $w^{\rm dep}$, and its proof applies without
change, since it uses only the two-component form of the selection-conditioned
likelihood: the operator still has rank two,
and the detected Gaussian fraction $w^{\rm dep}(\lambda)$ is still an affine function of the
second spectral coordinate.  What changes is the second canonical
observable $b_2\propto(\tilde\psi^{\rm dep}_G-\tilde\psi^{\rm dep}_{\rm PL})/\bar p$.
The marginalisation over $M$ in
\eqref{eq:total_dep} couples the mass and spin integrals, so the
Gaussian mass component does not factor out as a separate
mass-only feature of the data.  Instead,
the singular functions of the forward operator $K$ in $G_{\rm dep}$ are
correlated functions of the data that carry the joint mass and spin
content, reflecting the physical correlations
encoded by the latent--latent edges.

This implies that, in a correlated model, one cannot
simply identify a ``Gaussian mass component'' by inspecting the
univariate mass distribution: the spectral decomposition of the full forward operator $K$ will mix mass and spin information in its singular
functions.  The spectral representation then operates on these joint singular functions
rather than on the factorized sub-operators.

\subsection{Robustness of the General Theorems}

Importantly, the foundational theorems of the operator-graph framework
are stated at the level of arbitrary DAGs and
therefore remain valid for $G_{\rm dep}$.  We verify this
for each result in turn.

\paragraph{Proposition~\ref{prop:factor} (Bayesian factorization).}
The proof uses only the existence of a topological ordering and the
definition of the extension operators, both of which hold for any
DAG, including $G_{\rm dep}$.  The factorization now produces
Eq.~\eqref{eq:joint_dep} rather than Eq.~\eqref{eq:joint}, but the
form of the proof is unchanged.

\paragraph{Theorem~\ref{thm:marg} (Marginalization by composition).}
The composition formula~\eqref{eq:marg} is proved by factorizing the
joint density and applying Fubini--Tonelli, neither of which requires
conditional independence of the latent variables.  In $G_{\rm dep}$,
parts (i) and (ii) hold with the latent layer kernel~\eqref{eq:latent_dep},
whose factors along the longer paths are integrated in topological
order; only part (iii), the sector tensor product, no longer applies.

\paragraph{Proposition~\ref{prop:opinfer} (Operator identification).}
The argument that the posterior depends on the operator graph only
through the selection-conditioned likelihood
once the DAG is fixed does not use conditional independence at any
point.  The enlarged operator graph $\Tc_{G_{\rm dep}}$ includes the
new family operators, but the identification principle is
the same.

\paragraph{Theorem~\ref{thm:algebra} (Operator algebra).}
The representation $\rho_V=a_G\rho_R$ and the characterization of the
compatible distributions in Theorem~\ref{thm:algebra}(iii)
hold by the same steps as before, since the proof uses only
Proposition~\ref{prop:factor} and the recursive-factorization theorem,
both valid for any DAG.  The only change
is that the tensor product decomposition~\eqref{eq:tensor} is no longer
the correct expression for $T^{\rm dep}_{H\to\Theta}$; it is
replaced by the ordered composition~\eqref{eq:chain_comp}, and the
model class enlarges (Proposition~\ref{prop:algebra_enlarge}).

\paragraph{Theorem~\ref{thm:kernel} (Path-sum inverse of the Laplacian).}
The characterization uses only Proposition~\ref{prop:factor}(iii) on
single-parent graphs, which holds for any DAG.  On the grouped chain,
the Laplacian of $G_{\rm dep}$ has the same form as that of
$G_{\rm phys}$ with the modified latent layer operator, and the
correspondence between solutions of $\Lc_{G_{\rm chain}}f=s$ and consistent
marginal systems remains exact.

\paragraph{Theorem~\ref{thm:coarsegrain} (Coarse-graining).}
The corner-algebra relationship $\Ac(\Tc)\subseteq e\,\Ac(\Tc^+)\,e$
remains valid whenever the elimination condition is met.  In fact, a conditionally dependent model
$G_{\rm dep}$ is \emph{closer} to the eliminated form of a synthesis model $G_{\rm synth}$
than $G_{\rm phys}$ is: per-event microscopic variables that influence
several sectors induce exactly the latent--latent dependences of
$G_{\rm dep}$ (Remark~\ref{rem:coarsegrain}(c)).

\paragraph{Theorem~\ref{thm:main} (Exact spectral representation).}
The explicit map $\Phi$ between the Bayesian posterior and the spectral posterior is
constructed entirely from the selection-conditioned likelihood and the
prior (Lemmas~\ref{lem:HS} and~\ref{lem:recon}), neither of
which depends on the conditional independence structure of the latent
layer.  The theorem therefore holds for $G_{\rm dep}$ with the same
proof under assumptions (A1)--(A2), the only change being that the total forward operator
is now computed via the ordered
composition~\eqref{eq:chain_comp} rather than
via the tensor product~\eqref{eq:tensor_recall}.  Specifically, Definitions~\ref{def:bayesobj} and~\ref{def:spec-setting} involve the model only through $p_{\rm sel}(X\mid\Lambda)$, and for $G_{\rm dep}$ the numerator $p(d\mid\Lambda)\,\mu_d$ is again the $d$-marginal of $T_{\Theta\to X}T^{\rm dep}_{H\to\Theta}\delta_\Lambda$ by Theorem~\ref{thm:marg}(ii), while $\beta(\Lambda)$ is computed from the same operator as in \eqref{eq:beta_path}.

\subsection{Summary: What Changes and What Does Not}

We conclude that the conditional independence of latent
variables is an astrophysical modeling choice that the mathematical framework
does not require.  All foundational theorems hold for any
valid DAG.  The specific consequences of relaxing conditional
independence are: (i) the tensor product structure breaks and is
replaced by an ordered composition of extension operators; (ii) the path set enriches,
carrying additional physical information about latent correlations in
its longer paths through the latent layer kernel; (iii) the model class strictly enlarges; (iv)
the canonical observables of the forward operator $K$ mix mass and spin information; and (v) any such extension constitutes a
Level~B change, defining a new DAG equivalence class.  The
decision of whether to include latent--latent edges is therefore not
a question within the operator-graph framework, but a prior
astrophysical assumption about which physical correlations are
modelled explicitly and which are marginalised over.

Table~\ref{tab:latent_edges} summarizes the impact of introducing latent--latent edges across the framework presented here.

\begin{table*}[th!]
\caption{Impact of latent--latent edges (conditional dependence) on the operator-graph framework.  Results in the left column refer to Sections~\ref{Sec:MathMeth1} and \ref{Sec:MathMeth2}.}
\label{tab:latent_edges}
\setlength{\tabcolsep}{10pt}
\renewcommand{\arraystretch}{1.4}
\begin{tabular}{p{8.5cm}|p{8.5cm}}
\hline
\hline
\textbf{Element of the framework} & \textbf{Status under conditional dependence} \\
\hline
Bayesian factorization (Prop.~\ref{prop:factor}) &
  Valid for any DAG; the factorization now includes kernels $p(v\mid\Pa(v))$ with latent parents. \\
\hline
Marginalization by composition (Thm.~\ref{thm:marg}) &
  Parts (i)--(ii) valid; the latent layer kernel is no longer a product over sectors, so part (iii) does not apply. \\
\hline
Operator identification (Prop.~\ref{prop:opinfer}) &
  Valid unchanged under hypothesis (V); the enlarged operator graph is identified up to observational equivalence. \\
\hline
Sector tensor product (Eq.~\eqref{eq:tensor}) &
  \textbf{No longer valid.}~Replaced by an ordered composition of extension operators (Eq.~\eqref{eq:chain_comp}). \\
\hline
Spectral structure of the mass mixture (Thm.~\ref{thm:gausseigen}) &
  Valid whenever the mixing fraction enters affinely and the hypotheses of Thm.~\ref{thm:gausseigen} hold for the selected components, with $\beta^{\rm dep}_a$, $\tilde\psi^{\rm dep}_a$, and $w^{\rm dep}$ in place of $\beta_a$, $\tilde\psi_a$, and $w$; the second canonical observable now mixes mass and spin information. \\
\hline
Joint distributions and model class (Thm.~\ref{thm:algebra}, Prop.~\ref{prop:algebra_enlarge}) &
  Valid; the model class strictly enlarges, $\mathfrak{P}(G_{\rm phys})\subsetneq\mathfrak{P}(G_{\rm dep})$. \\
\hline
Operator Laplacian (Def.~\ref{def:laplacian}, Thm.~\ref{thm:kernel}) &
  Valid on the grouped chain $H\to\Theta\to X$; only the latent layer operator changes. \\
\hline
Latent-variable elimination (Thm.~\ref{thm:coarsegrain}) &
  Valid under the elimination condition; per-event microphysics affecting several sectors produces $G_{\rm dep}$-type dependence. \\
\hline
Exact spectral representation (Thm.~\ref{thm:main}) &
  Valid for any DAG under (A1)--(A2); the spectral data now encode joint mass--spin structure. \\
\hline
Classification of \texttt{gwpopulation} models (Thm.~\ref{thm:classify}) &
  Valid; any model introducing a latent--latent edge defines a new DAG class (Level~B difference).\\
\hline
\hline
\end{tabular}
\end{table*}

\section{Applications of the Operator-Graph Picture}
\label{Sec:Applications}


\subsection{Classification of \texttt{gwpopulation} Models}
\label{Sec:GWModels}

All population models considered here share the hyperparameter-to-data structure $H\to\Theta\to X$ of Definition~\ref{def:canonical}, with the same physical latent space (component masses, spins, and redshift) and the same observation layer $X=\{d,I_{\rm det}\}$; they differ in how the latent layer is organized into vertices and in which conditional independences are imposed.

\begin{definition}[Level A and Level B]
  \label{def:levels}
  A \emph{population model} is a DAG with vertex partition $V=H\sqcup\Theta\sqcup X$, in which $H$ is the set of roots (the hyperparameter vertices, carrying a prior), every vertex of $\Theta$ is latent (unobserved and non-root), and $X=\{d,I_{\rm det}\}$ is the observation layer of Definition~\ref{def:canonical}, with the data kernel \eqref{eq:signal_kernel}, whose parents are the latent vertices that carry the physical source parameters, and the detection kernel \eqref{eq:det_pipeline}; every non-root vertex carries a family of kernels parameterized by the hyperparameters.  Two population models are \emph{Level-A equivalent} if there is an isomorphism of their DAGs that is the identity on the observation layer, maps hyperparameter vertices to hyperparameter vertices (whose state spaces, i.e.\ the hyperparameterizations, may differ) and latent vertices to latent vertices, and is accompanied, for each latent vertex, by a measurable bijection of state spaces relating the same physical parameters in different coordinates (for example $(m_1,q)\mapsto(m_1,qm_1)$).  Otherwise the models differ at \emph{Level~B}.  Level-A differences are differences of kernel families on a common graph; Level-B differences change the vertices or edges of the graph, i.e.\ the conditional-independence structure or the latent variables through which the hyperparameters act.
\end{definition}

Two remarks clarify the definition.  First, non-isomorphic DAGs can be Markov equivalent (encode the same conditional independences) \cite{VermaPearl1990}; Level~B is a statement about the graph used to represent a model, and Markov-inequivalent Level-B changes are those that change the model class $\mathfrak{P}(G)$.  Second, a model that specifies the population only through a coarser variable $s$ of a sector, such as the effective spin $\chi_{\rm eff}$, is represented by a latent vertex $s$ with hyperparameter parents and a \emph{fixed} (hyperparameter-independent) kernel from $s$ (together with any other latent vertices on which the map to $s$ depends, such as the masses for $\chi_{\rm eff}$) to the remaining physical coordinates of the sector, as required by the common data likelihood $p(d\mid\Theta)$.  In practice this completion kernel is the parameter-estimation prior conditional on $s$.  It is concentrated on the level sets of $s$ and is therefore not dominated by $\mu$ on the remaining coordinates; it enters through the general extension operator described after Definition~\ref{def:extension}.  The results applied to such models concern the joint law as a measure and the data density $p_{\rm sel}(d\mid\Lambda)$, which exists because the data kernel $p(d\mid\Theta)$ is dominated, so they remain valid.

Combining Definition~\ref{def:levels} with Theorem~\ref{thm:algebra}:

\begin{theorem}[\texttt{gwpopulation} Classification]
  \label{thm:classify}
  All \texttt{gwpopulation} submodels fall into a finite set of DAG equivalence classes, within each of which differences between submodels are
  purely Level~A (operator-level):
  \begin{enumerate}[label=(\roman*)]
    \item \emph{Mass models with a joint mass kernel.}
      Models defining $p(m_1,q\mid H)$ explicitly (e.g.
      \texttt{\seqsplit{power\_law\_primary\_mass\_ratio}},
      \texttt{\seqsplit{two\_component\_primary\_mass\_ratio}}, and the smoothed models such as \texttt{\seqsplit{SinglePeakSmoothedMassDistribution}}) share the DAG
      $G_{\rm phys}$ and differ only in the kernel of
      $T_{H_m,H_q\to M}$; these are Level~A differences.  The same holds for models defining a joint $p(m_1,m_2\mid H)$, up to the change of coordinates $(m_1,q)\leftrightarrow(m_1,m_2)$ with Jacobian $m_1$.  This includes the pairing models \texttt{\seqsplit{power\_law\_primary\_secondary\_independent}} and \texttt{\seqsplit{two\_component\_primary\_secondary\_independent}} and their \texttt{identical} variants, which multiply two one-dimensional mass densities and truncate the product to $m_1\geq m_2$, so that $m_1$ and $m_2$ are dependent given $H$.

    \item \emph{Mass models without a joint mass kernel.}  A model defining an untruncated product
      $p(m_1\mid H)\,p(m_2\mid H)$, or only a single-mass distribution $p(m\mid H)$, requires replacing the mass vertex $M$ by two mass vertices $m_1,m_2$, each with state space $[m_{\rm lo},m_{\rm hi}]$ and without an edge between them, or inserting a coarse mass vertex $s$ between $H_m$ and $M$, with a fixed completion kernel from $s$ to $M$.  This alters both $V$ and $E$, yielding a
      distinct DAG equivalence class: a Level~B difference.  The pairing models of the \texttt{gwpopulation} library impose $m_1\geq m_2$ and therefore belong to (i); its one-dimensional mass densities (e.g.\ \texttt{\seqsplit{power\_law\_mass}}, \texttt{\seqsplit{two\_component\_single}}) fall in this class only when used on their own, rather than as the primary-mass factor of a model of class (i).

    \item \emph{Component-spin models.}  Models defining a product of per-black-hole spin-magnitude kernels and a kernel for the pair of tilts (e.g.\ \texttt{\seqsplit{iid\_spin\_magnitude\_beta}} or \texttt{\seqsplit{independent\_spin\_magnitude\_beta}} combined with \texttt{\seqsplit{iid\_spin\_orientation\_gaussian\_isotropic}} or \texttt{\seqsplit{independent\_spin\_orientation\_gaussian\_isotropic}}, and the spline models \texttt{\seqsplit{SplineSpinMagnitudeIdentical}} and \texttt{\seqsplit{SplineSpinTiltIdentical}}) share
      $G_{\rm phys}$ with Level~A variation in the kernels of $\chi_1$, $\chi_2$, and $\theta$.  A joint kernel for the two spin magnitudes that does not factorize is a Level~B difference.

    \item \emph{Effective-spin models.}  Models defining
      $p(\chi_{\rm eff}\mid H_{\rm spin})$ or
      $p(\chi_{\rm eff},\chi_p\mid H_{\rm spin})$ (e.g.\ \texttt{\seqsplit{gaussian\_chi\_eff}}, \texttt{\seqsplit{GaussianChiEffChiP}}) insert a coarse effective-spin
      vertex $s=\chi_{\rm eff}$ or $s=(\chi_{\rm eff},\chi_p)$ with parent $H_{\rm spin}$, and replace the spin vertices $\chi_1,\chi_2,\theta$ by a single physical-spin vertex with parents $s$ and $M$ and a fixed completion kernel, altering the DAG
      structure.  This is a Level~B difference.

    \item \emph{Redshift models.}  All models defining $p(z\mid H_z)$
      (e.g. \texttt{\seqsplit{PowerLawRedshift}} \cite{2018ApJ...863L..41F}, \texttt{\seqsplit{MadauDickinsonRedshift}} \cite{MadauDickinson2014})
      share $G_{\rm phys}$ with Level~A variation in $T_{H_z\to z}$.
      No redshift model induces a Level~B change.
  \end{enumerate}
\end{theorem}

\begin{proof}
  \emph{(i)}~All $(m_1,q)$-parameterized models share the same edges
  $(H_m,M)$ and $(H_q,M)$ and differ only in the kernel
  $k_M$ of the mass vertex.  For a joint $p(m_1,m_2\mid H)$, the map $(m_1,q)\mapsto(m_1,qm_1)$ is a measurable bijection from $\Omega_M=[m_{\rm lo},m_{\rm hi}]\times[0,1]$ onto $\{(m_1,m_2):m_{\rm lo}\leq m_1\leq m_{\rm hi},\ 0\leq m_2\leq m_1\}$, with measurable inverse $(m_1,m_2)\mapsto(m_1,m_2/m_1)$, which is well defined because $m_1\geq m_{\rm lo}>0$ by (S2) (at $m_1=0$ every $q$ would be mapped to $(0,0)$); the constraints $q\leq1$ and $q\geq m_{\min}/m_1$ become $m_2\leq m_1$ and $m_2\geq m_{\min}$, densities transform with the Jacobian $m_1>0$, and the identity map of the remaining vertices completes the isomorphism required by Definition~\ref{def:levels}.  Such
  differences are Level~A.  For the pairing models, the implemented density is $2\,p_1(m_1\mid H)\,p_2(m_2\mid H)\,\bone_{\{m_1\geq m_2\}}$ with one-dimensional densities $p_1,p_2$ on $[m_{\min},m_{\max}]$.  Its support $\{m_{\min}\leq m_2\leq m_1\}$ is not a product set, so $m_1$ and $m_2$ are not conditionally independent given $H$, and the model is a joint kernel on the mass vertex.  The factor $2$ normalizes it exactly when $p_1=p_2$; otherwise it differs from the normalized truncated product by a $\Lambda$-dependent constant, which cancels in the selection-conditioned density $p_{\rm sel}$ of Definition~\ref{def:selection} because $p(d\mid\Lambda)$ and $\beta(\Lambda)$ scale together, so the induced $p_{\rm sel}$ is that of the normalized kernel.

  \emph{(ii)}~A product kernel corresponds to two vertices $m_1,m_2$, each with state space $[m_{\rm lo},m_{\rm hi}]$, with hyperparameter parents and no edge between them.  An untruncated product places positive probability on $\{m_2>m_1\}$, i.e.\ on $q>1$, which lies outside $\Omega_M=[m_{\rm lo},m_{\rm hi}]\times[0,1]$, so the two vertices cannot be grouped into the mass vertex of $G_{\rm phys}$; grouping them (Definition~\ref{def:refine}(c)) instead produces a vertex with state space $[m_{\rm lo},m_{\rm hi}]^2$.  This DAG has one more latent vertex than $G_{\rm phys}$ and so is not isomorphic to it; it also asserts $m_1\perp m_2\mid H$ by d-separation, which a general joint kernel on the grouped vertex with state space $[m_{\rm lo},m_{\rm hi}]^2$ does not, so by Theorem~\ref{thm:algebra}(iii) its model class is strictly smaller than that of the grouped graph.  A coarse mass vertex followed by a fixed completion kernel adds a latent vertex on the path from $H_m$ to $d$, so the DAG is again not isomorphic to $G_{\rm phys}$.

  \emph{(iii),(iv)}~Product spin-magnitude kernels and kernels for the pair of tilts are kernels of the three spin vertices $\chi_1$, $\chi_2$, $\theta$ of $G_{\rm phys}$; a product of identical one-dimensional tilt densities is a particular kernel on $\theta$.  A non-factorizing joint magnitude kernel requires grouping $\chi_1$ and $\chi_2$ or an edge between them, so the DAG changes.  Effective-spin models defining
  $p(\chi_{\rm eff}\mid H_{\rm spin})$ or
  $p(\chi_{\rm eff},\chi_p\mid H_{\rm spin})$ place the coarse vertex $s$ on every path from $H_{\rm spin}$ to the data.  The effective-spin map
  $\chi_{\rm eff}=(m_1\chi_1\cos\theta_1+m_2\chi_2\cos\theta_2)/
  (m_1+m_2)$, with $m_2=qm_1$, is a deterministic function of the physical spins and the masses;
  treating $\chi_{\rm eff}$ as a primitive latent variable while the data kernel $p(d\mid\Theta)$ still requires the physical spins
  therefore adds a vertex that $G_{\rm phys}$ lacks, with a fixed kernel from $(s,M)$ to the physical spin coordinates, a Level~B change.

  \emph{(v)}~All redshift models share the edge $(H_z,z)$ and vary
  only the kernel $k_z$.  No vertex or edge is added or removed;
  all differences are Level~A.
\end{proof}

The Level-B differences of (ii) and (iv) are of different kinds.  The coarse mass vertex $s$ of (ii) has the single child $M$, and the composite $T_{s\to M}\circ T_{H_m\to s}$ is a Markov operator from $\Omega_{H_m}$ to $\Omega_M$, i.e.\ a kernel of the mass vertex of $G_{\rm phys}$ (for a primary-mass density, with transition density $p(m_1\mid H_m)\,p_{\rm fix}(q\mid m_1)$); likewise, grouping the two vertices of an untruncated product gives the product kernel on a mass vertex with state space $[m_{\rm lo},m_{\rm hi}]^2$ (Definition~\ref{def:refine}(c)), which is the mass vertex of $G_{\rm phys}$ in the coordinates $(m_1,m_2)$ except that its state space also contains the region $m_2>m_1$ charged by the untruncated product.  The joint laws of the remaining variables generated by the coarse-mass models therefore lie in $\mathfrak{P}(G_{\rm phys})$, and those generated by the untruncated product models lie in the model class of the graph $G_{\rm phys}$ with this enlarged mass state space; in both cases the Level-B difference records the latent variables through which the hyperparameters act, i.e.\ a restricted family of kernels on the mass vertex.  In (iv), by contrast, eliminating $s$ leaves the physical-spin vertex with the parents $H_{\rm spin}$ and $M$: the masses and spins are then dependent given $H$, which no model on $G_{\rm phys}$ allows.  Figure~\ref{fig:level_ab} shows the graphs of (ii) and (iv) next to $G_{\rm phys}$.

Because every model in this classification shares the observation layer, Bayes factors between any two of them are well defined, and by Theorem~\ref{thm:main}(iv) comparing them amounts to comparing the images $\Psi(\Omega_{H_\iota})$ of their hyperparameter spaces under the joint spectral embedding.  In Table~\ref{tab:operators_summary}, we summarize the principal theorems and their physical interpretations.  In Table~\ref{tab:gwpopulation_dag_classification}, we summarize the correspondence between the DAG classes and BBH astrophysical population models.

\begin{table*}[th!]
\centering
\caption{A summary of the principal results of the operator-graph framework and their physical interpretation.}
\setlength{\tabcolsep}{10pt}
\renewcommand{\arraystretch}{1.4}
\label{tab:theorems}
\begin{tabular}{p{0.45\textwidth}|p{0.45\textwidth}}
\hline\hline
\textbf{Mathematical Statement} & \textbf{Physical Interpretation}\\
\hline
Proposition~\ref{prop:factor}: $\rho_V=E_{v_n}\cdots E_{v_{n_R+1}}\rho_R$, density $\prod_v p(v\mid\Pa(v))$
& The joint law of a population model is generated from the hyperparameter prior by extension operators, one per vertex.\\[6pt]
\hline
Theorem~\ref{thm:marg}: $p(X\mid H)\,\mu_X=T_{\Theta\to X}T_{H\to\Theta}\,\delta_{x_H}$
& Hierarchical marginalization over latent source parameters is a composition of Markov operators applied to the Dirac input.\\[6pt]
\hline
Proposition~\ref{prop:opinfer}: under (V), posterior density $\mathbb{L}_N/\mathcal{Z}_N$ constant on observational equivalence classes
& At fixed DAG, population inference identifies the operators only up to observational equivalence.\\[6pt]
\hline
Theorem~\ref{thm:algebra}: $\rho_V=a_G\,\rho_R$, $a_G\in\Ac(\Tc_G)$
& Every joint law with a density, the given root marginals, and the directed local Markov property of the DAG is the image of the root prior under a Markov arrow of the operator algebra.\\[6pt]
\hline
Theorem~\ref{thm:kernel}: $\Lc_G^{-1}=\sum_{j=0}^{\ell}W^j$, $(\Lc_G^{-1})_{vu}=T_\gamma$
& On single-parent graphs (forests), such as the grouped chain $H\to\Theta\to X$, the operator-valued path sum is the Green's operator of the operator Laplacian; marginals solve $\Lc_G f=s$ with the prior as source.\\[6pt]
\hline
Theorem~\ref{thm:coarsegrain}: $\Ac(\Tc)\subseteq e\,\Ac(\Tc^+)\,e$
& \texttt{gwpopulation}-type kernels arise from synthesis models by eliminating per-event microphysics; the effective operators live in a corner of the synthesis algebra.\\[6pt]
\hline
Theorem~\ref{thm:main}: bijection $\Phi=\Psi_\#$
& Under (A1)--(A2), BBH population inference admits an exact spectral representation: the posterior factors through the spectral embedding, observational equivalence equals equality of spectral coordinates, and $\sum_{k\ge2}\sigma_k^2$ is the $\chi^2$-information.\\[6pt]
\hline
Theorem~\ref{thm:gausseigen}: $\Psi_2(\lambda)=(w(\lambda)-\bar w)\norm{g}_{L^2(\bar p)}$
& The detected Gaussian mass fraction is an affine function of the second spectral coordinate; $\sigma_2^2$ measures how well the data separate the two mass components.\\
\hline\hline
\end{tabular}
\label{tab:operators_summary}
\end{table*}

\begin{table*}[th!]
\centering
\caption{Structural classification of total BBH population models constructed from \texttt{gwpopulation} submodels (Theorem~\ref{thm:classify}).  All classes share the hyperparameter--latent--data structure $H\to\Theta\to X$ and the observation layer $X=\{d,I_{\rm det}\}$.  Level~A differences are changes of kernels on isomorphic DAGs (including changes of coordinates on a vertex); Level~B differences are changes of the DAG, i.e.\ of the conditional-independence structure or of the latent variables through which the hyperparameters act.  The tilt vertex $\theta$ takes values $(c_1,c_2)=(\cos\theta_1,\cos\theta_2)$, and $s$ denotes a coarse latent vertex followed by a fixed (hyperparameter-independent) completion kernel.}
\begin{tabular}{>{\raggedright\arraybackslash}p{3.5cm}||>{\raggedright\arraybackslash}p{4.5cm}|>{\raggedright\arraybackslash}p{3.5cm}|>{\raggedright\arraybackslash}p{5.5cm}}

DAG Class &
Latent Vertices &
Submodel Types &
Astrophysical Interpretation and Operator Structure \\
\hline
\hline

Canonical physical BBH DAG $G_{\rm phys}$ (Theorem~\ref{thm:classify}(i), (iii), (v)) &
$\{M=(m_1,q),\chi_1,\chi_2,\theta,z\}$ &
Joint primary--mass-ratio models (including the smoothed models) and joint primary--secondary models (including the pairing models truncated to $m_1\geq m_2$); component-spin models with a product of spin-magnitude kernels and a kernel for the pair of tilts; all redshift models &
Explicit modeling of the joint component-mass distribution, the individual spin magnitudes, the pair of tilts, and redshift.  Differences between total models are Level~A: changes of the vertex kernels (and of coordinates on the mass vertex) on a fixed DAG. \\
\hline

Product-pairing mass DAG (Theorem~\ref{thm:classify}(ii)) &
$\{m_1,m_2,\chi_1,\chi_2,\theta,z\}$ with $m_1\perp m_2\mid H$, each mass vertex with state space $[m_{\rm lo},m_{\rm hi}]$ &
Mass models with an untruncated product kernel $p(m_1\mid H)\,p(m_2\mid H)$ (no instance among the \texttt{gwpopulation} pairing models) &
The component masses are separate vertices without an edge, asserting conditional independence of $m_1$ and $m_2$.  The untruncated product charges $\{m_2>m_1\}$, so grouping the two vertices gives a mass vertex with state space $[m_{\rm lo},m_{\rm hi}]^2$ rather than $\Omega_M$; a Level~B difference that restricts the model class. \\
\hline

Coarse-mass DAG (Theorem~\ref{thm:classify}(ii)) &
$\{s,M,\chi_1,\chi_2,\theta,z\}$ with a fixed kernel $s\to M$ &
One-dimensional mass densities used on their own &
The hyperparameters act only through one mass coordinate; the remaining mass coordinate follows a fixed completion kernel.  A Level~B change of the latent layer; eliminating $s$ returns a kernel on the mass vertex of $G_{\rm phys}$. \\
\hline

Effective-spin DAG (Theorem~\ref{thm:classify}(iv)) &
$\{M,s,(\chi_1,\chi_2,\theta),z\}$ with $s=\chi_{\rm eff}$ or $s=(\chi_{\rm eff},\chi_p)$ and a fixed kernel from $(s,M)$ to the grouped physical-spin vertex &
Gaussian $\chi_{\rm eff}$ and $(\chi_{\rm eff},\chi_p)$ spin models &
The spin hyperparameters act only through effective spin combinations; the physical spin coordinates follow a fixed completion kernel that depends on the masses.  A Level~B change of the latent layer, which makes the masses and spins dependent given $H$. \\
\hline

Hybrid reduced DAGs &
Combinations of the coarse-mass and effective-spin vertices &
Combinations of one-dimensional mass densities and effective-spin models &
Further coarse graining of the hyperparameter dependence; additional Level~B classes corresponding to simplified astrophysical hypotheses. \\

\end{tabular}
\label{tab:gwpopulation_dag_classification}
\end{table*}

\subsection{Classification of Population Synthesis Models}

The classification of Theorem~\ref{thm:classify} was stated for the \texttt{gwpopulation} phenomenological submodels, but the underlying operator-graph machinery (i.e., refinement and latent-variable elimination in Definition~\ref{def:refine}, the corner-algebra statement of Theorem~\ref{thm:coarsegrain}, and the spectral decomposition of Section~\ref{Sec:equiv}) was built for arbitrary DAGs. Here, we use this generality to sketch three further applications, each of which recasts an existing or emerging line of BBH population work within the framework already developed without requiring new formalism.

Population-synthesis codes (e.g.\ \textsc{COMPAS}, \textsc{COSMIC},
\textsc{StarTrack}) generate $\Theta$ as the output of a long chain of intermediate
astrophysical stages (zero-age main-sequence binary parameters,
stable mass transfer and common-envelope evolution, supernova natal
kicks, and orbital circularization/hardening up to merger), each
governed by its own sub-model, instead of specifying $p(\Theta\mid H)$ directly.  The variables of this chain are of two
kinds: \emph{per-event} variables $\Xi$ (initial binary parameters,
realized natal kicks, progenitor metallicity), which are latent
vertices, and \emph{global} microphysical parameters (initial mass function slope, mass-transfer
efficiency, common-envelope efficiency $\alpha_{\rm CE}$, kick-velocity
dispersion $\sigma_{\rm kick}$, metallicity-dependent wind prescriptions,
etc.), which are hyperparameters.  In the language of Definition~\ref{def:refine}, with respect to the per-event variables this is exactly
a refinement $G_{\rm synth}$ of a graph with latent layer $\Theta$, as in
Theorem~\ref{thm:coarsegrain}, whenever $\Xi$ satisfies the elimination condition (E) of Definition~\ref{def:refine}(a): the dependence of $\Theta$ on the hyperparameters is replaced by a connected sub-DAG of physical-process
vertices,
\[
  H \;\longrightarrow\;
  \bigl(\Xi_{\rm ZAMS}\to \Xi_{\rm MT}\to\Xi_{\rm CE}
  \to\Xi_{\rm kick}\to\cdots\to M\bigr),
\]
with a Markov operator attached to every stage
of stellar/binary evolution (e.g.\ the mapping from a pre-common-envelope
binary to a post-common-envelope binary at given $\alpha_{\rm CE}$),
and the composition of all such operators along the synthesis
chain reproducing, by the Chapman--Kolmogorov equation~\eqref{eq:CK}, the effective population kernel $p_{\rm eff}(\Theta\mid H)$ of Eq.~\eqref{eq:quotient_op}.
Three practical consequences follow directly from results already
established:
\begin{itemize}
  \item \emph{Model comparison across synthesis codes is Level~B by
  construction.} Two population-synthesis codes that disagree on
  \emph{which} physical processes are resolved as distinct vertices
  (e.g.\ one code resolving natal kick magnitude and direction
  separately, another collapsing them into a single effective kick
  parameter) instantiate different refinements $G_{\rm synth}$ and
  $G'_{\rm synth}$ of the \emph{same} eliminated graph $G$. Their
  disagreement therefore includes a Level~B structural difference internally,
  in addition to any difference in fitted parameter values,
  as in Theorem~\ref{thm:classify}(ii),(iv).  If both satisfy the elimination condition with the same outside child, their effective operator graphs live on the \emph{same} eliminated graph $G$, each in a corner of its own synthesis algebra (Theorem~\ref{thm:coarsegrain}(ii)),
  so the two codes can still be compared fairly at the \texttt{gwpopulation} (eliminated) level, where they differ only at Level~A, even though their internal DAGs differ.  Their global parameters remain hyperparameters of different hyperparameter spaces, and by Theorem~\ref{thm:main}(iv) the two codes are compared through the images of these spaces under the joint spectral embedding.

  \item \emph{Elimination is lossy in a precise, quantifiable
  sense.} By Theorem~\ref{thm:coarsegrain}, the eliminated model retains the per-event microphysics only through the effective kernel \eqref{eq:quotient_cpd}. Any astrophysical
  question that can be phrased purely in terms of $\Xi$-internal
  operators (e.g.\ ``what fraction of binaries survive common-envelope
  evolution at fixed initial separation'') is therefore \emph{invisible} to inference
  performed at the eliminated level alone, except through its effect on the effective kernel: two microphysical settings are indistinguishable from data at the eliminated level if and only if they induce the same selection-conditioned likelihood, i.e.\ by Theorem~\ref{thm:main}(i), if and only if they have the same spectral coordinates.  This provides an
  operator-algebraic statement of the well-known degeneracy between
  synthesis-model microphysics and the observationally accessible
  macroscopic mass/spin/redshift distributions.  When per-event variables such as metallicity influence several sectors, the faithful eliminated model has latent--latent dependence (Remark~\ref{rem:coarsegrain}(c)).
  \item \emph{Hybrid inference is a partial refinement.} Approaches
  that fit a subset of synthesis parameters directly to LIGO data
  (e.g.\ constraining $\alpha_{\rm CE}$ or $\sigma_{\rm kick}$ jointly
  with $H$) correspond to a DAG intermediate between $G_{\rm synth}$
  and $G$: refine $G$ only along the specific
  sub-chain associated with the parameter(s) of interest, adding these global parameters to the hyperparameters of $G$, and eliminate
  the per-event variables of the rest of the chain. This is, again, an instance of
  Definition~\ref{def:refine} and Theorem~\ref{thm:coarsegrain}, not a new
  construction.
\end{itemize}

An active line of research seeks to determine the fractional contribution of each
astrophysical formation channel (isolated common-envelope binary
evolution, chemically homogeneous evolution, dynamical assembly in
globular or nuclear star clusters, hierarchical mergers in AGN disks,
etc.) to the observed BBH population \cite{2022LRR....25....1M,2022PhR...955....1M}, typically by fitting a mixture of channel models with free mixing or branching fractions to GW observations \cite{2017MNRAS.471.2801S,2021ApJ...910..152Z,2023ApJ...955..127C}. In the operator-graph picture,
each channel $a\in\{1,\ldots,C\}$ is itself a population-synthesis (or
dynamical-formation) DAG $G_{\rm synth}^{(a)}$ in the sense of the
previous paragraph, inducing its own effective forward operator
$T^{(a)}_{H_a\to\Theta}$ via
Eq.~\eqref{eq:quotient_op}. The observed population is then generated
by introducing a single new per-event discrete latent vertex $\mathrm{ch}$, the channel label, with values $a\in\{1,\ldots,C\}$ and kernel
$p(\mathrm{ch}=a\mid f_1,\ldots,f_C)=f_a$ (the channel fractions,
$\sum_a f_a=1$), placed as a common parent of $\Theta$ alongside $H$:
\begin{equation}
  p(\Theta\mid H_1,\ldots,H_C,f)
  = \sum_{a=1}^C f_a\, p^{(a)}(\Theta\mid H_a),
  \label{eq:channel_mix}
\end{equation}
which generalizes the two-component mass mixture of
Eq.~\eqref{eq:mass_mix} from a two-component mixture with a rank-two forward operator
to a $C$-channel mixture. Eliminating the channel vertex (which satisfies the elimination condition, with outside child $\Theta$) gives
Eq.~\eqref{eq:channel_mix}, and at the operator level the latent layer operator acts on Dirac inputs as a
convex combination of the per-channel operators,
\begin{equation}
  T_{H\to\Theta}\,\delta_{(H_1,\ldots,H_C,f)}
  = \sum_{a=1}^C f_a\, T^{(a)}_{H_a\to\Theta}\,\delta_{H_a};
  \label{eq:channel_op_mix}
\end{equation}
at fixed $f$ this is a convex combination of the Markov operators $T^{(a)}_{H_a\to\Theta}$, each composed with the marginalization onto $\Omega_{H_a}$ so that all have the common domain $\Meas(\Omega_{H_1}\times\cdots\times\Omega_{H_C})$ and codomain $\Meas(\Omega_\Theta)$, and hence again a Markov operator (Remark~\ref{rem:algebra}(b)). Theorem~\ref{thm:gausseigen} is then the
$C=2$ special case of a general statement (Corollary~\ref{cor:channels}): writing the selected data density of each channel as a fixed ``channel template''
$\tilde\psi_a$ (analogous to $\tilde\psi_{\rm PL},\tilde\psi_G$), the selection-conditioned likelihood of the observed
population is a point on the $(C-1)$-simplex spanned by
$\{\tilde\psi_a\}_{a=1}^C$ with barycentric coordinates given by the detected fractions $w_a(f)$; by
Theorem~\ref{thm:main}(ii), the hierarchical likelihood for
$\{f_a\}$ (at fixed per-channel hyperparameters $H_a$) is a function
solely of these simplex coordinates, so \emph{inferring channel
fractions has an exact spectral representation on the mixture operator}
\eqref{eq:channel_op_mix} in the sense of
Theorem~\ref{thm:main}: the forward operator has rank at most $C$, and the fractions are identifiable if and only if the channel templates are linearly independent. This has two immediate consequences: (a) it
makes explicit that channel fractions and per-channel hyperparameters
$H_a$ are only jointly identifiable up to observational equivalence (Proposition~\ref{prop:opinfer}), which is consistent with the expected
degeneracy between, e.g., a subdominant dynamical channel and a broad
tail of the isolated-channel spin distribution, and (b) it shows
that adding or removing a candidate formation channel is a Level~B
operation (it changes the state space of the channel vertex $\mathrm{ch}$ and adds or removes a vertex $H_a$ with its associated kernel),
so that channel-count model selection (``how many channels does the
data support?'') is, in the language of Theorem~\ref{thm:main}(iv),
a comparison across the model index $\iota$, not a Level~A refit of a single
model.  These consequences are consistent with existing hierarchical analyses of formation-channel fractions.  Zevin et al.\ \cite{2021ApJ...910..152Z} find significant differences between the branching fractions of the underlying and detectable populations, which in our notation is the difference between the channel fractions $f$ and the detected fractions $w(f)$ set by the per-channel detection probabilities $\beta_a$ (Corollary~\ref{cor:channels}).  They and Cheng et al.\ \cite{2023ApJ...955..127C} also show that the inferred branching fractions are biased when contributing channels are omitted from the analysis, which in our language is a Level~B misspecification of the channel vertex $\mathrm{ch}$.


A complementary approach uses supervised
machine-learning classifiers, trained on population-synthesis
catalogs, to assign individual observed events (or samples from their
posteriors) a probability of originating from each formation channel.
For example, the random-forest classification
approach of \citep{2025PhRvD.112j3038S} learns a map from
event-level observables (masses and spins) to channel
membership directly from population-model training sets, including isolated-binary and dynamical-cluster channels.
In the operator-graph language, such a classifier is a learned
approximation to the \emph{Bayes-optimal channel-posterior operator}
$T_{\Theta\to\mathrm{ch}}$, the reverse-direction Markov
operator satisfying $p(\mathrm{ch}=a\mid\Theta)\propto f_a\,p^{(a)}(\Theta\mid
H_a)$ by Bayes' theorem applied to the mixture of Eq.~\eqref{eq:channel_mix},
i.e., the adjoint, in the sense of Definition~\ref{def:K} with the channel label $\mathrm{ch}$ in the role of $\Lambda$ (prior $f$) and $\Theta$ in the role of $X$, of the generative operator from $\mathrm{ch}$ to $\Theta$ with kernel $p^{(a)}(\Theta\mid H_a)$, computed on a fixed
training population rather than analytically. This is
analogous to a neural-network surrogate for the detection probability
$p_{\rm det}(\Theta)$ (Remark~\ref{rem:pdet_approx}): both are instances of replacing an
analytically intractable or high-dimensional Markov kernel by a
learned finite-parameter approximation, in the sense of
Remark~\ref{rem:continuous_vs_discrete}, while leaving the DAG structure
and the surrounding operator-algebraic structure unchanged. Two
consequences follow: first, per-event channel probabilities produced
by such a classifier can be consistently propagated into the
hierarchical mixture inference of Eq.~\eqref{eq:channel_op_mix} as an
empirical estimate of $T_{\Theta\to\mathrm{ch}}$, provided the classifier is
calibrated against the same per-channel operators $T^{(a)}_{H_a\to
\Theta}$ used in the generative direction, which provides an internal consistency
check that can be made precise and tested within the operator-graph formalism;
second, because $T_{\Theta\to\mathrm{ch}}$ and $T^{(a)}_{H_a\to\Theta}$ are
related by Bayes' rule at fixed training population, discrepancies
between classifier-based channel assignments and mixture-fit channel
fractions $f_a$ are themselves diagnostic of model misspecification in
the underlying synthesis DAGs $G_{\rm synth}^{(a)}$, rather than of the
classifier alone.


\section{Conclusions \& Discussion}
\label{Sec:Conclusions}

In this paper, we have shown that a BBH population model, written as a Bayesian network, carries a canonical operator-theoretic structure, and that hierarchical Bayesian inference of the population admits an exact spectral representation in terms of it.  Every CPD is promoted to a bounded Markov operator on a space of measures, and the joint distribution of the network is the image of the root prior under a product of extension operators (Proposition~\ref{prop:factor}, Theorem~\ref{thm:algebra}).  Marginalization over the latent source parameters is a composition of Markov operators (Theorem~\ref{thm:marg}), and on single-parent graphs the operator-valued path sum is exactly the inverse of an operator Laplacian (Theorem~\ref{thm:kernel}).  Selection effects enter through a data and detection layer that reproduces the standard selection-corrected hierarchical likelihood exactly (Proposition~\ref{prop:orthodox}), and coarse graining of population-synthesis models is latent-variable elimination, realized in a corner of the operator algebra (Theorem~\ref{thm:coarsegrain}).  With respect to the Hilbert spaces defined by the prior and the prior predictive distribution, the forward operator of the selection-conditioned likelihood has a canonical singular value decomposition: the posterior factors through the resulting spectral embedding, the explicit map $\Phi=\Psi_\#$ is a bijection that maps the Bayesian posterior to the spectral posterior, observational equivalence coincides with equality of spectral coordinates, and the singular values measure the $\chi^2$-information carried by the data (Theorem~\ref{thm:main}).  For mixture models, including the two-component mass model and formation-channel mixtures, this spectral structure is completely explicit: the forward operator has finite rank, and the spectral coordinates are affine functions of the detected mixing fractions (Theorem~\ref{thm:gausseigen}, Corollary~\ref{cor:channels}).  Differences between population models separate into kernel changes on a fixed graph (Level~A) and changes of graph structure (Level~B), which gives a structural classification of the \texttt{gwpopulation} library (Theorem~\ref{thm:classify}).

These results provide a new way to do BBH population inference, and they open a new direction in the mathematics of Bayesian networks.  The spectral representation is exact: it changes neither the probability model nor the information content of the data, but it identifies the canonical observables of a population model, quantifies how many independent population directions a catalog can constrain, and gives a common geometric space in which population models with different graph structures can be compared.  Numerical applications to synthetic and observed LIGO catalogs---including the computation of the spectral data of \texttt{gwpopulation} models and the verification of assumptions (A1)--(A2) for them---are the subject of a companion paper.

%


Directed acyclic graphs appear elsewhere in the GW literature, but in a role distinct from the one we develop. It is useful to separate the prior works into two groups.
A first group uses the language and diagrammatic conventions of directed graphs --- causal diagrams, Bayesian-network node-and-arrow figures --- as an expository or causal-inference tool laid over an otherwise standard hierarchical Bayesian calculation. Moore \& Gerosa \cite{2021PhRvD.104h3008M} draw probabilistic graphical models of single-event, population, population-informed, and full hierarchical analyses to show how these analyses are related; Farah \cite{farah2025icerm}
presents the standard hierarchical Bayesian population-inference calculation in a tutorial, with a Bayesian-network diagram, and the factorization of the joint distribution that it implies, aimed at making the conditional-independence structure of the calculation legible to non-experts. In each of these cases the directed graph functions as \emph{visual terminology}: it either encodes causal assumptions distinct from the conditional-independence content of a Bayesian network in the technical sense used throughout this paper, or it depicts, without further mathematical development, a hierarchical calculation that is otherwise carried out exactly as in the orthodox formalism \cite{2019MNRAS.486.1086M}. None of these examples treated the graph itself as the vessel for computation or inference.

A second category of prior work uses ``DAG'' in its software-engineering sense: a directed acyclic graph of computational jobs and their dependencies, orchestrated by workflow-management software; for instance, Ref.~\cite{Brown2005} abstracts a compact-binary search pipeline into a DAG whose vertices are the analysis programs. This is common in large-scale GW computing infrastructure, where the vertices are software tasks
and the edges are data dependencies between pipeline stages, rather than conditional probability statements between physical random variables.

The closest precedent is the work of Essick \& Fishbach \cite{essick2024}, who use DAGs in the Bayesian-network sense of this paper, as encodings of the conditional (in)dependences between population parameters, single-event parameters, data, and detection in the process that generates a catalog. They identify a failure mode that can be cleanly interpreted in the framework developed here, even though their given diagnosis is not phrased in terms of Markov operators or operator algebras. They show that several approximations in the literature, including fitting the ``detected distribution'' of source parameters and dividing out selection effects afterwards, implicitly assume that detectability is independent of the observed data given the true source parameters. The corresponding graph, in which the detection indicator is a child of the source parameters rather than of the data, is what they term an `unphysical DAG': it is incompatible with any physical detection process, and it biases the resulting population estimate, for instance of the redshift evolution of the merger rate. In our terminology (Section~\ref{Sec:edge_cpd_consistency}), this is a failure of both directions of the consistency requirement between a graph's edge set and the factorization of the CPDs it purports to represent.  It fails \emph{Case 1}: a set of edges $\Pa(v)\to v$ asserts, by Proposition~\ref{prop:factor}, a specific conditional-independence structure, and that assertion is simply false if the CPD actually used to generate or filter the data does not factorize accordingly. Here the unphysical DAG asserts $I_{\rm det}\perp d\mid\Theta$, whereas the detection kernel \eqref{eq:det_pipeline} actually implemented by a search depends on the data $d$.  It also fails \emph{Case 2}, because it compresses the detection mechanism $\Theta\to d\to I_{\rm det}$ into the single edge $\Theta\to I_{\rm det}$ with the marginal kernel $p_{\rm det}(\Theta)$, which preserves the law of $I_{\rm det}$ given $\Theta$ but not the joint law of $(d,I_{\rm det})$.  Their physical DAG is the detection layer $\Theta\to d\to I_{\rm det}$ of our canonical DAG $G_{\rm phys}$ (Remark~\ref{rem:detection_child}). The operator-graph framework does not, by itself, prevent a practitioner from writing inconsistent simulation and inference code, as no formalism can guarantee correct implementation, but it does provide a precise criterion for when such an inconsistency has occurred: an unphysical DAG, in our language, is a model for which the edge set $E$ and the CPD $k_v$ actually implemented at each vertex fail the joint consistency requirement of Section~\ref{Sec:edge_cpd_consistency}, so that the implemented kernels do not generate a joint law in the model class $\mathfrak{P}(G)$ of the graph (Theorem~\ref{thm:algebra}). Every vertex family of the canonical DAG $G_{\rm phys}$---most notably the mass vertex $M=(m_1,q)$, the tilt vertex $\theta$ with values $c=(c_1,c_2)$, and the detection layer $\Theta\to d\to I_{\rm det}$---was chosen by explicitly checking this consistency criterion in advance, rather than after the fact. In this sense, the present framework is best understood not as a competitor to the diagnostic offered by Essick \& Fishbach but as a formalization of it: an unphysical DAG is a proposed operator graph $\Tc_G$ whose implemented kernels do not generate a law in $\mathfrak{P}(G)$, and Section~\ref{Sec:edge_cpd_consistency} can be read as a general-purpose procedure for detecting this failure before it propagates into a population estimate. We were unaware of the references to DAGs in Ref.~\cite{essick2024} until after we had abandoned the numerical tabular CPD approaches for inference, and long after we had independently identified the precise formulation of the Bayesian network--BBH population correspondence. While the correspondence is intuitive, and Ref.~\cite{essick2024} uses it to analyze the detection layer, to our knowledge our work is the first to develop it for the full population model into an operator-theoretic framework for inference.

Essick et al.\ \cite{2025PhRvD.112j2001E} present a directed graph (their Fig.~1), following Ref.~\cite{essick2024}, relating the variables of the detection process for each event: the single-event parameters, the detector responses, the noise and data in each interferometer, the search statistics and signal reconstructions, and the detection indicator. Although used there to specify the hierarchical model behind the sensitivity estimates of the LIGO-Virgo-KAGRA injection campaigns rather than as an operator-theoretic object, their graph is a more detailed realization of the detection sub-DAG $\Theta\to d\to I_{\rm det}$ introduced abstractly in Section~\ref{Sec:detectionnode} and used there to derive the selection kernel $p_{\rm det}(\Theta)$ as a composition of Markov operators (Eq.~\eqref{eq:pdet_path}). Incorporating such a realistic detection sub-DAG directly into the observation layer $\Theta\to d\to I_{\rm det}$ of our canonical DAG $G_{\rm phys}$, rather than the semi-analytic or neural-surrogate approximations $p_{\rm det}(m_1,q,z)$ of Remark~\ref{rem:pdet_approx}, is a natural and promising direction for future study.

In the present work, we develop a new data analysis framework based on graph-theoretic and operator-theoretic proofs for BBH population analysis. This treats the graph as the carrier for the inference itself by leveraging the spectral properties of its operators, rather than using DAGs as a visualization, diagnostic, or workflow tool. Furthermore, since the construction is formulated for an arbitrary DAG, a similar analysis can be performed for binary neutron star and neutron star--black hole populations, in which the neutron-star equation of state enters as a hyperparameter shared by all events. 
The observed layer can also be extended with electromagnetic (EM) data and EM detection indicators (e.g., for kilonovae and gamma-ray bursts), so that the selection function of a joint GW--EM catalog is again obtained, as in Eq.~\eqref{eq:beta_path}, by applying a Markov arrow of the operator algebra to $\delta_\Lambda$ and evaluating the result on the detection outcome that defines the catalog. We expect this to be important for multi-messenger population analyses with CE and ET. 
More generally, we contend that graph-theoretic tools can revolutionize astrophysical data science applications, especially in the context of the future of big data and multi-messenger astronomy. Graphs can be competitive computational and theoretical structures, and have become foundational instruments in scientific fields where complex models with thousands of free parameters and complicated dependencies are accurately represented.

\acknowledgements
N.S. and S.S.H. are supported by the Natural Sciences and Engineering Research Council of Canada (NSERC) through the Canada Research Chairs and Discovery Grants programs. 
M.M.F. acknowledges the support of the Natural Sciences and Engineering Research Council of Canada (NSERC) [funding reference numbers DGECR-2023-00131, RGPIN-2023-04722] and the University of Manitoba (research start-up funds). P.M.C.B. was supported by the USRA of the University of Manitoba. 

\section*{AI Use Disclosure}
Claude (Anthropic; Sonnet 5 and Opus 5.5) and ChatGPT (OpenAI; GPT-4 and GPT-5) assisted with developing the mathematical framework and proofs, revising the text, and writing the code for Figs.~\ref{fig:level_ab}--\ref{fig:spectral_map}.  The authors conceived the project, led the development of the mathematics, directed all AI-assisted work, and verified every AI-generated output.

\appendix
\section{Table of Notation}
\label{App:notation}

Table~\ref{tab:notation} collects the notation used in this paper.  The symbols are grouped by the part of the paper in which they are introduced, and each entry gives the place where the symbol is defined.  A few letters carry more than one meaning; these are collected in the last group of the table, together with the context that fixes the meaning in each case.

\onecolumngrid
\begingroup
\small
\renewcommand{\arraystretch}{1.15}
\begin{longtable}{>{\raggedright\arraybackslash}p{0.22\textwidth}>{\raggedright\arraybackslash}p{0.55\textwidth}>{\raggedright\arraybackslash}p{0.17\textwidth}}
\caption{Notation used in this paper.  The third column gives the place of definition.}
\label{tab:notation}\\
\hline\hline
Symbol & Meaning & Defined in \\
\hline
\endfirsthead
\multicolumn{3}{l}{\emph{Table~\ref{tab:notation} (continued).}}\\
\hline\hline
Symbol & Meaning & Defined in \\
\hline
\endhead
\hline
\endfoot
\hline\hline
\endlastfoot
\multicolumn{3}{l}{\emph{Measure spaces, kernels, and operators}}\\
\hline
$v$, $x_v$; $x_A$, $\Omega_A$, $\mu_A$ & a vertex of a DAG and a value of its random variable; for a set of vertices $A$, the tuple $(x_v)_{v\in A}$, the product space $\prod_{v\in A}\Omega_v$, and the product measure $\bigotimes_{v\in A}\mu_v$ & Sec.~\ref{Sec:preliminaries} \\
$\Omega_v$, $\mathcal{F}_v$, $\mu_v$ & state space of $v$ (a standard Borel space), its Borel $\sigma$-algebra, and its $\sigma$-finite reference measure (Lebesgue measure for continuous variables, counting measure for discrete ones) & Def.~\ref{def:standing} \\
(S1)--(S5) & standing assumptions on state spaces, reference measures, the data space, and the hyperparameter space & Def.~\ref{def:standing} \\
$p(v\mid\Pa(v))$ & shorthand for the CPD of $v$, i.e.\ the transition density $k_v(x_{\Pa(v)},x_v)$; $p(v\mid\emptyset):=p(v)$ & Sec.~\ref{Sec:preliminaries}, Eq.~\eqref{eq:final_factorization} \\
$\Meas(\Omega)$, $\norm{\nu}_{\rm TV}$, $\mathcal{P}(\Omega)$ & Banach space of finite signed Borel measures on $\Omega$; total-variation norm $|\nu|(\Omega)$; Borel probability measures on $\Omega$ & Sec.~\ref{Sec:preliminaries} \\
$\Hil_v$, $\Hil_A$, $\norm{f}_1$ & the density spaces $L^1(\Omega_v,\mu_v)$ and $L^1(\Omega_A,\mu_A)$; the $L^1$ norm & Eq.~\eqref{eq:L1} \\
$K(x_A,S)$, $k(x_A,x_B)$ & Markov kernel from $\Omega_A$ to $\Omega_B$; transition density of a dominated kernel & Def.~\ref{def:kernel}, Eq.~\eqref{eq:kernel_density} \\
Markov operator & bounded linear map $\Meas(\Omega)\to\Meas(\Omega')$ that maps $\mathcal{P}(\Omega)$ into $\mathcal{P}(\Omega')$ & Def.~\ref{def:kernel} \\
$T_{A\to B}$ & push-forward operator $\Meas(\Omega_A)\to\Meas(\Omega_B)$ of a dominated kernel & Eq.~\eqref{eq:push} \\
$f_\#\nu$ & image (push-forward) of a measure $\nu$ under a measurable map $f$, i.e.\ $\nu\circ f^{-1}$ & Prop.~\ref{prop:opinfer}(iii) \\
\hline
\multicolumn{3}{l}{\emph{Graphs and operator graphs}}\\
\hline
$G=(V,E)$, $u\to v$ & finite DAG with vertex set $V$ and edge set $E$; directed edge from $u$ to $v$ & Sec.~\ref{Sec:opgraphs} \\
$\Pa(v)$, $\mathrm{Ch}(v)$, $\mathrm{An}(v)$, $\mathrm{ND}(v)$ & parents, children, ancestors, and non-descendants of $v$ (the last two exclude $v$); a subscript names the graph, as in $\Pa_{\rm phys}:=\Pa_{G_{\rm phys}}$ & Sec.~\ref{Sec:opgraphs} \\
$R$, $n_R$; $v_1,\ldots,v_n$, $V^{(j)}$ & set of roots and its size; topological ordering with the roots first, and $V^{(j)}:=\{v_1,\ldots,v_j\}$ & Sec.~\ref{Sec:opgraphs}, Def.~\ref{def:toporder} \\
$\Tc_G=(T_v)_{v\in V\setminus R}$, $\rho_R$ & operator graph on $G$; root prior, a probability measure on $\Omega_R$ & Def.~\ref{def:opgraph} \\
$K_v$, $k_v$, $T_v$ & kernel, transition density, and family operator $T_v=T_{\Pa(v)\to v}$ of a non-root vertex $v$; an edge operator $T_{u\to v}$ when $\Pa(v)=\{u\}$ & Def.~\ref{def:opgraph} \\
$E^A_v$, $\Pi_{A\to B}$ & extension operator $\Meas(\Omega_A)\to\Meas(\Omega_{A\cup\{v\}})$ ($E_v$ when $A$ is clear from the context); marginalization operator, the push-forward under the projection $\Omega_A\to\Omega_B$ & Def.~\ref{def:extension} \\
$\rho^{(j)}$, $\rho_V$, $\rho_A$ & partial joint laws, the joint law, and its marginal on $A$ & Prop.~\ref{prop:factor} \\
$x_A\perp x_B\mid x_C$ & conditional independence of $x_A$ and $x_B$ given $x_C$, read off from $G$ by d-separation; the directed local Markov property requires $x_v\perp x_{\mathrm{ND}(v)\setminus\Pa(v)}\mid x_{\Pa(v)}$ for every $v$ & Sec.~\ref{Sec:edge_cpd_consistency}, after Prop.~\ref{prop:factor} \\
$V=H\sqcup\Theta\sqcup X$; $p(\Theta\mid H)$, $p(X\mid\Theta)$ & layered graph with roots $H$, latent layer $\Theta$, and observed layer $X$ ($\sqcup$: disjoint union); layer kernels $\prod_{v\in\Theta}k_v$ and $\prod_{v\in X}k_v$, with layer operators $T_{H\to\Theta}$ and $T_{\Theta\to X}$ & Thm.~\ref{thm:marg}(ii) \\
$T_{H\to X}$, $p(X\mid H)$ & total forward operator $T_{\Theta\to X}\circ T_{H\to\Theta}$; the density of $T_{H\to X}\delta_{x_H}$ with respect to $\mu_X$ & Eqs.~\eqref{eq:full_forward}, \eqref{eq:marg} \\
$H_s$, $\Theta_s$, $S$ & hyperparameter and latent sectors, $s=1,\ldots,S$, with $T_{H\to\Theta}=\bigotimes_sT_{H_s\to\Theta_s}$ (tensor product of kernels) & Thm.~\ref{thm:marg}(iii) \\
$\mathfrak{P}(G)$ & laws on $\Omega_V$ with a density with respect to $\mu_V$ that satisfy the directed local Markov property of $G$ & before Prop.~\ref{prop:algebra_enlarge} \\
\hline
\multicolumn{3}{l}{\emph{Operator algebra, Laplacian, and elimination}}\\
\hline
$\mathcal{X}_G$, $P_A$ & $\bigoplus_{A\subseteq V}\Meas(\Omega_A)$ with the norm $\sum_A\norm{\nu_A}_{\rm TV}$, and $\Meas(\Omega_\emptyset)=\R$; projection onto the $A$-summand & Eq.~\eqref{eq:XG}, Def.~\ref{def:algebra} \\
$\Ac(\Tc_G)$, Markov arrow & operator algebra, the norm closure of the unital algebra generated by the $P_A$, $\Pi_{A\to B}$, and $E^A_v$; an element $a=P_BaP_A$ whose restriction $\Meas(\Omega_A)\to\Meas(\Omega_B)$ is a Markov operator & Def.~\ref{def:algebra} \\
$a_G$ & $E_{v_n}\cdots E_{v_{n_R+1}}$ restricted to the $R$-summand, so that $\rho_V=a_G\rho_R$ & Eq.~\eqref{eq:univ} \\
$W$, $I$, $\Lc_G$ & on $\mathcal{X}^{\rm vert}_G=\bigoplus_{v\in V}\Meas(\Omega_v)$ for a forest, in which $\mathrm{pa}(v)$ is the unique parent of $v$: operator-weighted adjacency operator; identity; operator Laplacian $\Lc_G=I-W$ & Def.~\ref{def:laplacian} \\
$T_\gamma$, $\ell$ & composition of edge operators along a directed path $\gamma$; length of the longest directed path & Thm.~\ref{thm:kernel} \\
$G_{\rm chain}$ & the chain $H\to\Theta\to X$ obtained from $G_{\rm phys}$ by grouping each layer into one vertex & Eq.~\eqref{eq:Lcanon} \\
$O$; $\Xi$, $\xi$, $G_{-\Xi}$ & designated set of observed vertices; set of eliminated (unobserved, non-root) vertices, a vertex of $\Xi$, and the elimination of $\Xi$; $G'$ is a refinement of $G$ if $G=G'_{-\Xi}$ with $\Xi$ satisfying (E) & Def.~\ref{def:refine}(a)--(b) \\
(E), $C$, $v_C$ & elimination condition; a connected component of the subgraph induced on $\Xi$; its unique child outside $\Xi$ & Def.~\ref{def:refine}(a) \\
convex set $B$, $\Omega_B$ & set that no directed path leaves and re-enters; state space of the grouped vertex & Def.~\ref{def:refine}(c) \\
$G^+$, $\Tc^+$, $\Tc$; $\Xi_v$, $\Xi_0$ & refined graph and its operator graph; the eliminated operator graph on $G=G^+_{-\Xi}$; vertices of $\Xi$ with a $\Xi$-internal directed path to $v$, and to no retained vertex & Thm.~\ref{thm:coarsegrain} \\
$k^{\rm eff}_v$, $E^{{\rm eff},A}_v$; $T^{\rm eff}_{H\to\Theta}$, $p_{\rm eff}(\Theta\mid H)$ & effective transition density and its extension operator; effective latent layer operator and kernel in the layered case & Eqs.~\eqref{eq:quotient_cpd}, \eqref{eq:quotient_op} \\
$e$, $\mathcal{J}$ & $\sum_{A\subseteq V}P_A$, the unit of the corner algebra $e\,\Ac(\Tc^+)\,e$; closed two-sided ideal of $\Ac(\Tc^+)$ generated by $\{P_A:A\cap\Xi\neq\emptyset\}$ & Thm.~\ref{thm:coarsegrain}(ii)--(iii) \\
$\Xi_{\rm g}$, $\alpha_{\rm CE}$, $\sigma_{\rm kick}$; $G_{\rm synth}$ & global microphysical parameters (hyperparameters), e.g.\ the common-envelope efficiency and the kick-velocity dispersion; population-synthesis refinement of a graph with latent layer $\Theta$, with per-event stages $\Xi_{\rm ZAMS},\Xi_{\rm MT},\Xi_{\rm CE},\Xi_{\rm kick}$ & Rem.~\ref{rem:coarsegrain}(b), Sec.~\ref{Sec:Applications} \\
\hline
\multicolumn{3}{l}{\emph{Canonical BBH population model}}\\
\hline
$G_{\rm phys}$, $G^{(N)}_{\rm phys}$ & canonical DAG; catalog graph with $N$ copies $\Theta_i\sqcup X_i$ of the latent and observed layers & Def.~\ref{def:canonical} \\
$H=\{H_m,H_q,H_{\rm spin},H_z\}$, $\Lambda=x_H\in\Omega_H$ & hyperparameter layer (the roots); hyperparameter vector & Def.~\ref{def:canonical}(a) \\
$\pi_0$, $\pi_0(H)$ & hyperparameter prior $\pi_{0,m}\otimes\pi_{0,q}\otimes\pi_{0,{\rm spin}}\otimes\pi_{0,z}$; its density with respect to $\mu_H$ & Def.~\ref{def:canonical}(a), Eq.~\eqref{eq:joint} \\
$\Theta=\{M,\chi_1,\chi_2,\theta,z\}$, $X=\{d,I_{\rm det}\}$ & latent layer, with $\vartheta$ a generic latent vertex; observed layer & Def.~\ref{def:canonical}(b)--(d) \\
$M=(m_1,q)$, $\Omega_M$ & mass vertex: primary mass and mass ratio $q=m_2/m_1$, with secondary mass $m_2$; $\Omega_M=[m_{\rm lo},m_{\rm hi}]\times[0,1]$, with fixed bounds $m_{\rm lo}$, $m_{\rm hi}$ & Def.~\ref{def:standing}, Def.~\ref{def:canonical}(b) \\
$\alpha$, $m_{\min}$, $m_{\max}$, $\lambda$, $\mu_{\rm pp}$, $\sigma_{\rm pp}$; $\beta_q$ & values of $H_m$: power-law slope and support of the primary mass, Gaussian (peak) mixing fraction, and location and width of the peak; value of $H_q$: mass-ratio power-law slope & Def.~\ref{def:canonical}(a), Eqs.~\eqref{eq:CPL_def}--\eqref{eq:mass_cpd} \\
$C_{\rm PL}$, $C_q$, $C_G$, $\mathcal{N}_{\rm pp}$, $m_{\rm pp,max}$, $\Phi_{\mathcal N}$ & normalizations of the power law, the mass ratio, and the peak; the Gaussian density; its fixed upper truncation; standard normal cumulative distribution function & Eqs.~\eqref{eq:CPL_def}--\eqref{eq:CG_def} \\
$\chi_1$, $\chi_2$; $\alpha_\chi$, $\beta_\chi$, $p_\chi$ & spin magnitudes in $[0,1]$; Beta parameters and Beta density of a spin magnitude & Def.~\ref{def:canonical}(b), Eq.~\eqref{eq:beta_dist} \\
$\theta$; $c=(c_1,c_2)$; $\theta_i$ & tilt vertex; its values, the tilt cosines $c_i:=\cos\theta_i$; tilt angle of the $i$th black hole & Def.~\ref{def:canonical}(b) \\
$\zeta$, $\sigma_t$; $C_t$, $p_\theta$, $p_c$ & fraction of binaries with both spins drawn from the aligned component (\texttt{xi\_spin}) and width of that component; tilt normalization, joint tilt density of the binary, and single-tilt marginal density & Sec.~\ref{Sec:spin_cpd}, Eqs.~\eqref{eq:Ct}--\eqref{eq:tilt_dist} \\
$z$, $\kappa$, $z_{\max}$, $z_{\rm hi}$; $C_z$, $\mathcal{R}(z)$ & redshift, redshift power-law index (\texttt{lamb}), maximum redshift, fixed bound of the redshift state space; redshift normalization and source-frame merger rate density & Def.~\ref{def:canonical}(b), Sec.~\ref{Sec:redshift_cpd} \\
$dV_c/dz$, $E(z)$; $H_0$, $\Omega_{\rm m}$, $\Omega_\Lambda$, $c$ & comoving volume element and dimensionless Hubble function; Hubble constant, matter and dark-energy density parameters, and speed of light & Sec.~\ref{Sec:redshift_cpd} \\
$d\in\Omega_d$; $k_d$, $\mathbb{L}_{\rm GW}(d;\Theta)$, $T_{\Theta\to d}$ & strain data of an event; data transition density $p(d\mid\Theta)$, the gravitational-wave likelihood; signal-model operator & Def.~\ref{def:standing}(S4), Eq.~\eqref{eq:signal_kernel} \\
$I_{\rm det}$, $k_{I_{\rm det}}$, $\pi_{\rm det}$, $T_{d\to I_{\rm det}}$, $\mathcal{D}$ & detection indicator; its kernel; pipeline detection probability given the data; selection operator; detectable region of a deterministic threshold & Eq.~\eqref{eq:det_pipeline} \\
$p_{\rm det}(\Theta)$ & detection probability of a source & Eq.~\eqref{eq:pdet_path} \\
$p(d\mid\Lambda)$ & population likelihood (before selection), with $p(\Theta\mid\Lambda)$ the latent layer kernel at $x_H=\Lambda$ & Eq.~\eqref{eq:pop_lik} \\
$\beta(\Lambda)$, $T_{H\to I_{\rm det}}$ & selection function; the composite $T_{d\to I_{\rm det}}T_{\Theta\to d}T_{H\to\Theta}$ & Eq.~\eqref{eq:beta_path} \\
$p_{\rm sel}(d\mid\Lambda)$; $N$, $d_{1:N}$, $\mathbb{L}_N(\Lambda)$ & selection-conditioned single-event density; number of detected events, catalog data $(d_1,\ldots,d_N)$, and catalog likelihood & Eqs.~\eqref{eq:psel}, \eqref{eq:hlik} \\
$\Lambda\sim\Lambda'$; $\iota\in\mathcal{I}$, $G_\iota$, $\Omega_{H_\iota}$ & observational equivalence; model index, indexed DAGs, and their hyperparameter spaces & Defs.~\ref{def:obs_equiv}, \ref{def:spec-setting} \\
(V) & joint Borel measurability and pointwise constancy on equivalence classes of the versions of $p_{\rm sel}$ & Sec.~\ref{Sec:opinfer} \\
$\mathcal{Z}_N$, $\pi(d\Lambda\mid d_{1:N})$ & evidence $\int\mathbb{L}_N\,d\pi_0$; hyperparameter posterior & Sec.~\ref{Sec:opinfer} \\
$\eta$, $Y$, $\pi_0(\cdot\mid\eta=y)$ & class-labelling map, its standard Borel codomain, and the disintegration of $\pi_0$ along $\eta$ & Prop.~\ref{prop:opinfer}(iii) \\
\hline
\multicolumn{3}{l}{\emph{Exact spectral representation}}\\
\hline
$X$, $\Omega_X$, $\mu_X$; $X_{1:N}$ & in Sec.~\ref{Sec:equiv}: a single observation of a detected event ($X=d$ for the canonical model), its space, and its reference measure; a catalog of $N$ detected events & Sec.~\ref{Sec:equiv}, Def.~\ref{def:bayesobj} \\
$T^{\rm sel}_{H\to X}$, $\pi(d\Lambda\mid X_{1:N})$ & Markov operator with kernel $p_{\rm sel}$; Bayesian inference object (the posterior) & Sec.~\ref{Sec:equiv}, Eq.~\eqref{eq:posterior} \\
$p(X\mid\Lambda)$ & from Def.~\ref{def:spec-setting} on: the selection-conditioned density $p_{\rm sel}(X\mid\Lambda)$ & Def.~\ref{def:spec-setting} \\
$\bar p$, $\bar P$ & prior predictive density; prior predictive law $\bar p\,\mu_X$ & Eq.~\eqref{eq:prior_pred} \\
$r(\Lambda,X)$ & dependence ratio $p(X\mid\Lambda)/\bar p(X)$ on $\{\bar p>0\}$, and $0$ on $\{\bar p=0\}$ & Def.~\ref{def:spec-setting} \\
$L^2(\pi_0)$, $L^2(\bar p)$, $\inner{\cdot}{\cdot}$; (A1), (A2) & real Hilbert spaces $L^2(\Omega_H,\pi_0)$ and $L^2(\Omega_X,\bar P)$ and their inner products; support condition and continuity of $\Lambda\mapsto r(\Lambda,\cdot)$ into $L^2(\bar p)$ & Def.~\ref{def:spec-setting} \\
$K$, $K^*$ & forward operator $L^2(\bar p)\to L^2(\pi_0)$, $(Kg)(\Lambda)=\Ex[g(X)\mid\Lambda]$; its adjoint, the posterior mean $\Ex[f(\Lambda)\mid X]$ & Eqs.~\eqref{eq:Kdef}, \eqref{eq:Kstar} \\
$P_{\Lambda X}$, $\chi^2(P\Vert Q)$, $\norm{K}_{\rm HS}$, $\bone$ & joint law of $(\Lambda,X)$; $\chi^2$-divergence; Hilbert--Schmidt norm; the constant function equal to $1$ & Lemma~\ref{lem:HS} \\
$\sigma_k$, $a_k$, $b_k$ & singular values; orthonormal singular functions in $L^2(\pi_0)$ and in $L^2(\bar p)$, the $b_k$ being the canonical observables & Eq.~\eqref{eq:svd}, Def.~\ref{def:Psi} \\
$\mathcal{K}$, $\ell^2$, $\Sigma$ & index set $\{k:\sigma_k>0\}$; the sequence space $\ell^2(\mathcal{K})$; spectral data $(\sigma_k,a_k,b_k)_{k\in\mathcal{K}}$ & Def.~\ref{def:Psi} \\
$\Psi$, $\Psi_k$, $\Ex_\Lambda$ & spectral embedding $\Omega_H\to\ell^2$, $\Psi_k(\Lambda)=\Ex_\Lambda[b_k(X)]$; expectation under $p(\cdot\mid\Lambda)$ & Eq.~\eqref{eq:spectral_data} \\
$Z$, $z=(z_k)_{k\in\mathcal{K}}$ & spectral image $\Psi(\Omega_H)\subset\ell^2$, identified with the space $\Omega_H/{\sim}$ of observational equivalence classes by the homeomorphism of Thm.~\ref{thm:main}(i), and the space on which the spectral posterior is defined; a point of $Z$ & Thm.~\ref{thm:main}, Thm.~\ref{thm:main}(i) \\
$U$, $F$, $\Lambda^\star$ & isometry $Uz=\sum_kz_kb_k$ from $\ell^2$ to $L^2(\bar p)$; a jointly measurable version of $U$ on $Z$; a Borel map $Z\to\Omega_H$ with $\Psi\circ\Lambda^\star={\rm id}_Z$ & Thm.~\ref{thm:main} \\
$\Psi_\#\pi_0$, $\pi_0(\cdot\mid\Psi=z)$ & push-forward prior on $Z$; disintegration of $\pi_0$ along $\Psi$ & Thm.~\ref{thm:main} \\
$\Omega_H/{\sim}$ & space of observational equivalence classes, with the quotient topology; homeomorphic to $Z$ via $\Psi$ & Thm.~\ref{thm:main}(i) \\
$\mathsf{D}_H$, $\mathsf{D}_Z$; $\Phi$, $\Phi^{-1}$ & probability measures $(h\circ\Psi)\pi_0$ on $\Omega_H$ for a Borel $h:Z\to[0,\infty)$, and probability measures on $Z$ absolutely continuous with respect to $\Psi_\#\pi_0$; the explicit equivalence map $\Phi(\rho)=\Psi_\#\rho$ and its inverse by disintegration & Thm.~\ref{thm:main}(iii), Eq.~\eqref{eq:equiv} \\
$\pi^\Sigma(dz\mid X_{1:N})$ & spectral posterior on $Z$ & Eq.~\eqref{eq:spectral_posterior} \\
$p(\iota\mid X_{1:N})$, $\pi_0(\iota\mid\Psi=z)$ & posterior model probabilities; conditional prior probability of model $\iota$ given $\Psi=z$ & Eq.~\eqref{eq:model_post} \\
\hline
\multicolumn{3}{l}{\emph{Mixture models}}\\
\hline
$h_0$; $\phi_{\rm PL}$, $\phi_G$ & fixed shape parameters $(\alpha,m_{\min},m_{\max},\mu_{\rm pp},\sigma_{\rm pp},\beta_q)$; normalized power-law and Gaussian components of the mass kernel & Sec.~\ref{Sec:eigenmodes}, Eqs.~\eqref{eq:phiPL}, \eqref{eq:phiG} \\
$\psi_a$, $p_{\rm rest}$; $\beta_a$, $\tilde\psi_a$ & data density of component $a\in\{{\rm PL},G\}$ and fixed spin and redshift kernel; detection probability and selected data density of component $a$ & Eq.~\eqref{eq:psi_a} \\
$w(\lambda)$, $\bar w$, $g$ & Gaussian fraction among detected events; its prior mean; $(\tilde\psi_G-\tilde\psi_{\rm PL})/\bar p$ & Eq.~\eqref{eq:wdef}, Thm.~\ref{thm:gausseigen} \\
$C$, $f=(f_1,\ldots,f_C)$, $w_a(f)$ & number of mixture components (channels); component fractions in the simplex; detected fraction of component $a$ & Cor.~\ref{cor:channels} \\
$\mathrm{ch}$, $H_a$, $p^{(a)}(\Theta\mid H_a)$, $T^{(a)}_{H_a\to\Theta}$ & per-event channel label; per-channel hyperparameters, latent kernel, and effective forward operator; $T_{\Theta\to\mathrm{ch}}$ is the channel-posterior operator & Eqs.~\eqref{eq:channel_mix}, \eqref{eq:channel_op_mix} \\
\hline
\multicolumn{3}{l}{\emph{Latent--latent dependence}}\\
\hline
$G_{\rm dep}=(V,E_{\rm dep})$, $E_{\Theta\Theta}$ & canonical DAG augmented by latent--latent edges; the added edges & Sec.~\ref{Sec:ConditionalIndependence} \\
$p^{\rm dep}(\Theta\mid H)$, $T^{\rm dep}_{H\to\Theta}$ & latent layer kernel and forward operator of $G_{\rm dep}$ & Eqs.~\eqref{eq:latent_dep}, \eqref{eq:chain_comp} \\
$\psi^{\rm dep}_a$, $\beta^{\rm dep}_a$, $\tilde\psi^{\rm dep}_a$, $w^{\rm dep}$ & the quantities $\psi_a$, $\beta_a$, $\tilde\psi_a$, and $w$ of the mixture model, computed in $G_{\rm dep}$ & Eq.~\eqref{eq:total_dep} and after \\
\hline
\multicolumn{3}{l}{\emph{Classification of population models}}\\
\hline
Level~A, Level~B & kernel changes on isomorphic DAGs; changes of vertices or edges & Def.~\ref{def:levels} \\
$s$; $\chi_{\rm eff}$, $\chi_p$ & coarse latent vertex followed by a fixed completion kernel; effective inspiral and effective precession spins & after Def.~\ref{def:levels}, Thm.~\ref{thm:classify}(iv) \\
$p_{\rm fix}(q\mid m_1)$ & fixed completion density of the mass ratio & after Thm.~\ref{thm:classify} \\
\hline
\multicolumn{3}{l}{\emph{Letters with more than one meaning (the context fixes the meaning)}}\\
\hline
$\beta$ & $\beta(\Lambda)$: selection function; $\beta_a$, $\beta^{\rm dep}_a$: detection probabilities of mixture components; $\beta_q$: mass-ratio slope; $\beta_\chi$: Beta parameter & Eqs.~\eqref{eq:beta_path}, \eqref{eq:psi_a}, \eqref{eq:Cq_def}, \eqref{eq:beta_dist} \\
$C$ & number of mixture components; constant of Lemma~\ref{lem:A2}; component of the subgraph induced on $\Xi$; with a subscript, a normalization constant & Cor.~\ref{cor:channels}, Lemma~\ref{lem:A2}, Def.~\ref{def:refine} \\
$c$ & tilt cosines $c=(c_1,c_2)$; the speed of light only in $dV_c/dz$ & Def.~\ref{def:canonical}, Sec.~\ref{Sec:redshift_cpd} \\
$E$ & edge set; extension operator $E^A_v$; Hubble function $E(z)$; condition (E) & Secs.~\ref{Sec:opgraphs}, \ref{Sec:redshift_cpd}, Def.~\ref{def:refine} \\
$f$ & generic function or density; prior density on $[0,1]$ in Eq.~\eqref{eq:Tmhat}; component fractions in Cor.~\ref{cor:channels}; marginal system in Thm.~\ref{thm:kernel} & local to each result \\
$K$ & Markov kernel $K$, $K_v$ (Sec.~\ref{Sec:MathMeth1}); forward operator $K$ (from Def.~\ref{def:K} on); number of cells of a partition in Rem.~\ref{rem:continuous_vs_discrete} & Def.~\ref{def:kernel}, Def.~\ref{def:K} \\
$\ell$ & path length; $\ell^2$; per-binary tilt label $\ell\in\{\text{aligned},\text{isotropic}\}$ & Def.~\ref{def:toporder}, Def.~\ref{def:Psi}, Sec.~\ref{Sec:spin_cpd} \\
$N$, $\mathcal{N}$ & number of detected events; $N:=\mathrm{ND}(v)$ in the proof of Thm.~\ref{thm:algebra}; $\mathcal{N}_{\rm pp}$: Gaussian density of the peak & Def.~\ref{def:selection}, Thm.~\ref{thm:algebra}, Eq.~\eqref{eq:CG_def} \\
$O$ & set of observed vertices; an open set in the statement of Thm.~\ref{thm:main}; the orthogonal map of Thm.~\ref{thm:main}(vi) & Thm.~\ref{thm:marg}, Def.~\ref{def:refine}, Thm.~\ref{thm:main} \\
$P$, $\mathcal{P}$ & projection $P_A$ onto the $A$-summand; a generic probability measure on $\Omega_V$ in Thm.~\ref{thm:algebra} and Prop.~\ref{prop:algebra_enlarge}; the prior predictive law $\bar P$ and the joint law $P_{\Lambda X}$; $P(\ell=\text{aligned})$: a probability; $\mathcal{P}(\Omega)$: probability measures on $\Omega$ & Def.~\ref{def:algebra}, Thm.~\ref{thm:algebra}, Eq.~\eqref{eq:prior_pred}, Lemma~\ref{lem:HS} \\
$p(X\mid\cdot)$ & $p(X\mid H)$: layer density before selection (Thm.~\ref{thm:marg}, Eqs.~\eqref{eq:Lcanon} and \eqref{eq:pathsum_dep}); $p(X_i\mid\Lambda)$ in the second line of Eq.~\eqref{eq:posterior}: population likelihood; from Def.~\ref{def:spec-setting} on: $p_{\rm sel}(X\mid\Lambda)$ & Thm.~\ref{thm:marg}, Defs.~\ref{def:bayesobj}, \ref{def:spec-setting} \\
$s$ & coarse latent vertex; source vector of Thm.~\ref{thm:kernel}(ii); statistic $y=s(d)$ in Rem.~\ref{rem:detection_child}; cells $s_1,\ldots,s_K$ of Rem.~\ref{rem:continuous_vs_discrete} & local to each result \\
$z$ & redshift everywhere except in Sec.~\ref{Sec:equiv}, where $z$ is a point of $Z\subset\ell^2$ (as in Rem.~\ref{rem:main} and Fig.~\ref{fig:spectral_map}) & Def.~\ref{def:canonical}, Thm.~\ref{thm:main} \\
$\mu$ & reference measures $\mu_v$, $\mu_A$; $\mu_{\rm pp}$: location of the Gaussian peak & Def.~\ref{def:standing}, Def.~\ref{def:canonical}(a) \\
$\pi$ & prior $\pi_0$; posterior $\pi(d\Lambda\mid\cdot)$ and spectral posterior $\pi^\Sigma$; pipeline detection probability $\pi_{\rm det}$; parameter-estimation sampling prior $\pi_{\rm PE}$; the number $\pi$ in normalizations & Def.~\ref{def:canonical}(a), Sec.~\ref{Sec:opinfer}, Eqs.~\eqref{eq:spectral_posterior}, \eqref{eq:det_pipeline}, Rem.~\ref{rem:detection_child} \\
$\sigma$ & singular values $\sigma_k$; $\sigma_{\rm pp}$, $\sigma_t$: widths of the mass peak and the tilt component; $\sigma_{\rm kick}$: kick-velocity dispersion; $\sigma$-algebra, $\sigma$-finite, $\sigma$-compact & Eq.~\eqref{eq:svd}, Def.~\ref{def:canonical}(a), Sec.~\ref{Sec:spin_cpd}, Rem.~\ref{rem:coarsegrain}(b) \\
$\Phi$ & equivalence map $\Phi=\Psi_\#$; $\Phi_{\mathcal N}$: standard normal CDF & Eqs.~\eqref{eq:equiv}, \eqref{eq:CG_def} \\
$\chi$ & spin magnitudes $\chi_i$; $\chi_{\rm eff}$, $\chi_p$; the $\chi^2$-divergence & Eq.~\eqref{eq:beta_dist}, Lemma~\ref{lem:HS} \\
$\Omega$ & state spaces $\Omega_v$; cosmological density parameters $\Omega_{\rm m}$, $\Omega_\Lambda$ & Def.~\ref{def:standing}, Sec.~\ref{Sec:redshift_cpd} \\
$\mathbb{L}$, $\Lc$ & $\mathbb{L}_{\rm GW}$, $\mathbb{L}_N$: likelihoods; $\Lc_G$: operator Laplacian & Eqs.~\eqref{eq:signal_kernel}, \eqref{eq:hlik}, Def.~\ref{def:laplacian} \\
$I$, $\mathcal{I}$ & identity operator; detection indicator $I_{\rm det}$; index set of models & Def.~\ref{def:laplacian}, Def.~\ref{def:canonical}, Def.~\ref{def:obs_equiv} \\
\end{longtable}
\endgroup
\twocolumngrid

\bibliography{bibme}

@book{2009PGM_Koller,
    author = {{Koller}, Daphne and {Friedman}, Nir},
    title = {Probabilistic Graphical Models: Principles and Techniques},
    series = {Adaptive Computation and Machine Learning},
    publisher = {The MIT Press},
    address = {Cambridge, MA},
    year = {2009}
}

@book{2006PGM_Bishop,
    author = {{Bishop}, C.~M.},
    title = {Pattern Recognition and Machine Learning},
    publisher = {Springer},
    year = {2006}
}

@ARTICLE{2025JOSS...10.7753T,
       author = {{Talbot}, Colm and {Farah}, Amanda and {Galaudage}, Shanika and {Golomb}, Jacob and {Tong}, Hui},
        title = "{GWPopulation: Hardware agnostic population inference for compact binaries and beyond}",
      journal = {The Journal of Open Source Software},
         year = 2025,
        month = may,
       volume = {10},
       number = {109},
          eid = {7753},
        pages = {7753},
          doi = {10.21105/joss.07753},
archivePrefix = {arXiv},
       eprint = {2409.14143},
 primaryClass = {astro-ph.IM},
       adsurl = {https://ui.adsabs.harvard.edu/abs/2025JOSS...10.7753T}
}

@ARTICLE{2019MNRAS.486.1086M,
       author = {{Mandel}, Ilya and {Farr}, Will M. and {Gair}, Jonathan R.},
        title = "{Extracting distribution parameters from multiple uncertain observations with selection biases}",
      journal = {\mnras},
         year = 2019,
        month = jun,
       volume = {486},
       number = {1},
        pages = {1086-1093},
          doi = {10.1093/mnras/stz896},
archivePrefix = {arXiv},
       eprint = {1809.02063},
 primaryClass = {physics.data-an},
       adsurl = {https://ui.adsabs.harvard.edu/abs/2019MNRAS.486.1086M}
}

@INCOLLECTION{2022hgwa.bookE..45V,
       author = {{Vitale}, Salvatore and {Gerosa}, Davide and {Farr}, Will M. and {Taylor}, Stephen R.},
        title = "{Inferring the Properties of a Population of Compact Binaries in Presence of Selection Effects}",
    booktitle = {Handbook of Gravitational Wave Astronomy},
    publisher = {Springer},
      address = {Singapore},
         year = 2022,
       editor = {{Bambi}, Cosimo and {Katsanevas}, Stavros and {Kokkotas}, Konstantinos D.},
          eid = {45},
        pages = {45},
          doi = {10.1007/978-981-15-4702-7_45-1},
       adsurl = {https://ui.adsabs.harvard.edu/abs/2022hgwa.bookE..45V}
}

@ARTICLE{2018ApJ...863L..41F,
       author = {{Fishbach}, Maya and {Holz}, Daniel E. and {Farr}, Will M.},
        title = "{Does the Black Hole Merger Rate Evolve with Redshift?}",
      journal = {\apjl},
         year = 2018,
        month = aug,
       volume = {863},
       number = {2},
          eid = {L41},
        pages = {L41},
          doi = {10.3847/2041-8213/aad800},
archivePrefix = {arXiv},
       eprint = {1805.10270},
 primaryClass = {astro-ph.HE},
       adsurl = {https://ui.adsabs.harvard.edu/abs/2018ApJ...863L..41F}
}

@ARTICLE{2018ApJ...856..173T,
       author = {{Talbot}, Colm and {Thrane}, Eric},
        title = "{Measuring the Binary Black Hole Mass Spectrum with an Astrophysically Motivated Parameterization}",
      journal = {\apj},
         year = 2018,
        month = apr,
       volume = {856},
       number = {2},
          eid = {173},
        pages = {173},
          doi = {10.3847/1538-4357/aab34c},
archivePrefix = {arXiv},
       eprint = {1801.02699},
 primaryClass = {astro-ph.HE},
       adsurl = {https://ui.adsabs.harvard.edu/abs/2018ApJ...856..173T}
}

@ARTICLE{2022MNRAS.517.2738M,
       author = {{Mould}, Matthew and {Gerosa}, Davide and {Broekgaarden}, Floor S. and {Steinle}, Nathan},
        title = "{Which black hole formed first? Mass-ratio reversal in massive binary stars from gravitational-wave data}",
      journal = {\mnras},
         year = 2022,
        month = dec,
       volume = {517},
       number = {2},
        pages = {2738-2745},
          doi = {10.1093/mnras/stac2859},
archivePrefix = {arXiv},
       eprint = {2205.12329},
 primaryClass = {astro-ph.HE},
       adsurl = {https://ui.adsabs.harvard.edu/abs/2022MNRAS.517.2738M}
}

@ARTICLE{2026PhRvD.114b1302M,
       author = {{Mould}, Matthew and {Tenorio}, Rodrigo and {Gerosa}, Davide},
        title = "{Gravitational-wave astronomy requires population-informed parameter estimation}",
      journal = {\prd},
         year = 2026,
        month = jul,
       volume = {114},
       number = {2},
          eid = {L021302},
        pages = {L021302},
          doi = {10.1103/blhd-ktbf},
archivePrefix = {arXiv},
       eprint = {2604.15885},
 primaryClass = {gr-qc},
       adsurl = {https://ui.adsabs.harvard.edu/abs/2026PhRvD.114b1302M}
}

@ARTICLE{2024CQGra..41l5002G,
       author = {{Gerosa}, Davide and {Bellotti}, Malvina},
        title = "{Quick recipes for gravitational-wave selection effects}",
      journal = {Classical and Quantum Gravity},
         year = 2024,
        month = jun,
       volume = {41},
       number = {12},
          eid = {125002},
        pages = {125002},
          doi = {10.1088/1361-6382/ad4509},
archivePrefix = {arXiv},
       eprint = {2404.16930},
 primaryClass = {astro-ph.HE},
       adsurl = {https://ui.adsabs.harvard.edu/abs/2024CQGra..41l5002G}
}

@ARTICLE{2019RNAAS...3...66F,
       author = {{Farr}, Will M.},
        title = "{Accuracy Requirements for Empirically Measured Selection Functions}",
      journal = {Research Notes of the American Astronomical Society},
         year = 2019,
        month = may,
       volume = {3},
       number = {5},
          eid = {66},
        pages = {66},
          doi = {10.3847/2515-5172/ab1d5f},
archivePrefix = {arXiv},
       eprint = {1904.10879},
 primaryClass = {astro-ph.IM},
       adsurl = {https://ui.adsabs.harvard.edu/abs/2019RNAAS...3...66F}
}

@ARTICLE{2022arXiv220400461E,
       author = {{Essick}, Reed and {Farr}, Will},
        title = "{Precision Requirements for Monte Carlo Sums within Hierarchical Bayesian Inference}",
      journal = {arXiv e-prints},
         year = 2022,
        month = apr,
          eid = {arXiv:2204.00461},
        pages = {arXiv:2204.00461},
          doi = {10.48550/arXiv.2204.00461},
archivePrefix = {arXiv},
       eprint = {2204.00461},
 primaryClass = {astro-ph.IM},
       adsurl = {https://ui.adsabs.harvard.edu/abs/2022arXiv220400461E}
}

@ARTICLE{2023MNRAS.526.3495T,
       author = {{Talbot}, Colm and {Golomb}, Jacob},
        title = "{Growing pains: understanding the impact of likelihood uncertainty on hierarchical Bayesian inference for gravitational-wave astronomy}",
      journal = {\mnras},
         year = 2023,
        month = dec,
       volume = {526},
       number = {3},
        pages = {3495-3503},
          doi = {10.1093/mnras/stad2968},
archivePrefix = {arXiv},
       eprint = {2304.06138},
 primaryClass = {astro-ph.IM},
       adsurl = {https://ui.adsabs.harvard.edu/abs/2023MNRAS.526.3495T}
}

@ARTICLE{2025arXiv250907221H,
       author = {{Heinzel}, Jack and {Vitale}, Salvatore},
        title = "{When (not) to trust Monte Carlo approximations for hierarchical Bayesian inference}",
      journal = {arXiv e-prints},
         year = 2025,
        month = sep,
          eid = {arXiv:2509.07221},
        pages = {arXiv:2509.07221},
          doi = {10.48550/arXiv.2509.07221},
archivePrefix = {arXiv},
       eprint = {2509.07221},
 primaryClass = {astro-ph.HE},
       adsurl = {https://ui.adsabs.harvard.edu/abs/2025arXiv250907221H}
}

@ARTICLE{2025PhRvD.112j2001E,
       author = {{Essick}, Reed and {Coughlin}, Michael W. and {Zevin}, Michael and {Chatterjee}, Deep and {Clarke}, Teagan A. and {Colloms}, Storm and {Mali}, Utkarsh and {Miller}, Simona and {Steinle}, Nathan and {Baral}, Pratyusava and {Baylor}, Amanda C. and {Cabourn Davies}, Gareth and {Dent}, Thomas and {Joshi}, Prathamesh and {Kumar}, Praveen and {Messick}, Cody and {Mishra}, Tanmaya and {Ouzriat}, Amazigh and {Phukon}, Khun Sang and {Piccari}, Lorenzo and {Pillas}, Marion and {Trevor}, Max and {Callister}, Thomas A. and {Fishbach}, Maya},
        title = "{Compact binary coalescence sensitivity estimates with injection campaigns during the LIGO-Virgo-KAGRA Collaborations' fourth observing run}",
      journal = {\prd},
         year = 2025,
        month = nov,
       volume = {112},
       number = {10},
          eid = {102001},
        pages = {102001},
          doi = {10.1103/44x3-hv3y},
archivePrefix = {arXiv},
       eprint = {2508.10638},
 primaryClass = {gr-qc},
       adsurl = {https://ui.adsabs.harvard.edu/abs/2025PhRvD.112j2001E}
}

@ARTICLE{2020PhRvD.101l3005W,
       author = {{Wong}, Kaze W.~K. and {Contardo}, Gabriella and {Ho}, Shirley},
        title = "{Gravitational-wave population inference with deep flow-based generative network}",
      journal = {\prd},
         year = 2020,
        month = jun,
       volume = {101},
       number = {12},
          eid = {123005},
        pages = {123005},
          doi = {10.1103/PhysRevD.101.123005},
archivePrefix = {arXiv},
       eprint = {2002.09491},
 primaryClass = {astro-ph.IM},
       adsurl = {https://ui.adsabs.harvard.edu/abs/2020PhRvD.101l3005W}
}

@ARTICLE{2022PhRvD.106j3013M,
       author = {{Mould}, Matthew and {Gerosa}, Davide and {Taylor}, Stephen R.},
        title = "{Deep learning and Bayesian inference of gravitational-wave populations: Hierarchical black-hole mergers}",
      journal = {\prd},
         year = 2022,
        month = nov,
       volume = {106},
       number = {10},
          eid = {103013},
        pages = {103013},
          doi = {10.1103/PhysRevD.106.103013},
archivePrefix = {arXiv},
       eprint = {2203.03651},
 primaryClass = {astro-ph.HE},
       adsurl = {https://ui.adsabs.harvard.edu/abs/2022PhRvD.106j3013M}
}

@ARTICLE{2025PhRvD.111l3049M,
       author = {{Mould}, Matthew and {Wolfe}, Noah E. and {Vitale}, Salvatore},
        title = "{Rapid inference and comparison of gravitational-wave population models with neural variational posteriors}",
      journal = {\prd},
         year = 2025,
        month = jun,
       volume = {111},
       number = {12},
          eid = {123049},
        pages = {123049},
          doi = {10.1103/xk1z-fxnm},
archivePrefix = {arXiv},
       eprint = {2504.07197},
 primaryClass = {astro-ph.IM},
       adsurl = {https://ui.adsabs.harvard.edu/abs/2025PhRvD.111l3049M}
}

@ARTICLE{2026arXiv260511274L,
       author = {{Leyde}, Konstantin and {Green}, Stephen R. and {Dax}, Maximilian and {Mould}, Matthew and {Fabbri}, Cecilia Maria and {Gair}, Jonathan},
        title = "{End-to-End Population Inference from Gravitational-Wave Strain using Transformers}",
      journal = {arXiv e-prints},
         year = 2026,
        month = may,
          eid = {arXiv:2605.11274},
        pages = {arXiv:2605.11274},
          doi = {10.48550/arXiv.2605.11274},
archivePrefix = {arXiv},
       eprint = {2605.11274},
 primaryClass = {gr-qc},
       adsurl = {https://ui.adsabs.harvard.edu/abs/2026arXiv260511274L}
}

@ARTICLE{2024PhRvD.109f4056L,
       author = {{Leyde}, Konstantin and {Green}, Stephen R. and {Toubiana}, Alexandre and {Gair}, Jonathan},
        title = "{Gravitational wave populations and cosmology with neural posterior estimation}",
      journal = {\prd},
         year = 2024,
        month = mar,
       volume = {109},
       number = {6},
          eid = {064056},
        pages = {064056},
          doi = {10.1103/PhysRevD.109.064056},
archivePrefix = {arXiv},
       eprint = {2311.12093},
 primaryClass = {gr-qc},
       adsurl = {https://ui.adsabs.harvard.edu/abs/2024PhRvD.109f4056L}
}

@ARTICLE{2021PhRvD.103h3021W,
       author = {{Wong}, Kaze W.~K. and {Breivik}, Katelyn and {Kremer}, Kyle and {Callister}, Thomas},
        title = "{Joint constraints on the field-cluster mixing fraction, common envelope efficiency, and globular cluster radii from a population of binary hole mergers via deep learning}",
      journal = {\prd},
         year = 2021,
        month = apr,
       volume = {103},
       number = {8},
          eid = {083021},
        pages = {083021},
          doi = {10.1103/PhysRevD.103.083021},
archivePrefix = {arXiv},
       eprint = {2011.03564},
 primaryClass = {astro-ph.HE},
       adsurl = {https://ui.adsabs.harvard.edu/abs/2021PhRvD.103h3021W}
}

@ARTICLE{2025ApJ...988..189C,
       author = {{Colloms}, Storm and {Berry}, Christopher P.~L. and {Veitch}, John and {Zevin}, Michael},
        title = "{Exploring the Evolution of Gravitational-wave Emitters with Efficient Emulation: Constraining the Origins of Binary Black Holes Using Normalizing Flows}",
      journal = {\apj},
         year = 2025,
        month = aug,
       volume = {988},
       number = {2},
          eid = {189},
        pages = {189},
          doi = {10.3847/1538-4357/ade546},
archivePrefix = {arXiv},
       eprint = {2503.03819},
 primaryClass = {astro-ph.HE},
       adsurl = {https://ui.adsabs.harvard.edu/abs/2025ApJ...988..189C}
}

@ARTICLE{2018PhRvD..98h3017T,
  author  = {{Taylor}, Stephen R. and {Gerosa}, Davide},
  title   = "{Mining gravitational-wave catalogs to understand binary stellar evolution: A new hierarchical Bayesian framework}",
  journal = {Phys. Rev. D},
  year    = 2018,
  volume  = {98},
  number  = {8},
  pages   = {083017},
  doi     = {10.1103/PhysRevD.98.083017},
  eprint  = {1806.08365},
  archivePrefix = {arXiv},
  primaryClass = {astro-ph.HE}
}

@ARTICLE{2019PhRvD.100h3015W,
  author  = {{Wong}, Kaze W.~K. and {Gerosa}, Davide},
  title   = "{Machine-learning interpolation of population-synthesis simulations to interpret gravitational-wave observations: A case study}",
  journal = {Phys. Rev. D},
  year    = 2019,
  volume  = {100},
  number  = {8},
  pages   = {083015},
  doi     = {10.1103/PhysRevD.100.083015},
  eprint  = {1909.06373},
  archivePrefix = {arXiv},
  primaryClass = {astro-ph.HE}
}

@ARTICLE{2026arXiv260200195L,
       author = {{Li}, Yi-kun and {Cheng}, Cheng and {Cui}, Lang and {Fang}, Yun},
        title = "{Model-Agnostic Population Inference for Gravitational-Wave Astronomy: From LVK to LISA}",
      journal = {arXiv e-prints},
         year = 2026,
        month = jan,
          eid = {arXiv:2602.00195},
        pages = {arXiv:2602.00195},
          doi = {10.48550/arXiv.2602.00195},
archivePrefix = {arXiv},
       eprint = {2602.00195},
 primaryClass = {astro-ph.IM},
       adsurl = {https://ui.adsabs.harvard.edu/abs/2026arXiv260200195L}
}

@ARTICLE{2025arXiv250605657R,
       author = {{Ray}, Anarya},
        title = "{Emulating compact binary population synthesis simulations with uncertainty quantification and model comparison using Bayesian normalizing flows}",
      journal = {arXiv e-prints},
         year = 2025,
        month = jun,
          eid = {arXiv:2506.05657},
        pages = {arXiv:2506.05657},
          doi = {10.48550/arXiv.2506.05657},
archivePrefix = {arXiv},
       eprint = {2506.05657},
 primaryClass = {astro-ph.HE},
       adsurl = {https://ui.adsabs.harvard.edu/abs/2025arXiv250605657R}
}

@ARTICLE{2023arXiv230408639A,
       author = {{Ankan}, Ankur and {Textor}, Johannes},
        title = "{pgmpy: A Python Toolkit for Bayesian Networks}",
      journal = {Journal of Machine Learning Research},
         year = 2024,
       volume = {25},
       number = {265},
        pages = {1--8},
          url = {http://jmlr.org/papers/v25/23-0487.html},
archivePrefix = {arXiv},
       eprint = {2304.08639},
 primaryClass = {cs.LG},
       adsurl = {https://ui.adsabs.harvard.edu/abs/2023arXiv230408639A}
}

@InProceedings{10.1007/BFb0092872,
author="Giry, Mich{\`e}le",
editor="Banaschewski, B.",
title="A categorical approach to probability theory",
booktitle="Categorical Aspects of Topology and Analysis",
series="Lecture Notes in Mathematics",
volume="915",
year="1982",
publisher="Springer Berlin Heidelberg",
address="Berlin, Heidelberg",
pages="68--85",
doi="10.1007/BFb0092872",
isbn="978-3-540-39041-1"
}

@INPROCEEDINGS{1985cogsc...7..329P,
       author = {{Pearl}, Judea},
        title = "{Bayesian Networks: A Model of Self-Activated Memory for Evidential Reasoning}",
    booktitle = {Proceedings of the 7th Annual Conference of the Cognitive Science Society},
         year = 1985,
        month = jun,
        pages = {329-334}
}

@ARTICLE{2013arXiv1312.1445C,
       author = {{Culbertson}, Jared and {Sturtz}, Kirk},
        title = "{Bayesian machine learning via category theory}",
      journal = {arXiv e-prints},
         year = 2013,
        month = dec,
          eid = {arXiv:1312.1445},
        pages = {arXiv:1312.1445},
          doi = {10.48550/arXiv.1312.1445},
archivePrefix = {arXiv},
       eprint = {1312.1445},
 primaryClass = {math.CT},
       adsurl = {https://ui.adsabs.harvard.edu/abs/2013arXiv1312.1445C}
}

@ARTICLE{2022arXiv221007962D,
       author = {{Duttweiler}, Luke and {Thurston}, Sally W. and {Almudevar}, Anthony},
        title = "{Spectral Bayesian network theory}",
      journal = {Linear Algebra and its Applications},
         year = 2023,
       volume = {674},
        pages = {282--303},
          doi = {10.1016/j.laa.2023.06.003},
archivePrefix = {arXiv},
       eprint = {2210.07962},
 primaryClass = {math.CO},
       adsurl = {https://ui.adsabs.harvard.edu/abs/2022arXiv221007962D}
}

@ARTICLE{2019arXiv190807021F,
       author = {{Fritz}, Tobias},
        title = "{A synthetic approach to Markov kernels, conditional independence and theorems on sufficient statistics}",
      journal = {Advances in Mathematics},
         year = 2020,
       volume = {370},
          eid = {107239},
        pages = {107239},
          doi = {10.1016/j.aim.2020.107239},
archivePrefix = {arXiv},
       eprint = {1908.07021},
 primaryClass = {math.ST},
       adsurl = {https://ui.adsabs.harvard.edu/abs/2019arXiv190807021F}
}

@InProceedings{dahlqvist_et_al:LIPIcs.CONCUR.2016.1,
  author =	{Dahlqvist, Fredrik and Danos, Vincent and Garnier, Ilias and Kammar, Ohad},
  title =	{{Bayesian Inversion by Omega-Complete Cone Duality}},
  booktitle =	{27th International Conference on Concurrency Theory (CONCUR 2016)},
  pages =	{1:1--1:15},
  series =	{Leibniz International Proceedings in Informatics (LIPIcs)},
  ISBN =	{978-3-95977-017-0},
  ISSN =	{1868-8969},
  year =	{2016},
  volume =	{59},
  editor =	{Desharnais, Jos\'{e}e and Jagadeesan, Radha},
  publisher =	{Schloss Dagstuhl -- Leibniz-Zentrum f{\"u}r Informatik},
  address =	{Dagstuhl, Germany},
  URL =		{https://drops.dagstuhl.de/entities/document/10.4230/LIPIcs.CONCUR.2016.1},
  URN =		{urn:nbn:de:0030-drops-61909},
  doi =		{10.4230/LIPIcs.CONCUR.2016.1}
}

@article{DAHLQVIST201891,
title = {Borel Kernels and their Approximation, Categorically},
journal = {Electronic Notes in Theoretical Computer Science},
volume = {341},
pages = {91-119},
year = {2018},
note = {Proceedings of the Thirty-Fourth Conference on the Mathematical Foundations of Programming Semantics (MFPS XXXIV)},
issn = {1571-0661},
doi = {10.1016/j.entcs.2018.11.006},
url = {https://www.sciencedirect.com/science/article/pii/S1571066118300860},
author = {Fredrik Dahlqvist and Alexandra Silva and Vincent Danos and Ilias Garnier}
}

@article{10.1145/3371125,
author = {Dahlqvist, Fredrik and Kozen, Dexter},
title = {Semantics of higher-order probabilistic programs with conditioning},
year = {2020},
issue_date = {January 2020},
publisher = {Association for Computing Machinery},
address = {New York, NY, USA},
volume = {4},
number = {POPL},
url = {https://doi.org/10.1145/3371125},
doi = {10.1145/3371125},
journal = {Proc. ACM Program. Lang.},
month = dec,
articleno = {57},
numpages = {29}
}

@ARTICLE{2019PhRvX...9c1040A,
       author = {{Abbott}, B.~P. and {Abbott}, R. and {Abbott}, T.~D. and others},
        title = "{GWTC-1: A Gravitational-Wave Transient Catalog of Compact Binary Mergers Observed by LIGO and Virgo during the First and Second Observing Runs}",
      journal = {Physical Review X},
         year = 2019,
        month = jul,
       volume = {9},
       number = {3},
          eid = {031040},
        pages = {031040},
          doi = {10.1103/PhysRevX.9.031040},
archivePrefix = {arXiv},
       eprint = {1811.12907},
 primaryClass = {astro-ph.HE},
       adsurl = {https://ui.adsabs.harvard.edu/abs/2019PhRvX...9c1040A}
}

@ARTICLE{2021PhRvX..11b1053A,
       author = {{Abbott}, R. and {Abbott}, T.~D. and {Abraham}, S. and others},
        title = "{GWTC-2: Compact Binary Coalescences Observed by LIGO and Virgo during the First Half of the Third Observing Run}",
      journal = {Physical Review X},
         year = 2021,
        month = apr,
       volume = {11},
       number = {2},
          eid = {021053},
        pages = {021053},
          doi = {10.1103/PhysRevX.11.021053},
archivePrefix = {arXiv},
       eprint = {2010.14527},
 primaryClass = {gr-qc},
       adsurl = {https://ui.adsabs.harvard.edu/abs/2021PhRvX..11b1053A}
}

@ARTICLE{2023PhRvX..13d1039A,
       author = {{Abbott}, R. and {Abbott}, T.~D. and {Acernese}, F. and others},
        title = "{GWTC-3: Compact Binary Coalescences Observed by LIGO and Virgo during the Second Part of the Third Observing Run}",
      journal = {Physical Review X},
         year = 2023,
        month = oct,
       volume = {13},
       number = {4},
          eid = {041039},
        pages = {041039},
          doi = {10.1103/PhysRevX.13.041039},
archivePrefix = {arXiv},
       eprint = {2111.03606},
 primaryClass = {gr-qc},
       adsurl = {https://ui.adsabs.harvard.edu/abs/2023PhRvX..13d1039A}
}

@ARTICLE{2025arXiv250818082T,
       author = {{The LIGO Scientific Collaboration} and {the Virgo Collaboration} and {the KAGRA Collaboration} and {Abac}, A.~G. and {Abouelfettouh}, I. and others},
        title = "{GWTC-4.0: Updating the Gravitational-Wave Transient Catalog with Observations from the First Part of the Fourth LIGO-Virgo-KAGRA Observing Run}",
      journal = {\apjl},
         year = 2026,
       volume = {1004},
       number = {2},
          eid = {L22},
        pages = {L22},
          doi = {10.3847/2041-8213/ae2c74},
archivePrefix = {arXiv},
       eprint = {2508.18082},
 primaryClass = {gr-qc},
       adsurl = {https://ui.adsabs.harvard.edu/abs/2025arXiv250818082T}
}

@ARTICLE{2026arXiv260527225T,
       author = {{The LIGO Scientific Collaboration} and {the Virgo Collaboration} and {the KAGRA Collaboration} and {Abac}, A.~G. and {Abe}, A. and {Abouelfettouh}, I. and others},
        title = "{GWTC-5.0: Observations from the Second Part of the Fourth LIGO-Virgo-KAGRA Observing Run and Updates to the Gravitational-Wave Transient Catalog}",
      journal = {arXiv e-prints},
         year = 2026,
        month = may,
          eid = {arXiv:2605.27225},
        pages = {arXiv:2605.27225},
          doi = {10.48550/arXiv.2605.27225},
archivePrefix = {arXiv},
       eprint = {2605.27225},
 primaryClass = {gr-qc},
       adsurl = {https://ui.adsabs.harvard.edu/abs/2026arXiv260527225T}
}

@ARTICLE{2021arXiv210909882E,
       author = {{Evans}, Matthew and {Adhikari}, Rana X and {Afle}, Chaitanya and others},
        title = "{A Horizon Study for Cosmic Explorer: Science, Observatories, and Community}",
      journal = {arXiv e-prints},
         year = 2021,
        month = sep,
          eid = {arXiv:2109.09882},
        pages = {arXiv:2109.09882},
          doi = {10.48550/arXiv.2109.09882},
archivePrefix = {arXiv},
       eprint = {2109.09882},
 primaryClass = {astro-ph.IM},
       adsurl = {https://ui.adsabs.harvard.edu/abs/2021arXiv210909882E}
}

@ARTICLE{2026JCAP...03..081A,
       author = {{Abac}, Adrian and {Abramo}, Raul and {Albanesi}, Simone and others},
        title = "{The Science of the Einstein Telescope}",
      journal = {\jcap},
         year = 2026,
        month = mar,
       volume = {2026},
       number = {3},
          eid = {081},
        pages = {081},
          doi = {10.1088/1475-7516/2026/03/081},
archivePrefix = {arXiv},
       eprint = {2503.12263},
 primaryClass = {gr-qc},
       adsurl = {https://ui.adsabs.harvard.edu/abs/2026JCAP...03..081A}
}

@ARTICLE{2021ApJ...913L...7A,
       author = {{Abbott}, R. and {Abbott}, T.~D. and {Abraham}, S. and others},
        title = "{Population Properties of Compact Objects from the Second LIGO-Virgo Gravitational-Wave Transient Catalog}",
      journal = {\apjl},
         year = 2021,
        month = may,
       volume = {913},
       number = {1},
          eid = {L7},
        pages = {L7},
          doi = {10.3847/2041-8213/abe949},
archivePrefix = {arXiv},
       eprint = {2010.14533},
 primaryClass = {astro-ph.HE},
       adsurl = {https://ui.adsabs.harvard.edu/abs/2021ApJ...913L...7A}
}

@ARTICLE{2023PhRvX..13a1048A,
       author = {{Abbott}, R. and {Abbott}, T.~D. and {Acernese}, F. and others},
        title = "{Population of Merging Compact Binaries Inferred Using Gravitational Waves through GWTC-3}",
      journal = {Physical Review X},
         year = 2023,
        month = jan,
       volume = {13},
       number = {1},
          eid = {011048},
        pages = {011048},
          doi = {10.1103/PhysRevX.13.011048},
archivePrefix = {arXiv},
       eprint = {2111.03634},
 primaryClass = {astro-ph.HE},
       adsurl = {https://ui.adsabs.harvard.edu/abs/2023PhRvX..13a1048A}
}

@ARTICLE{2026ApJ..1005L..51A,
       author = {{Abac}, A.~G. and {Abouelfettouh}, I. and {Acernese}, F. and others},
        title = "{GWTC-4.0: Population Properties of Merging Compact Binaries}",
      journal = {\apjl},
         year = 2026,
        month = jul,
       volume = {1005},
       number = {2},
          eid = {L51},
        pages = {L51},
          doi = {10.3847/2041-8213/ae771e},
archivePrefix = {arXiv},
       eprint = {2508.18083},
 primaryClass = {astro-ph.HE},
       adsurl = {https://ui.adsabs.harvard.edu/abs/2026ApJ..1005L..51A}
}

@ARTICLE{2026arXiv260527226T,
       author = {{The LIGO Scientific Collaboration} and {the Virgo Collaboration} and {the KAGRA Collaboration} and {Abac}, A.~G. and {Abe}, A. and {Abouelfettouh}, I. and others},
        title = "{GWTC-5.0: Population Properties of Merging Compact Binaries}",
      journal = {arXiv e-prints},
         year = 2026,
        month = may,
          eid = {arXiv:2605.27226},
        pages = {arXiv:2605.27226},
          doi = {10.48550/arXiv.2605.27226},
archivePrefix = {arXiv},
       eprint = {2605.27226},
 primaryClass = {astro-ph.HE},
       adsurl = {https://ui.adsabs.harvard.edu/abs/2026arXiv260527226T}
}

@ARTICLE{2025PhRvD.112j3038S,
       author = {{Steinle}, Nathan and {Safi-Harb}, Samar},
        title = "{Machine learning classification of black holes in the mass-spin diagram}",
      journal = {\prd},
         year = 2025,
        month = nov,
       volume = {112},
       number = {10},
          eid = {103038},
        pages = {103038},
          doi = {10.1103/tf4z-71rt},
archivePrefix = {arXiv},
       eprint = {2508.14316},
 primaryClass = {astro-ph.HE},
       adsurl = {https://ui.adsabs.harvard.edu/abs/2025PhRvD.112j3038S}
}

@article{Lauritzen1990,
  author  = {Lauritzen, S. L. and Dawid, A. P. and Larsen, B. N. and Leimer, H.-G.},
  title   = {Independence properties of directed {M}arkov fields},
  journal = {Networks},
  volume  = {20},
  pages   = {491--505},
  year    = {1990},
  doi     = {10.1002/net.3230200503}
}

@book{Lauritzen1996,
  author    = {Lauritzen, S. L.},
  title     = {Graphical Models},
  publisher = {Oxford University Press},
  address   = {Oxford},
  year      = {1996}
}

@article{ChoJacobs2019,
  author  = {Cho, K. and Jacobs, B.},
  title   = {Disintegration and {B}ayesian inversion via string diagrams},
  journal = {Mathematical Structures in Computer Science},
  volume  = {29},
  pages   = {938--971},
  year    = {2019},
  doi     = {10.1017/S0960129518000488},
  eprint  = {1709.00322},
  archivePrefix = {arXiv}
}

@article{Lancaster1958,
  author  = {Lancaster, H. O.},
  title   = {The structure of bivariate distributions},
  journal = {Annals of Mathematical Statistics},
  volume  = {29},
  pages   = {719--736},
  year    = {1958},
  doi     = {10.1214/aoms/1177706532}
}

@article{Buja1990,
  author  = {Buja, A.},
  title   = {Remarks on functional canonical variates, alternating least squares methods and {ACE}},
  journal = {Annals of Statistics},
  volume  = {18},
  pages   = {1032--1069},
  year    = {1990},
  doi     = {10.1214/aos/1176347739}
}

@book{Folland1999,
  author    = {Folland, G. B.},
  title     = {Real Analysis: Modern Techniques and Their Applications},
  edition   = {2nd},
  publisher = {Wiley},
  address   = {New York},
  year      = {1999}
}

@article{Rothenberg1971,
  author  = {Rothenberg, T. J.},
  title   = {Identification in parametric models},
  journal = {Econometrica},
  volume  = {39},
  number  = {3},
  pages   = {577--591},
  year    = {1971},
  doi     = {10.2307/1913267}
}

@book{ReedSimon1980,
  author    = {Reed, M. and Simon, B.},
  title     = {Methods of Modern Mathematical Physics {I}: Functional Analysis},
  edition   = {Revised and enlarged},
  publisher = {Academic Press},
  address   = {New York},
  year      = {1980}
}

@book{Kechris1995,
  author    = {Kechris, A. S.},
  title     = {Classical Descriptive Set Theory},
  series    = {Graduate Texts in Mathematics},
  volume    = {156},
  publisher = {Springer},
  address   = {New York},
  year      = {1995}
}

@article{EckartYoung1936,
  author  = {Eckart, C. and Young, G.},
  title   = {The approximation of one matrix by another of lower rank},
  journal = {Psychometrika},
  volume  = {1},
  number  = {3},
  pages   = {211--218},
  year    = {1936},
  doi     = {10.1007/BF02288367}
}

@incollection{Doob1949,
  author    = {Doob, J. L.},
  title     = {Application of the theory of martingales},
  booktitle = {Le Calcul des Probabilit\'es et ses Applications},
  series    = {Colloques Internationaux du CNRS},
  volume    = {13},
  publisher = {CNRS},
  address   = {Paris},
  pages     = {23--27},
  year      = {1949}
}

@book{GhosalvdV2017,
  author    = {Ghosal, S. and van der Vaart, A.},
  title     = {Fundamentals of Nonparametric {B}ayesian Inference},
  publisher = {Cambridge University Press},
  address   = {Cambridge},
  year      = {2017}
}

@inproceedings{VermaPearl1990,
  author    = {Verma, T. and Pearl, J.},
  title     = {Equivalence and synthesis of causal models},
  booktitle = {Proceedings of the Sixth Conference on Uncertainty in Artificial Intelligence (UAI 1990)},
  year      = {1990}
}

@article{Hirschfeld1935,
  author  = {Hirschfeld, H. O.},
  title   = {A connection between correlation and contingency},
  journal = {Mathematical Proceedings of the Cambridge Philosophical Society},
  volume  = {31},
  number  = {4},
  pages   = {520--524},
  year    = {1935},
  doi     = {10.1017/S0305004100013517}
}

@article{Gebelein1941,
  author  = {Gebelein, Hans},
  title   = {Das statistische {P}roblem der {K}orrelation als {V}ariations- und {E}igenwertproblem und sein {Z}usammenhang mit der {A}usgleichsrechnung},
  journal = {Zeitschrift f{\"u}r Angewandte Mathematik und Mechanik},
  volume  = {21},
  number  = {6},
  pages   = {364--379},
  year    = {1941},
  doi     = {10.1002/zamm.19410210604}
}

@article{Renyi1959,
  author  = {R{\'e}nyi, Alfr{\'e}d},
  title   = {On measures of dependence},
  journal = {Acta Mathematica Academiae Scientiarum Hungaricae},
  volume  = {10},
  pages   = {441--451},
  year    = {1959},
  doi     = {10.1007/BF02024507}
}

@article{Fukumizu2013,
  author  = {Fukumizu, Kenji and Song, Le and Gretton, Arthur},
  title   = {Kernel {B}ayes' Rule: {B}ayesian Inference with Positive Definite Kernels},
  journal = {Journal of Machine Learning Research},
  volume  = {14},
  pages   = {3753--3783},
  year    = {2013}
}

@article{YakowitzSpragins1968,
  author  = {Yakowitz, Sidney J. and Spragins, John D.},
  title   = {On the Identifiability of Finite Mixtures},
  journal = {The Annals of Mathematical Statistics},
  volume  = {39},
  number  = {1},
  pages   = {209--214},
  year    = {1968},
  doi     = {10.1214/aoms/1177698520}
}

@article{2017PhRvD..96b3012T,
  author  = {Talbot, Colm and Thrane, Eric},
  title   = {Determining the population properties of spinning black holes},
  journal = {Phys. Rev. D},
  volume  = {96},
  number  = {2},
  pages   = {023012},
  year    = {2017},
  doi     = {10.1103/PhysRevD.96.023012},
  eprint  = {1704.08370},
  archivePrefix = {arXiv}
}

@article{2019PhRvD.100d3012W,
  author  = {Wysocki, Daniel and Lange, Jacob and O'Shaughnessy, Richard},
  title   = {Reconstructing phenomenological distributions of compact binaries via gravitational wave observations},
  journal = {Phys. Rev. D},
  volume  = {100},
  number  = {4},
  pages   = {043012},
  year    = {2019},
  doi     = {10.1103/PhysRevD.100.043012},
  eprint  = {1805.06442},
  archivePrefix = {arXiv}
}

@article{2019PhRvD.100d3030T,
  author  = {Talbot, Colm and Smith, Rory and Thrane, Eric and Poole, Gregory B.},
  title   = {Parallelized inference for gravitational-wave astronomy},
  journal = {Phys. Rev. D},
  volume  = {100},
  number  = {4},
  pages   = {043030},
  year    = {2019},
  doi     = {10.1103/PhysRevD.100.043030},
  eprint  = {1904.02863},
  archivePrefix = {arXiv}
}

@article{MadauDickinson2014,
  author  = {Madau, Piero and Dickinson, Mark},
  title   = {Cosmic Star-Formation History},
  journal = {Annual Review of Astronomy and Astrophysics},
  volume  = {52},
  pages   = {415--486},
  year    = {2014},
  doi     = {10.1146/annurev-astro-081811-125615}
}

@ARTICLE{essick2024,
       author = {{Essick}, Reed and {Fishbach}, Maya},
        title = "{Ensuring Consistency between Noise and Detection in Hierarchical Bayesian Inference}",
      journal = {\apj},
         year = 2024,
       volume = {962},
       number = {2},
          eid = {169},
        pages = {169},
          doi = {10.3847/1538-4357/ad1604},
archivePrefix = {arXiv},
       eprint = {2310.02017},
 primaryClass = {gr-qc}
}

@MISC{farah2025icerm,
       author = {{Farah}, Amanda},
        title = "{Tutorial: Hierarchical Bayesian Analysis for GW Population Inference}",
 howpublished = {Tutorial talk, ICERM workshop ``Scientific Machine Learning for Gravitational Wave Astronomy'', Brown University, Providence, RI, 5 June 2025},
         year = 2025,
        month = jun,
          url = {https://app.icerm.brown.edu/assets/524/9116/9116_5211_Farah_060520250950_Slides.pdf}
}

@ARTICLE{Brown2005,
       author = {{Brown}, Duncan A.},
        title = "{Using the INSPIRAL program to search for gravitational waves from low-mass binary inspiral}",
      journal = {Classical and Quantum Gravity},
         year = 2005,
       volume = {22},
       number = {18},
        pages = {S1097--S1107},
          doi = {10.1088/0264-9381/22/18/S24},
archivePrefix = {arXiv},
       eprint = {gr-qc/0505102}
}

@article{Schmidt1907,
  author  = {Schmidt, Erhard},
  title   = {Zur {T}heorie der linearen und nichtlinearen {I}ntegralgleichungen},
  journal = {Mathematische Annalen},
  volume  = {63},
  number  = {4},
  pages   = {433--476},
  year    = {1907},
  doi     = {10.1007/BF01449770}
}

@ARTICLE{2021PhRvD.104h3008M,
       author = {{Moore}, Christopher J. and {Gerosa}, Davide},
        title = "{Population-informed priors in gravitational-wave astronomy}",
      journal = {\prd},
         year = 2021,
       volume = {104},
       number = {8},
          eid = {083008},
        pages = {083008},
          doi = {10.1103/PhysRevD.104.083008},
archivePrefix = {arXiv},
       eprint = {2108.02462},
 primaryClass = {gr-qc}
}

@ARTICLE{2010ApJ...714.1217B,
       author = {{Belczynski}, Krzysztof and {Bulik}, Tomasz and {Fryer}, Chris L. and {Ruiter}, Ashley and {Valsecchi}, Francesca and {Vink}, Jorick S. and {Hurley}, Jarrod R.},
        title = "{On the Maximum Mass of Stellar Black Holes}",
      journal = {\apj},
         year = 2010,
       volume = {714},
       number = {2},
        pages = {1217-1226},
          doi = {10.1088/0004-637X/714/2/1217},
archivePrefix = {arXiv},
       eprint = {0904.2784},
 primaryClass = {astro-ph.SR}
}

@ARTICLE{2022ApJ...931...17V,
       author = {{van Son}, L.~A.~C. and {de Mink}, S.~E. and {Callister}, T. and {Justham}, S. and {Renzo}, M. and {Wagg}, T. and {Broekgaarden}, F.~S. and {Kummer}, F. and {Pakmor}, R. and {Mandel}, I.},
        title = "{The Redshift Evolution of the Binary Black Hole Merger Rate: A Weighty Matter}",
      journal = {\apj},
         year = 2022,
       volume = {931},
       number = {1},
          eid = {17},
        pages = {17},
          doi = {10.3847/1538-4357/ac64a3},
archivePrefix = {arXiv},
       eprint = {2110.01634},
 primaryClass = {astro-ph.HE}
}

@ARTICLE{2021ApJ...922L...5C,
       author = {{Callister}, Thomas A. and {Haster}, Carl-Johan and {Ng}, Ken K.~Y. and {Vitale}, Salvatore and {Farr}, Will M.},
        title = "{Who Ordered That? Unequal-mass Binary Black Hole Mergers Have Larger Effective Spins}",
      journal = {\apjl},
         year = 2021,
       volume = {922},
       number = {1},
          eid = {L5},
        pages = {L5},
          doi = {10.3847/2041-8213/ac2ccc},
archivePrefix = {arXiv},
       eprint = {2106.00521},
 primaryClass = {astro-ph.HE}
}

@ARTICLE{2016ApJ...832L...2R,
       author = {{Rodriguez}, Carl L. and {Zevin}, Michael and {Pankow}, Chris and {Kalogera}, Vassiliki and {Rasio}, Frederic A.},
        title = "{Illuminating Black Hole Binary Formation Channels with Spins in Advanced LIGO}",
      journal = {\apjl},
         year = 2016,
       volume = {832},
       number = {1},
          eid = {L2},
        pages = {L2},
          doi = {10.3847/2041-8205/832/1/L2},
archivePrefix = {arXiv},
       eprint = {1609.05916},
 primaryClass = {astro-ph.HE}
}

@ARTICLE{2018PhRvD..98h4036G,
       author = {{Gerosa}, Davide and {Berti}, Emanuele and {O'Shaughnessy}, Richard and {Belczynski}, Krzysztof and {Kesden}, Michael and {Wysocki}, Daniel and {Gladysz}, Wojciech},
        title = "{Spin orientations of merging black holes formed from the evolution of stellar binaries}",
      journal = {\prd},
         year = 2018,
       volume = {98},
       number = {8},
          eid = {084036},
        pages = {084036},
          doi = {10.1103/PhysRevD.98.084036},
archivePrefix = {arXiv},
       eprint = {1808.02491},
 primaryClass = {astro-ph.HE}
}

@ARTICLE{Bavera2020,
       author = {{Bavera}, Simone S. and {Fragos}, Tassos and {Qin}, Ying and {Zapartas}, Emmanouil and {Neijssel}, Coenraad J. and {Mandel}, Ilya and {Batta}, Aldo and {Gaebel}, Sebastian M. and {Kimball}, Chase and {Stevenson}, Simon},
        title = "{The origin of spin in binary black holes. Predicting the distributions of the main observables of Advanced LIGO}",
      journal = {\aap},
         year = 2020,
       volume = {635},
          eid = {A97},
        pages = {A97},
          doi = {10.1051/0004-6361/201936204},
archivePrefix = {arXiv},
       eprint = {1906.12257},
 primaryClass = {astro-ph.HE}
}

@ARTICLE{2021PhRvD.103f3032S,
       author = {{Steinle}, Nathan and {Kesden}, Michael},
        title = "{Pathways for producing binary black holes with large misaligned spins in the isolated formation channel}",
      journal = {\prd},
         year = 2021,
       volume = {103},
       number = {6},
          eid = {063032},
        pages = {063032},
          doi = {10.1103/PhysRevD.103.063032},
archivePrefix = {arXiv},
       eprint = {2010.00078},
 primaryClass = {astro-ph.HE}
}

@ARTICLE{2022LRR....25....1M,
       author = {{Mandel}, Ilya and {Broekgaarden}, Floor S.},
        title = "{Rates of compact object coalescences}",
      journal = {Living Reviews in Relativity},
         year = 2022,
       volume = {25},
       number = {1},
          eid = {1},
        pages = {1},
          doi = {10.1007/s41114-021-00034-3},
archivePrefix = {arXiv},
       eprint = {2107.14239},
 primaryClass = {astro-ph.HE}
}

@ARTICLE{2022PhR...955....1M,
       author = {{Mandel}, Ilya and {Farmer}, Alison},
        title = "{Merging stellar-mass binary black holes}",
      journal = {Physics Reports},
         year = 2022,
       volume = {955},
        pages = {1-24},
          doi = {10.1016/j.physrep.2022.01.003},
archivePrefix = {arXiv},
       eprint = {1806.05820},
 primaryClass = {astro-ph.HE}
}

@ARTICLE{2016PhRvL.116f1102A,
  author  = {{Abbott}, B.~P. and others},
  collaboration = {LIGO Scientific Collaboration and Virgo Collaboration},
  title   = "{Observation of Gravitational Waves from a Binary Black Hole Merger}",
  journal = {Phys. Rev. Lett.},
  year    = 2016,
  volume  = {116},
  pages   = {061102},
  doi     = {10.1103/PhysRevLett.116.061102},
  eprint  = {1602.03837},
  archivePrefix = {arXiv},
  primaryClass = {gr-qc}
}

@ARTICLE{2024PhRvD.109b2001A,
  author  = {{Abbott}, R. and others},
  collaboration = {LIGO Scientific Collaboration and Virgo Collaboration},
  title   = "{GWTC-2.1: Deep extended catalog of compact binary coalescences observed by LIGO and Virgo during the first half of the third observing run}",
  journal = {Phys. Rev. D},
  year    = 2024,
  volume  = {109},
  pages   = {022001},
  doi     = {10.1103/PhysRevD.109.022001},
  eprint  = {2108.01045},
  archivePrefix = {arXiv},
  primaryClass = {gr-qc}
}

@MASTERSTHESIS{Fong2013,
  author  = {{Fong}, Brendan},
  title   = "{Causal Theories: A Categorical Perspective on Bayesian Networks}",
  school  = {University of Oxford},
  year    = 2012,
  eprint  = {1301.6201},
  archivePrefix = {arXiv},
  primaryClass = {math.PR}
}

@ARTICLE{FritzKlingler2023,
  author  = {{Fritz}, Tobias and {Klingler}, Andreas},
  title   = "{The d-Separation Criterion in Categorical Probability}",
  journal = {J. Mach. Learn. Res.},
  year    = 2023,
  volume  = {24},
  number  = {46},
  pages   = {1--49},
  eprint  = {2207.05740},
  archivePrefix = {arXiv},
  primaryClass = {math.ST}
}

@ARTICLE{2017MNRAS.471.2801S,
       author = {{Stevenson}, Simon and {Berry}, Christopher P.~L. and {Mandel}, Ilya},
        title = "{Hierarchical analysis of gravitational-wave measurements of binary black hole spin-orbit misalignments}",
      journal = {\mnras},
         year = 2017,
       volume = {471},
       number = {3},
        pages = {2801-2811},
          doi = {10.1093/mnras/stx1764},
archivePrefix = {arXiv},
       eprint = {1703.06873},
 primaryClass = {astro-ph.HE}
}

@ARTICLE{2021ApJ...910..152Z,
       author = {{Zevin}, Michael and {Bavera}, Simone S. and {Berry}, Christopher P.~L. and {Kalogera}, Vicky and {Fragos}, Tassos and {Marchant}, Pablo and {Rodriguez}, Carl L. and {Antonini}, Fabio and {Holz}, Daniel E. and {Pankow}, Chris},
        title = "{One Channel to Rule Them All? Constraining the Origins of Binary Black Holes Using Multiple Formation Pathways}",
      journal = {\apj},
         year = 2021,
       volume = {910},
       number = {2},
          eid = {152},
        pages = {152},
          doi = {10.3847/1538-4357/abe40e},
archivePrefix = {arXiv},
       eprint = {2011.10057},
 primaryClass = {astro-ph.HE}
}

@ARTICLE{2023ApJ...955..127C,
       author = {{Cheng}, April Qiu and {Zevin}, Michael and {Vitale}, Salvatore},
        title = "{What You Don't Know Can Hurt You: Use and Abuse of Astrophysical Models in Gravitational-wave Population Analyses}",
      journal = {\apj},
         year = 2023,
       volume = {955},
       number = {2},
          eid = {127},
        pages = {127},
          doi = {10.3847/1538-4357/aced98},
archivePrefix = {arXiv},
       eprint = {2307.03129},
 primaryClass = {astro-ph.HE}
}

\end{document}